\documentclass[12pt,letterpaper]{article}

\usepackage[dvipsnames]{xcolor}

\usepackage[T1]{fontenc}
\usepackage{amsmath,amssymb,amsfonts,mathtools,braket}
\usepackage{newtxtext,newtxmath}
\usepackage[margin=1in]{geometry}
\usepackage{setspace}
\usepackage{microtype}
\usepackage{graphicx}
\usepackage{subcaption}
\usepackage{realboxes}
\usepackage{float}
\usepackage{placeins}
\usepackage{tikz}
\usepackage[version=4]{mhchem}
\usepackage{siunitx}

\usepackage[ruled]{algorithm}
\usepackage[noEnd=true]{algpseudocodex}
\algrenewcommand\alglinenumber[1]{\footnotesize#1}

\usepackage{lscape}
\usepackage{booktabs}
\usepackage{makecell}
\usepackage[super]{cite}
\usepackage[hidelinks]{hyperref}
\usepackage{cleveref}
\allowdisplaybreaks[1]
\DeclareMathOperator{\tr}{Tr}
\DeclareMathOperator{\diag}{diag}

\newcommand{\vac}{\ket{\rm vac}}
\newcommand{\bvac}{\bra{\rm vac}}
\newcommand{\vact}{\ket{\tilde{\rm vac}}}
\newcommand{\bvact}{\bra{\tilde{\rm vac}}}

\newcommand{\Pb}{\Phi_\beta}
\newcommand{\pb}[1]{\phi^{#1}(\beta)}

\newcommand{\modal}[2]{\phi^{#1}_{#2}}
\newcommand{\tmodal}[2]{\widetilde{\phi}^{#1}_{#2}}
\newcommand{\w}[2]{w^{#1}_{#2}}
\newcommand{\ad}[2]{a^{{#1}\dagger}_{#2}}
\newcommand{\adt}[2]{\tilde{a}^{{#1}\dagger}_{#2}}
\newcommand{\an}[2]{a^{{#1}}_{#2}}
\newcommand{\ant}[2]{\tilde{a}^{{#1}}_{#2}}
\newcommand{\e}{\text{e}}

\title{Free energies from thermofield vibrational self-consistent field theory}
\newcommand{\auchem}{Department of Chemistry, Aarhus University, DK-8000 Aarhus C, Denmark}
\author{Laura Gottfredsen Pedersen, Astrid Nymann Porsgaard,\\
Lars Henrik Olsen, Ove Christiansen\thanks{Corresponding author: \href{mailto:ove@chem.au.dk}{ove@chem.au.dk}.}\\[0.5em]
\parbox{0.94\textwidth}{\centering\normalsize\auchem}}
\date{}

\begin{document}

\maketitle

\begin{abstract}

% ---- Begin sections/abstract.tex ----
We formulate thermofield vibrational self-consistent field (tfVSCF) theory for anharmonic vibrational partition functions and thermodynamic properties by minimizing the Helmholtz free energy over products of one-mode thermofield states.
An efficient implementation of this temperature-dependent mean-field approach in MidasCpp computes partition functions and thermodynamic properties without explicitly enumerating many-mode vibrational states and supports general one-mode bases and sum-of-products Hamiltonians, including nonpolynomial potentials and coupled kinetic-energy operators.
Comparisons with full vibrational configuration interaction for three- and six-mode systems, including \ce{HOOH} with a torsional double well described in internal coordinates, show good agreement within the chosen finite vibrational spaces.
Applications to isoprene demonstrate conformational free-energy calculations involving multi-well potentials, while calculations on polycyclic aromatic hydrocarbons demonstrate approximately quadratic scaling of the vibrational computational cost with the number of modes for two-mode coupled potentials.

% ---- End sections/abstract.tex ----

\end{abstract}

\section{Introduction}

% ---- Begin sections/introduction.tex ----
Free energies are central quantities in chemistry. Free-energy differences determine equilibrium constants, and activation free energies enter transition-state-theory expressions for reaction rates. Their accurate computation requires both an accurate electronic structure treatment and an accurate account of the contributions from nuclear motion. For nuclear motion, the difficulty is twofold:  
a molecular system may populate several relevant conformations, and the (ro-)vibrational contribution must be evaluated for each of these. This contribution includes both zero-point motion and the energetic and entropic effects of thermal population. In molecular thermochemistry, it is commonly evaluated with the rigid-rotor harmonic-oscillator (RRHO) model, in which rotations are treated as those of a rigid body and vibrations as uncoupled harmonic oscillators.\cite{baroneAnharmonicThermodynamics2004,grimmeBindingThermodynamics2012} While computationally convenient, this model neglects vibrational anharmonicity, coupling between vibrational modes, and rotation--vibration coupling. Low-frequency, large-amplitude motions can be particularly poorly described and may require, for example, a hindered-rotor treatment.\cite{bloinoPerturbativeThermodynamics2012} 
Vibrational motion is intrinsic to molecular systems, whereas overall molecular rotation may be restricted or suppressed by the surroundings. We focus here on purely vibrational molecular partition functions, neglecting overall rotation and rovibrational coupling.
The number of vibrational degrees of freedom increases linearly with the number of atoms, and anharmonic corrections that are modest per mode can add up to chemically significant amounts when they act in the same direction.

The computation of vibrational free energies beyond the harmonic approximation is, however, generally difficult. At its core, it is a problem in statistical mechanics in a high-dimensional space. The vibrational partition function is a sum of Boltzmann factors over the energy levels of the coupled multi-dimensional vibrational problem, and the number of thermally relevant states grows rapidly with the number of modes and with temperature. Anharmonic vibrational energies and wave functions can be computed using vibrational self-consistent-field (VSCF) theory\cite{bowmanVSCF1978,gerberRatnerSCF1979} and correlated vibrational methods such as vibrational configuration interaction (VCI)\cite{bowman_VCI,bowmanMultimode2003,rauhutVCISelection2007,schroederRauhutVCI2022} and vibrational coupled cluster (VCC).\cite{vcc,vib_str_rev,vcc_book_22} 
For thermodynamic applications, one direct route is to construct the vibrational partition function by explicit Boltzmann summation over the calculated energy levels.\cite{qinHirataThermalVCI2021,bowmanMethanePartition2001,chakrabortyTruhlarEthane2006,vib_term_ccl4,chakrabortyMethaneRovibrational2004,chakrabortyMethaneRovibrationalErratum2011} With exact energy levels and a complete state sum, this gives the exact partition function for the chosen Hamiltonian. Practical accuracy depends on the calculated vibrational energies and convergence of the state sum. This approach becomes increasingly expensive as the number of thermally relevant states grows.

Perturbative approaches offer a less expensive alternative. One established route uses second-order vibrational perturbation theory (VPT2), based on cubic and quartic force constants, to obtain anharmonic zero-point energies and vibrational energy corrections that enter approximate partition functions and thermodynamic functions.\cite{truhlarIsaacsonEquilibrium1991,baroneAnharmonicThermodynamics2004,baroneAutomatedVPT22005,bloinoPerturbativeThermodynamics2012}
%UNNCESSARY LONG SO SKIPPED THIS ANYWAY BUT KEPT REFERENCES - Key developments include the simple perturbative treatment of equilibrium constants by Truhlar and Isaacson,\cite{truhlarIsaacsonEquilibrium1991} Barone's treatment of anharmonic thermodynamic functions and automated VPT2 implementation,\cite{baroneAnharmonicThermodynamics2004,baroneAutomatedVPT22005} and the general approach to spectroscopy, thermodynamics, and kinetics of Bloino, Biczysko, and Barone.\cite{bloinoPerturbativeThermodynamics2012} 
These methods may be cost-effective approaches for semirigid molecules, but resonances and large-amplitude internal rotations require additional treatment. A distinct route is to expand the finite-temperature thermodynamic functions themselves in the anharmonic interactions, as in the finite-temperature many-body perturbation theory of Qin and Hirata.\cite{qinHirataThermalMBPT2023} Mean-field approaches provide another route without enumerating all many-mode states. These include the virtual VSCF (vVSCF) method of Hansen et~al.\cite{vvscf} and the thermal SCF approach of Roy and Durga Prasad.\cite{royPrasadThermalVSCF2009,banikRoyPrasadThermalAverages2013} Related VSCF work for periodic systems was reported by Monserrat et~al.\cite{monserratPeriodicVSCF2013} and by Kapil et~al.,\cite{kapilAnharmonicFreeEnergies2019} the latter in a comparative assessment of approaches to anharmonic free energies.
Thermal effects on vibrational spectra have also been treated by combining molecular-dynamics sampling with anharmonic vibrational calculations in the weight-averaged approach of Yagi et~al.\cite{yagiWeightAveragedSpectra2015}

Thermofield (TF) theory, introduced as thermo field dynamics, offers a general framework for a wave-function-based treatment of finite-temperature problems.\cite{takahashiThermoFieldDynamics,umezawaThermoFieldDynamics1982} In TF theory, the Hilbert space of the system is doubled by an auxiliary copy, and the thermal density operator is recovered by tracing out the auxiliary degrees of freedom from a pure-state density operator in the doubled space. This allows methods from zero-temperature wave function theory to be adapted to finite temperatures. Suitable approximations can then be introduced to avoid an explicit sum over all many-body energy eigenstates.
Harsha, Henderson, and Scuseria developed this route for finite-temperature electronic structure, including configuration interaction and coupled cluster.\cite{harshaThermofieldQuantumChemistry2019,harshaThermofieldCoupledCluster2019,harshaThermofieldElectronicStructure2023} Gelin and Borrelli developed a thermal Schr\"odinger equation for finite-temperature many-body dynamics, \cite{gelinBorrelliThermalSchrodinger2017} and combined TF theory with tensor-train representations for finite-temperature electron-vibrational and excitonic dynamics.\cite{borrelliGelinElectronVibrational2016,borrelliGelinExcitonicDynamics2017,borrelliGelinThermofieldReview2021} For thermal properties of vibrational and vibronic models, related developments include the normal ordered exponential formulation of Nooijen and Bao\cite{nooijenBaoThermalNormalOrdered2021} and the vibrational electronic-thermofield coupled-cluster theory of Bao et~al.\cite{baoVibrationalThermofieldCoupledCluster2024}

In this work, we derive thermofield VSCF (tfVSCF) from variational optimization of a product of one-mode thermofield states. The formulation accommodates general sum-of-products vibrational Hamiltonians, including coupled kinetic-energy operators, and provides consistent expressions for the partition function and thermodynamic properties. We also examine its connections with ordinary VSCF, virtual VSCF, and the thermal SCF theory of Roy and Durga Prasad.
The paper is structured as follows. Section~\ref{sec:general_tf} presents the general thermofield formulation and its thermodynamic properties. Section~\ref{sec:product_tf} develops tfVSCF for a many-mode product state and discusses its connections with earlier mean-field methods. Implementation details are given in Section~\ref{sec:implementation}, and computational details are specified in Section~\ref{sec:computation}. The results of our exploratory calculations on \ce{HSiX} and \ce{COX2} (X = F, Cl, or Br), \ce{HOOH}, isoprene, and polycyclic aromatic hydrocarbons (PAHs) are presented in Section~\ref{sec:results}. Section~\ref{sec:summary} provides a summary and outlook. Additional derivations are collected in Appendix~\ref{appendix:derivations}. Additional computational details and results are provided in the Supporting Information.

% ---- End sections/introduction.tex ----

\section{Thermofield theory for a general state and thermodynamic properties}
\label{sec:general_tf}

% ---- Begin sections/thermofield.tex ----
\subsection{The thermofield state }\label{sec:state_construct}
We consider an $M$-mode system with Hamiltonian $H$ in the physical Hilbert space $\mathcal{H}$. At thermal equilibrium, the system is described by the canonical density operator 
\begin{equation} 
    \rho = \frac{\text{e}^{-\beta H}}{Z}, \qquad Z = \tr_{\mathcal{H}}(\text{e}^{-\beta H}), 
    \label{eq:canonical_ensemble}
\end{equation}
where $Z$ is the exact canonical partition function and $\beta = 1/(k_B T)$.
In the energy eigenbasis $\{ \ket{n} \}$ of $H$, the density operator is diagonal, $\rho = \sum_n p_n \ket{n} \bra{n}$, with fractional populations
\begin{equation}
    p_n = \bra{n} \rho \ket{n} = \frac{\text{e}^{-\beta E_n}}{Z}, 
    \qquad Z = \sum_n  {\text{e}^{-\beta E_n}},
    \label{eq:populations}
\end{equation}
where $E_n$ are the energy eigenvalues.\cite{kittelThermalPhysics}
The density operator is normalized such that $\tr_{\mathcal{H}}(\rho) = \sum_n p_n = 1$.\cite{sakuraiModernQuantumMechanics}

In the canonical ensemble, the thermal average of an operator $A$ is written as \cite{sakuraiModernQuantumMechanics,takahashiThermoFieldDynamics}
\begin{equation}
    \langle A \rangle_\beta = \tr_{\mathcal{H}}(\rho A)
    = \frac{1}{Z} \tr_\mathcal{H}\!\big( \text{e}^{-\beta H} A \big).
    \label{eq:ensemble_average}
\end{equation}
Thermofield dynamics represents the mixed-state density operator by a pure state, referred to as the thermofield state, constructed such that the thermal averages defined in \cref{eq:ensemble_average} are recovered as pure-state expectation values.
This is achieved by introducing a fictitious auxiliary Hilbert space $\tilde{\mathcal{H}}$ as a copy of the physical Hilbert space $\mathcal{H}$ and constructing the thermofield state $|\Psi_\beta\rangle$ in the tensor product space $\mathcal{H} \otimes \tilde{\mathcal{H}}$. The thermofield state must then satisfy\cite{takahashiThermoFieldDynamics}
\begin{equation}
    \braket{A}_\beta = \frac{1}{Z} \tr_\mathcal{H}\!\big( \text{e}^{-\beta H} A \big) = \bra{\Psi_\beta} A \otimes \tilde{I} \ket{\Psi_\beta},
    \label{eq:tfd_average}
\end{equation}
where $A$ acts only on the physical Hilbert space, while the identity operator acts on the auxiliary Hilbert space. In the following, $A$ is used as shorthand for $A \otimes \tilde I$ whenever the physical operator acts on a thermofield state.

Let $\{\ket n\}$ denote the orthonormal energy eigenbasis of the physical Hamiltonian $H$, and let $\{\ket{\tilde n}\}$ denote the corresponding orthonormal basis of the auxiliary Hilbert space $\tilde{\mathcal H}$. The thermofield state is then defined as \cite{takahashiThermoFieldDynamics}
\begin{equation}
    \ket{\Psi_\beta} 
    = \sum_{n} w_n \ket{n}\otimes\ket{\tilde{n}}
    = \sum_{n} w_n \ket{n, \tilde{n}},
    \label{eq:psi-beta} 
\end{equation}
where the thermal weights $w_n$ are assumed to be real and the state is normalized, $\bra{\Psi_\beta}\Psi_\beta\rangle = \sum_n w_n^2 = 1$.
The corresponding density operator is given by
\begin{equation}
    \Gamma = \ket{\Psi_\beta} \bra{\Psi_\beta}
    = \sum_{n,m} w_n w_m \ket{n,\tilde n} \bra{m,\tilde m} .
\end{equation}
The physical density operator is obtained by tracing over the auxiliary Hilbert space $\tilde{\mathcal{H}}$,
\begin{equation}
    \tr_{\tilde{\mathcal{H}}}(\Gamma) 
    = \sum_{n} w_n^2 \ket{n} \bra{n}
    = \sum_{n} p_n \ket{n} \bra{n}
     = \rho,
     \label{eq:rhoexp}
\end{equation}
with $w_n^2 = p_n = \frac{\text{e}^{-\beta E_n}}{Z}$. Substituting these weights into \cref{eq:psi-beta} yields the thermofield state \cite{takahashiThermoFieldDynamics}
\begin{equation}
    \ket{\Psi_\beta} = \frac{1}{\sqrt{Z}} \sum_n e^{-\beta E_n / 2} \ket{n, \tilde{n}}.
    \label{eq:canonical_tf_state}
\end{equation}
The corresponding unnormalized state is $\ket{\Psi_\beta^{\mathrm{un}}}=\sum_n \text{e}^{-\beta E_n/2}\ket{n,\tilde n}$, whose squared norm gives the partition function \cite{harshaThermofieldQuantumChemistry2019},
\begin{equation}
    Z=\braket{\Psi_\beta^{\mathrm{un}}|\Psi_\beta^{\mathrm{un}}}.
    \label{eq:Z_tf_norm}
\end{equation}
The canonical ensemble average in \cref{eq:ensemble_average} is then exactly reproduced by the pure-state expectation value
\begin{equation}
    \braket{A}_\beta = \bra{\Psi_\beta} A \ket{\Psi_\beta} 
    = \frac{1}{Z} \sum_n  \text{e}^{-\beta E_n } \bra{n}A\ket{n} 
    = \frac{1}{Z} \tr_{\mathcal{H}}(\text{e}^{-\beta H} A ) 
    = \tr_{\mathcal{H}}(\rho A).
    \label{eq:tf_expt_val}
\end{equation}

\subsection{The exact thermofield state from variational  optimization}\label{sec:general_state_opt}

The thermofield state from Eq. \eqref{eq:canonical_tf_state} is a pure state that represents the canonical ensemble at thermal equilibrium. The strength of this formulation is that the exact thermofield state can be determined by minimizing the Helmholtz free energy over pure states in the doubled Hilbert space, yielding the partition function and thermodynamic properties. We first establish this variational approach for a general thermofield state capable of representing the exact state, before applying it to a mean-field product state in Section~\ref{sec:product_tf}. Accordingly, we allow  $\ket{\Psi_\beta}$ to be an unrestricted state in $\mathcal H\otimes\tilde{\mathcal H}$, meaning that no product form is imposed and the variations are not restricted to the equilibrium form in \cref{eq:canonical_tf_state}.
 
For a system at thermal equilibrium and fixed temperature and volume, the Helmholtz free energy attains its minimum value \cite{kittelThermalPhysics}.
 The Helmholtz free energy at temperature $T$ is defined as
\begin{equation}
    F = U - TS,
    \label{eq:helmholtz}
\end{equation}
where $U$ and $S$ denote the internal energy and entropy, respectively.

The minimization is carried out by employing the Gibbs--Bogoliubov--Feynman variational principle. The principle follows from the corresponding inequality, which states that the free energy associated with a trial state is bounded from below by the exact free energy
of the system.\cite{feynmanStatisticalMechanics, desernoRayleighRitzGibbsBogoliubov}
To apply this variational principle, explicit expressions for the internal energy and entropy are required. 

The entropy of a quantum system is given by the von Neumann entropy,\cite{feynmanStatisticalMechanics,neumann} 
\begin{equation}
    S = - k_B \tr_\mathcal{H} (\rho \ln \rho) .
    \label{eq:neumannE}
\end{equation}
The internal energy is defined as the thermal expectation value of the Hamiltonian, \cite{feynmanStatisticalMechanics} 
\begin{align}
    U = \braket{H}_\beta = \tr_{\mathcal{H}}(\rho H)
    = \bra{\Psi_\beta} H \ket{\Psi_\beta},
    \label{eq:U}
\end{align}
where the final equality follows from the representation of thermal expectation values in \cref{eq:tf_expt_val}. 
The Helmholtz free energy may therefore be minimized with respect to either the physical density operator or the trial thermofield state. We will now follow the latter route, while the derivation in terms of the physical density operator is given in Appendix~\ref{appendix:freeE_dens}.

The physical density operator associated with the thermofield state is
\begin{equation} 
    \rho[\Psi_\beta]
    = \tr_{\tilde{\mathcal{H}}}(\ket{\Psi_\beta} \bra{\Psi_\beta}).
    \label{eq:rho_general_state}
\end{equation}
The Helmholtz free-energy functional can therefore be expressed as
\begin{align}
    \mathcal{F}[\Psi_\beta] &= \mathcal{U}[\Psi_\beta] - T \mathcal{S}[\Psi_\beta] , \label{eq:F_psi} \\
    \mathcal{U}[\Psi_\beta] &= \bra{\Psi_\beta} H \ket{\Psi_\beta} , \label{eq:U_Psi} \\
    \mathcal{S}[\Psi_\beta] &= - k_B \tr_\mathcal{H} (\rho[\Psi_\beta] \ln \rho[\Psi_\beta]) . \label{eq:S_Psi}
\end{align}
We work at $T>0$ in a finite basis and take the physical density operator to be positive definite. The canonical density satisfies this condition, and arbitrary sufficiently small Hermitian variations preserve positivity. By imposing normalization through a Lagrange multiplier $\lambda'$, the stationarity condition for the Helmholtz free-energy functional becomes
\begin{equation}
    \delta \mathcal F[\Psi_\beta,\lambda']
    = \delta \Bigl( \bra{\Psi_\beta}H\ket{\Psi_\beta}
    +k_BT\tr_{\mathcal H}(\rho[\Psi_\beta] \ln \rho[\Psi_\beta])
    -\lambda'\bigl(\braket{\Psi_\beta|\Psi_\beta}-1\bigr)
    \Bigr)
    = 0.
\end{equation}
Evaluation of these variations yields the standard canonical density operator\cite{kittelThermalPhysics}
\begin{equation}
    \rho=\frac{\text{e}^{-\beta H}}{Z},
    \qquad
    Z=\tr_{\mathcal H}(\text{e}^{-\beta H}).
    \label{eq:canonical_from_tf_variation}
\end{equation}
The derivation is given in Appendix~\ref{appendix:freeE_general}.

% ---- End sections/thermofield.tex ----

% The former exact-property derivation is preserved in a13_bckup.tex (not included).

\section{Thermofield theory for a many-mode product state and thermodynamic properties}
\label{sec:product_tf}

\subsection{The many-mode second quantization formalism}

% ---- Begin sections/sq.tex ----
\label{sec:sq}
We consider a many-mode space with $M$ vibrational modes $m=1,\dots,M$ and internal levels for mode $m$ indexed $r^m=1,\dots,L_m$.
The superscript on a level index identifies its mode. Indices such as $r^m$, $s^m$, and $q^m$ run independently for each mode.
The annihilation and creation operators for mode $m$ and level $r^m$ are denoted $\an{m}{r^{m}}$ and $\ad{m}{r^{m}}$, respectively, and they satisfy the canonical commutation relations \cite{ManyModeSq}
\begin{equation}
    [a_{r^{m}}^{m}, a_{s^{m'}}^{m'\dagger}] = \delta_{mm'}\delta_{r^m s^{m}},\qquad
    [a_{r^{m}}^{m},a_{s^{m'}}^{m'}]=[a_{r^{m}}^{m\dagger},a_{s^{m'}}^{m'\dagger}]=0.
    \label{eq:commu_rel}
\end{equation}
The creation and annihilation operators respectively create and remove occupation of the corresponding level within a given mode. 
The physical many-mode space is spanned by occupation-number states $\ket{\mathbf k}$ with exactly one occupied modal in each mode. Thus $k_{r^{m}}^{m}\in\{0,1\}$ and $\sum_{r^{m}} k_{r^{m}}^{m}=1$, or equivalently
\begin{equation}
    \left(\sum_{r^{m}} \ad{m}{r^{m}}\an{m}{r^{m}}\right)\ket{\mathbf k}
    =\ket{\mathbf k},\qquad m=1,\ldots,M.
    \label{eq:physical_modal_space}
\end{equation}
The occupation numbers specify the occupied modal of each mode, they do not count vibrational excitation quanta.

The auxiliary Hilbert space correspondingly contains creation and annihilation operators, denoted $\tilde a_{r^{m}}^{m\dagger}$ and $\tilde a_{r^{m}}^{m}$, respectively. They are introduced as copies of their physical counterparts and satisfy the same commutation relations as those given in \cref{eq:commu_rel}. Operators acting in the physical and auxiliary Hilbert spaces commute, since the two spaces are independent. The occupation-number states of the auxiliary space are restricted in the same way as in \cref{eq:physical_modal_space}.

% ---- End sections/sq.tex ----

\subsection{The thermofield vibrational self-consistent field method}

% ---- Begin sections/tfvscf.tex ----
\subsubsection{The product ansatz for the thermofield state }\label{sec:product_state_construct}
We now restrict the general thermofield state to a Hartree-product form over the physical-auxiliary mode pairs and denote the resulting state by $\ket{\Phi_\beta}$. The corresponding $M$-mode thermofield  state is
\begin{equation}
\ket{\Pb}
= \bigotimes_{m=1}^M \ket{ {\pb{m}}},
\label{eq:tf_hp}
\end{equation}
where $\ket{ {\pb{m}}}$ are one-mode thermofield states,
\begin{gather}
\begin{aligned}
    \ket{\pb{m}}
    &=\sum_{r^m}\w{m}{r^m}
      \left(\ad{m}{r^m}\vac\otimes\adt{m}{r^m}\vact\right) \\
    &=\sum_{r^m}\w{m}{r^m}\ket{\modal{m}{r^m}}\otimes\ket{\tmodal{m}{r^m}},
    \qquad\sum_{r^m}\big(\w{m}{r^m}\big)^2=1.
    \label{eq:pbm}
\end{aligned} 
\end{gather}
Here, $\ket{\modal{m}{r^m}}\equiv\ad{m}{r^m}\vac$ and $\ket{\tmodal{m}{r^m}}\equiv\adt{m}{r^m}\vact$ are corresponding orthonormal modals in the physical and auxiliary one-mode spaces $\mathcal H^m$ and $\widetilde{\mathcal H}^m$, respectively.
The state $\ket{\pb{m}}$ belongs to the tensor product space $\mathcal H^m\otimes\widetilde{\mathcal H}^m$, and $\w{m}{r^m}$ is the real thermal weight associated with modal pair $r^m$ of mode $m$.
The argument $\beta$ specifies the temperature dependence of the thermofield state. Through the self-consistent optimization of the one-mode thermofield states, both the physical modals and their thermal weights are optimized at each temperature. In the following, their temperature dependence is left implicit in the notation.

With the Hartree-product ansatz, the density operator of the thermofield state becomes
\begin{equation}
    \Gamma 
    = \ket{\Pb} \bra{\Pb}
    = \bigotimes_{m=1}^M \ket{{\pb{m}}} \bra{\pb{m}}.
\end{equation}
Tracing over the auxiliary Hilbert space, as in \cref{eq:rhoexp}, yields the product representation of the physical density operator
\begin{gather}
\begin{aligned}
    \rho
    &= \tr_{\tilde{\mathcal{H}}} \bigl(\ket{\Pb} \bra{\Pb} \bigr)
    = \tr_{\tilde{\mathcal H}} \! \left( \bigotimes_{m=1}^M \ket{\pb{m}} \bra{\pb{m}} \right) \\
    &=  \bigotimes_{m=1}^M \tr_{\tilde{\mathcal{H}}^m} \! \bigl( \ket{\pb{m}} \bra{\pb{m}} \bigr) 
    = \bigotimes_{m=1}^M \rho^m ,
    \label{eq:dens_reduction} 
\end{aligned}
\end{gather}
where
\begin{subequations}
\begin{align}
    \rho^m
    &= \tr_{\mathcal{\tilde H}^m} (\ket{\pb{m}} \bra{\pb{m}}) \label{eq:rhom}\\
    &= \sum_{q^{m},r^{m},s^{m}} w_{r^{m}}^{m} w_{s^{m}}^{m} \ad{m}{r^{m}} \vac \bvac \an{m}{s^{m}}
    \bvact \ant{m}{q^{m}} \adt{m}{r^{m}} \vact \bvact \ant{m}{s^{m}} \adt{m}{q^{m}} \vact \\
    &= \sum_{r^{m}} (\w{m}{r^{m}})^2 \ad{m}{r^{m}} \vac \bvac \an{m}{r^{m}}
     = \sum_{r^m}(\w{m}{r^m})^2\ket{\modal{m}{r^m}}\bra{\modal{m}{r^m}}
    \label{eq:rhom_modalbasis}
\end{align}
\end{subequations}
is the physical one-mode density operator, which is diagonal in the physical modal basis. The diagonal elements $(\w{m}{r^{m}})^2$ correspond to the thermal occupation probabilities.

\subsubsection{Variational optimization}\label{sec:state_opt}
Optimization of the one-mode density operators from \cref{eq:rhom} is equivalent to joint optimization of the physical modals and their thermal weights. In the following optimization, the free energy is minimized by variation of the one-mode thermofield states, subject to their normalization.

The free energy functional in \cref{eq:F_psi} is evaluated using the Hartree-product thermofield state $\ket{\Phi_\beta}$ from \cref{eq:tf_hp}. The internal energy and entropy functionals are thereby expressed in terms of the  one-mode states $\ket{\pb{m}}$ introduced in \cref{eq:pbm}.

As a result of the product form of the physical density operator in \cref{eq:dens_reduction}, the entropy separates into a sum of one-mode contributions,
\begin{equation} 
\mathcal{S}[\Phi_\beta] 
    = \sum_{m=1}^{M} - k_B \tr_{\mathcal H^m} \! \big( \rho^m [\pb{m}] \ln \rho^m[\pb{m}] \big) = \sum_{m=1}^{M} \mathcal S^m[\pb{m}], 
\label{eq:mode_entropy}
\end{equation} 
where $\mathcal S^m[\pb{m}]$ denotes the entropy contribution of mode $m$. A derivation of \cref{eq:mode_entropy} is provided in Appendix \ref{appendix:one-mode-entropies}.

To obtain a corresponding expression for the internal energy functional, we consider a sum-of-products (SOP) vibrational Hamiltonian
\begin{equation} 
H = \sum_t c_t \!\prod_{m\in\mathbf m_t}\! h^{m,t} ,
\label{eq:sop_hamiltonian} 
\end{equation}
where $t$ indexes the terms in the Hamiltonian, $c_t$ are the coefficients for each term, $\mathbf{m}_t$ is the set of modes involved in term $t$, and $h^{m,t}$ are single-mode operators acting on mode $m$ in term $t$. 
Identity operators are implicitly assumed for modes not belonging to $\mathbf m_t$. When acting on thermofield states, physical operators are implicitly extended by the auxiliary identity, as in \cref{eq:tfd_average}.

Using the Hartree-product form of the $M$-mode thermofield state from \cref{eq:tf_hp}, expectation values of the SOP Hamiltonian factorize into products of one-mode expectation values. 
The internal energy functional from \cref{eq:U_Psi} therefore becomes
\begin{equation}
    \mathcal{U}[\Pb] 
    = \left( \bigotimes_{m=1}^M \bra{\pb{m}} \right) H \left( \bigotimes_{m=1}^M \ket{\pb{m}} \right) 
    = \sum_t c_t  \!\prod_{m\in\mathbf m_t}\! \bra{\pb{m}} h^{m,t} \ket{\pb{m}} .
    \label{eq:U_phi}
\end{equation}

The optimal one-mode thermofield states are obtained by minimizing \cref{eq:F_psi} with respect to each $\ket{\pb{m}}$ subject to the normalization constraint $\braket{\pb{m}|\pb{m}} = 1$.
By combining \cref{eq:F_psi,eq:U_phi,eq:mode_entropy} and introducing the Lagrange multiplier $\lambda^{m\prime}$ to enforce this normalization, the equilibrium condition becomes
\begin{gather}
    \begin{aligned}
    \delta \mathcal{F}[\pb{m}, \lambda^{m\prime}] 
    &= \delta \bigg( \sum_t c_t \!\prod_{m\in\mathbf m_t}\! \bra{\pb{m}} h^{m,t} \ket{\pb{m}} \\
    &+ k_B T \sum_{m=1}^M \tr_{{\mathcal{H}}^m} \!\left( \rho^m [\pb{m}]\ln \rho^m [\pb{m}] \right) \\
    &- \sum_{m=1}^M \lambda^{m\prime} \!\left(\braket{\pb{m}|\pb{m}} - 1\right)\! \bigg) 
    = 0 .
    \label{eq:dF-tfvscf}
    \end{aligned}
\end{gather}
It is convenient to separate the Hamiltonian into terms active for a given mode $m$ and terms inactive for that mode. Following Hansen et al.,\cite{ls_vscf09} we define $t_{\mathrm{act}}(m)=\{t\mid m\in\mathbf m_t\}$, where an active term contains a nonidentity one-mode operator for mode $m$. 
For fixed states of the other modes, inactive terms contribute an energy independent of the normalized one-mode state of mode $m$. They therefore give zero under normalization-preserving variations. Equivalently, their scalar contribution to the one-mode operator can be absorbed into the normalization multiplier. We use the active-term convention for the one-mode equations below.

Varying the one-mode state $\ket{\pb{m}}$ for a fixed mode $m$, while holding the other one-mode states and the multipliers fixed, and combining the bra and ket contributions gives
\begin{gather}
    \begin{aligned}
    \tfrac12\delta \mathcal{F}[\pb{m}, \lambda^{m\prime}] 
    &= \sum_{t\in t_{\mathrm{act}}(m)} c_t \bra{\delta\pb{m}} h^{m,t} \ket{\pb{m}}
    \!\!\prod_{m'\in\mathbf m_t\setminus\{m\}}\!\! \bra{\pb{m'}} h^{m'\!,t} \ket{\pb{m'}}\\ 
    & + k_B T \bra{\delta\pb{m}} \ln \rho^m[\pb{m}] \ket{\pb{m}}
    - \lambda^m \braket{\delta\pb{m}|\pb{m}} = 0,
    \label{eq:dF-pbm}
    \end{aligned}
\end{gather}
where the Hamiltonian and the one-mode states are taken to be real. The identity contribution from the entropy variation has been absorbed into the shifted multiplier $\lambda^m=\lambda^{m\prime}-k_BT$. The derivation is given in Appendix \ref{appendix:freeE_wf}.
Since \cref{eq:dF-pbm} holds for arbitrary variations $\bra{\delta\pb{m}}$, it follows that
\begin{equation}
    \left(\sum_{t\in t_{\mathrm{act}}(m)} c_t h^{m,t} \!\!\prod_{m'\in\mathbf m_t\setminus\{m\}}\!\! \bra{\pb{m'}} h^{m'\!,t} \ket{\pb{m'}}
    + k_B T \ln\rho^m[\pb{m}]
     \right)\ket{\pb{m}}
     = \lambda^m \ket{\pb{m}},
     \label{eq:tf_eq_long}
\end{equation}

Using the modal expansion in \cref{eq:pbm}, we define the thermal average of a one-mode operator as
\begin{equation}
    \bar h^{m,t}(\beta)
    \equiv \sum_{r^m} (\w{m}{r^m})^2
    \bra{\modal{m}{r^m}}h^{m,t}\ket{\modal{m}{r^m}}.
    \label{eq:thermal_one_mode_average}
\end{equation}
A thermal mean-field Hamiltonian for mode $m$ can then be written as
\begin{equation}
    H^m_\text{mf} = \sum_{t\in t_{\mathrm{act}}(m)} c_t h^{m,t}
    \!\!\prod_{m'\in\mathbf m_t\setminus\{m\}}\!\!
    \bar h^{m',t}(\beta),
    \label{eq:H_mf}
\end{equation}
yielding the thermofield vibrational self-consistent field (tfVSCF) equation
\begin{equation}
    \bigl(H^m_\text{mf} + k_B T \ln\rho^m[\pb{m}]
     \bigr)\ket{\pb{m}}
     = \lambda^m \ket{\pb{m}}.
     \label{eq:tfvscf_eq}
\end{equation}

For fixed states of the other modes, the one-mode equation is solved by diagonalizing the thermal mean-field Hamiltonian to obtain the modals, and the weights are then determined by substituting these modals back into the one-mode equation.
Since the mean-field Hamiltonians depend on the modals and weights of the other modes, these steps are repeated in an iterative self-consistent-field procedure. At self-consistency, the resulting modals and weights satisfy the variational stationarity conditions derived above. We therefore choose the physical modals as orthonormal eigenfunctions of the thermal mean-field Hamiltonian,
\begin{equation}
    H^m_\text{mf} \ket{\modal{m}{r^{m}}} = \epsilon^{m}_{r^{m}} \ket{\modal{m}{r^{m}}} ,
    \label{eq:H_mf_diag}
\end{equation}
noting that the one-mode density operator from \cref{eq:rhom_modalbasis} is diagonal in the same basis.
Substituting the modal expansion from \cref{eq:pbm} into \cref{eq:tfvscf_eq} and using that both $H^m_\mathrm{mf}$ and $\rho^m$ are diagonal in the physical-modal basis gives
\begin{equation} 
    \sum_{r^{m}} \w{m}{r^{m}} \left(\epsilon^{m}_{r^{m}} + k_B T \ln (\w{m}{r^{m}})^2 - \lambda^m \right) \ket{\modal{m}{r^{m}}}\otimes\ket{\tmodal{m}{r^{m}}}
    = 0.
    \label{eq:tfvscf_modal_stationary}
\end{equation}
Taking the inner product of \cref{eq:tfvscf_modal_stationary} with $\ket{\modal{m}{s^m}}\otimes\ket{\tmodal{m}{s^m}}$, using orthonormality of the physical and auxiliary modals, and dividing by the nonzero weight $\w{m}{s^m}$ gives $\epsilon_{s^m}^m+k_BT\ln[(\w{m}{s^m})^2]=\lambda^m$. Exponentiating and imposing the one-mode normalization condition from \cref{eq:pbm} then yields
\begin{equation}
    p^{m}_{r^{m}} \equiv (\w{m}{r^{m}})^2 = \frac{\text{e}^{-\beta \epsilon^{m}_{r^{m}}}}{z^m},
    \qquad z^m = \sum_{r^{m}} \text{e}^{-\beta \epsilon^{m}_{r^{m}}}, 
    \label{eq:pmrm}
\end{equation}
where the normalization factor $z^m$ arises from the Lagrange multiplier $\lambda^m$ and normalizes the thermal populations associated with the unshifted mean-field energies. The product $\prod_m z^m$ is not, in general, the partition function of the interacting Hamiltonian $H$.
The quantities $\epsilon_{r^{m}}^{m}$ may be interpreted as thermal mean-field modal energies, while $p^{m}_{r^{m}}$ correspond to their thermal occupation probabilities.

The final tfVSCF energy is obtained as the thermal expectation value of the SOP Hamiltonian with respect to the optimized Hartree-product thermofield state,
\begin{align} 
    E_\text{tfVSCF}
    = \bra{\Phi_\beta} H \ket{\Phi_\beta}
    = \sum_t c_t \prod_{m \in \mathbf m_t} \sum_{r^{m}} p^{m}_{r^{m}} \bra{\modal{m}{r^{m}}} h^{m,t} \ket{\modal{m}{r^{m}}}
    = \sum_t c_t\prod_{m\in\mathbf m_t}\bar h^{m,t}(\beta).
    \label{eq:E_tfvscf_expval}
\end{align}
The sum over $t$ in \cref{eq:E_tfvscf_expval} includes all Hamiltonian terms.
For an arbitrarily chosen but fixed mode $m$, the total energy may equivalently be evaluated using \cref{eq:H_mf_diag} and the active-term definition of the thermal mean-field Hamiltonian as
\begin{equation}
    E_\text{tfVSCF}
    = \sum_{r^{m}} p_{r^{m}}^{m}\epsilon_{r^{m}}^{m}+E_{\mathrm{inact}}^m
    = \bra{\pb{m}}H^m_\text{mf}\ket{\pb{m}}+E_{\mathrm{inact}}^m,
    \label{eq:E_tfvscf_mf}
\end{equation}
where
\begin{equation}
    E_{\mathrm{inact}}^m
    =\sum_{t\notin t_{\mathrm{act}}(m)}c_t
      \prod_{m'\in\mathbf m_t}\bra{\pb{m'}}h^{m',t}\ket{\pb{m'}}
    \label{eq:E_inact}
\end{equation}
is the contribution from terms inactive for mode $m$. This identity holds for every $m$, as shown in Appendix~\ref{appendix:E_tfvscf}.
 We use the active-term convention because it avoids evaluating inactive contributions during construction of the mean-field operators, following the efficient VSCF formulation of Hansen et al.\cite{ls_vscf09} These contributions are retained in the total energy through $E_{\mathrm{inact}}^m$. Including them in $H^m_\text{mf}$ would shift all eigenvalues by $E_{\mathrm{inact}}^m$, leaving the differences $\Delta\epsilon_{r^{m}}^{m}=\epsilon_{r^{m}}^{m}-\epsilon_{i^{m}}^{m}$ unchanged. 

The one-mode thermofield states $\ket{\pb{m}}$ are constructed by pairing the physical eigenstates $\ket{\modal{m}{r^{m}}}$ of the thermal mean-field Hamiltonian $H^m_\text{mf}$ with their auxiliary counterparts, as in \cref{eq:pbm}. 

The tfVSCF method consists of iteratively diagonalizing the thermal mean-field Hamiltonian and updating the physical modals and their thermal weights until self-consistency is reached.
The derivation above proceeds by optimizing the one-mode thermofield states, which implicitly determines the physical modals and their populations. The same working equations for tfVSCF in a finite basis can be obtained by independent variation of the modal coefficients and populations in the Helmholtz free-energy functional, subject to modal orthonormality and population normalization, as shown in Appendix~\ref{appendix:modal_population_variation}.

% ---- End sections/tfvscf.tex ----

\subsection{Thermodynamic properties}

% ---- Begin sections/properties.tex ----
The tfVSCF method provides thermodynamic properties at a given temperature $T$ in the canonical ensemble.
The internal energy follows from the tfVSCF energy expression in \cref{eq:E_tfvscf_expval}, while the von Neumann entropy is obtained from \cref{eq:mode_entropy} together with the diagonal one-mode density operator in \cref{eq:rhom_modalbasis}:
\begin{align}
    U &= \braket{H}_\beta = \bra{\Pb} H \ket{\Pb} = E_\text{tfVSCF} \label{eq:U_prop} \\
    S&= -k_B\tr_{\mathcal H}(\rho\ln\rho)
     =-k_B\sum_m\sum_{r^m}p_{r^m}^m\ln p_{r^m}^m.
    \label{eq:S_entropy_prop}
\end{align}
Further details of the entropy derivation are given in Appendix~\ref{appendix:thermo_props}.
For the thermal populations $p_{r^m}^m$, it is convenient to introduce shifted one-mode partition factors and their product,
\begin{equation}
    z_{\mathrm{shift}}^m = \sum_{r^{m}} \text{e}^{-\beta \Delta \epsilon^{m}_{r^{m}}}, \qquad
    Z_{\mathrm{prod}} = \prod_{m=1}^M z_{\mathrm{shift}}^m, \label{eq:Z_prop}
\end{equation}
with $\Delta \epsilon^{m}_{r^{m}} = \epsilon^{m}_{r^{m}} - \epsilon^{m}_{i^{m}}$, where $\epsilon^{m}_{i^{m}}$ is the lowest thermal mean-field eigenvalue for mode $m$.
The shifted factors satisfy $z_{\mathrm{shift}}^m = \text{e}^{\beta\epsilon_{i^{m}}^{m}}z^m$, where $z^m$ is the unshifted factor from \cref{sec:state_opt}, so that $p_{r^{m}}^{m}=\text{e}^{-\beta\Delta\epsilon_{r^{m}}^{m}}/z_{\mathrm{shift}}^m$ is unchanged by the shift.
Substituting these populations into \cref{eq:S_entropy_prop} gives
\begin{equation}
    S = \frac{1}{T} \sum_m \sum_{r^{m}}  p_{r^{m}}^{m} \Delta \epsilon^{m}_{r^{m}} + k_B \ln Z_{\mathrm{prod}}. \label{eq:S_prop}
\end{equation}

The Helmholtz free energy is then obtained from $F=U-TS$,
\begin{equation}
    F=F_{\mathrm{tfVSCF}}
     = E_\text{tfVSCF} -\sum_m\sum_{r^m}p_{r^m}^m\Delta\epsilon_{r^m}^m
      -k_BT\ln Z_{\mathrm{prod}}.
    \label{eq:F_prop}
\end{equation}
Using the exact relation $F=-k_B T \ln Z$,\cite{kittelThermalPhysics} the corresponding tfVSCF approximation to the physical partition function is
\begin{equation}
    Z_{\mathrm{tfVSCF}}
    =\text{e}^{-\beta F_{\mathrm{tfVSCF}}}
    =\exp\!\left[-\beta\left(
    E_\text{tfVSCF} -\sum_m\sum_{r^m}p_{r^m}^m\Delta\epsilon_{r^m}^m
    \right)\right]Z_{\mathrm{prod}}.
    \label{eq:Z_tfvscf}
\end{equation}
Appendix~\ref{appendix:thermo_props} shows that this expression is also the squared norm of an unnormalized thermofield state constructed from a mean-field Hamiltonian whose expectation value equals $U$. 
This construction retains the energy reference of the physical Hamiltonian $H$.

To compare partition functions with their lowest energies set to zero, we introduce
\begin{equation}
    Z^{\mathrm{rel}}=\text{e}^{\beta E_0}Z
    =\sum_j\text{e}^{-\beta(E_j-E_0)},
    \label{eq:Z_rel}
\end{equation}
where $E_0$ is the exact ground-state energy.
For tfVSCF, shifting the lowest energy of the effective mean-field Hamiltonian to zero gives (see Appendix~\ref{appendix:thermo_props} for derivation) 
\begin{equation}
    Z_{\mathrm{tfVSCF}}^{\mathrm{rel}}
    =Z_{\mathrm{prod}}
    =\prod_{m=1}^M\sum_{r^m}\text{e}^{-\beta\Delta\epsilon_{r^m}^m(T)}.
    \label{eq:Z_tfvscf_rel}
\end{equation}

%The constant volume heat capacity is
%\begin{equation}
%    C_V = \label{eq:Cv_prop},
%\end{equation}
%\noindent $C_V$ needs to be considered more thoroughly.

% ---- End sections/properties.tex ----

\subsection{Connections with VSCF, virtual VSCF, and thermal SCF}
\label{sec:mean_field_connections}

% ---- Begin sections/vscf.tex ----
\label{sec:vscf_limit}
\label{sec:vvscf_connection}
\label{sec:roy_prasad_connection}

The connections to earlier mean-field methods involve different choices. Ordinary VSCF follows from the zero-temperature limit. Assume that the converged tfVSCF solution has a zero-temperature limit with a nondegenerate lowest-energy modal $i^m$ separated from the remaining modals by a positive gap for each mode. Then $p_{r^m}^m\to\delta_{r^m i^m}$ as $\beta\to\infty$, and the physical density becomes the pure Hartree-product density $\rho\to\ket{\Psi_0}\bra{\Psi_0}$, where $\ket{\Psi_0}=\bigotimes_m\ket{\phi_{i^m}^{m,(0)}}$ with the superscript $(0)$ denoting the zero-temperature limit. Each thermal average in \cref{eq:H_mf} becomes an expectation value in the occupied modal, giving the standard VSCF equations with the same active-term convention:\cite{ls_vscf09,vib_str_rev}
\begin{align}
 H_{\mathrm{mf}}^{m,(0)}
 &=\sum_{t\in t_{\mathrm{act}}(m)} c_t h^{m,t}
   \!\!\prod_{m'\in\mathbf m_t\setminus\{m\}}\!\!
   \bra{\phi_{i^{m'}}^{m',(0)}}h^{m',t}\ket{\phi_{i^{m'}}^{m',(0)}},
 \label{eq:vscf_ground_field}\\
 H_{\mathrm{mf}}^{m,(0)}\ket{\phi_{i^{m}}^{m,(0)}}
 &=\epsilon_{i^{m}}^{m,(0)}\ket{\phi_{i^{m}}^{m,(0)}}.
 \label{eq:vscf_ground_equation}
\end{align}
Moreover, $S\to0$ and $F\to E_0^{\mathrm{VSCF}}=\bra{\Psi_0}H\ket{\Psi_0}$.

Virtual VSCF (vVSCF) uses the fixed zero-temperature mean fields.\cite{vvscf} After converging ground-state VSCF, diagonalize each $H_{\mathrm{mf}}^{m,(0)}$ to obtain its occupied and virtual modals and define $\Delta\epsilon_{r^m}^{m,(0)}=\epsilon_{r^m}^{m,(0)}-\epsilon_{i^m}^{m,(0)}$. Keeping these fields and modals fixed, a single thermal population step at each temperature gives
\begin{equation}
 p_{r^{m}}^{m,\mathrm v}(\beta)
 =\frac{\e^{-\beta\Delta\epsilon_{r^{m}}^{m,(0)}}}{z_{\mathrm v}^m},
 \qquad z_{\mathrm v}^m=\sum_{s^{m}}\e^{-\beta\Delta\epsilon_{s^{m}}^{m,(0)}}.
 \label{eq:vvscf_populations}
\end{equation}
No finite-temperature update or rediagonalization of the mean fields is performed. In this sense, vVSCF can be viewed as a non-iterative variant of tfVSCF initialized from ground-state VSCF, avoiding finite-temperature self-consistency iterations.

The vVSCF partition function additionally uses the additive virtual-level approximation to the many-mode energies,
\begin{equation}
 E_{\mathbf r}^{\mathrm v}=E_0^{\mathrm{VSCF}}+\sum_m\Delta\epsilon_{r^{m}}^{m,(0)},
 \label{eq:vvscf_additive_energies}
\end{equation}
with $\mathbf r=(r^1,\ldots,r^M)$. This gives a factorized partition function and an additive free energy,
\begin{equation}
 Z_{\mathrm v}=\e^{-\beta E_0^{\mathrm{VSCF}}}\prod_m z_{\mathrm v}^m,
 \qquad F_{\mathrm v}=E_0^{\mathrm{VSCF}}-k_BT\sum_m\ln z_{\mathrm v}^m.
 \label{eq:vvscf_partition}
\end{equation}
For coupled modes, evaluating the full-Hamiltonian free-energy functional with these populations generally gives a different result from $F_{\mathrm v}$. The resulting thermal density is not, in general, a stationary finite-temperature tfVSCF solution. For uncoupled modes the mean fields do not depend on the populations, and vVSCF and tfVSCF coincide within the chosen basis.

Roy and Durga Prasad formulated their so-called thermal SCF approach for mass-weighted normal coordinates, using a simple additive kinetic energy operator, quartic force fields, and a harmonic-oscillator basis.\cite{royPrasadThermalVSCF2009,banikRoyPrasadThermalAverages2013} The approach determines effective one-mode Hamiltonians by variational optimization of a factorized thermal density matrix, retaining anharmonic effective potentials. Their mean-field equations and free-energy expression appear to coincide with those obtained from the present tfVSCF approach when restricted to the same quartic Hamiltonian and one-mode basis spaces. Corresponding self-consistent solutions would therefore be expected to yield the same thermodynamic properties. The present tfVSCF formulation accommodates general choices of coordinates, one-mode bases, and operators, provided the corresponding Hamiltonian is represented in the SOP form of \cref{eq:sop_hamiltonian}.

% ---- End sections/vscf.tex ----

\section{Implementation}
\label{sec:implementation}

% ---- Begin sections/impl.tex ----
The tfVSCF approach has been implemented in the MidasCpp program\cite{MidasCpp2026100}. The implementation uses the active-term expression in \cref{eq:H_mf} for the thermal mean-field Hamiltonians and the full SOP expression in \cref{eq:E_tfvscf_expval} for the total energy.

For a fully coupled $K$-mode expansion, with fixed one-mode basis sizes and a fixed number of SOP terms per mode combination, the active-term algorithm reduces the cost of constructing all mean-field matrices in one iteration from $O(M^{K+1})$ to $O(M^K)$, compared with evaluating all Hamiltonian terms separately for every mode.\cite{ls_vscf09} Thus, for a two-mode expansion, the scaling is reduced from cubic to quadratic in the number of modes.

Algorithm~\ref{alg:tfvscf} summarizes the self-consistent tfVSCF procedure. The iterative procedure determines a self-consistent stationary solution based on the chosen initial guess. Initial guesses may be constructed from either harmonic modals, modals obtained from diagonalization of the one-mode Hamiltonian, or a previously converged tfVSCF solution. The corresponding thermal populations are, respectively, initialized from harmonic frequencies, one-mode eigenvalues, or previously converged thermal populations.
In practice, tfVSCF calculations are typically performed sequentially at increasing temperatures, using each converged solution as the initial guess for the next temperature. This procedure is supported by an input option and is particularly useful when thermodynamic properties are sought over a temperature range.
\begin{algorithm}[h!]
\caption{Self-consistent tfVSCF calculation}
\label{alg:tfvscf}
\small
\singlespacing
\begin{algorithmic}[1]
    \Require SOP Hamiltonian $H$, one-mode bases, temperatures $T>0$, initial guess, and energy-convergence threshold
    \Ensure Converged tfVSCF states and thermodynamic properties at each requested temperature $T$
    \State Prepare one-mode operator matrices and $t_{\mathrm{act}}(m)$ for all modes $m$ \Comment{\cref{eq:sop_hamiltonian}}
    \For{each $T$}
        \State $\beta \gets 1/(k_BT)$
        \State Initialize modals, eigenvalues and normalized populations for all modes \Comment{\cref{eq:pbm,eq:pmrm}}
        \State Evaluate $\bar h^{m,t}(\beta)$ for all modes \Comment{\cref{eq:thermal_one_mode_average}}
        \State $E_\mathrm{tfVSCF}\gets\sum_t c_t\prod_{m\in\mathbf m_t}\bar h^{m,t}(\beta)$ \Comment{\cref{eq:E_tfvscf_expval}}
        \Repeat
            \State $E_\mathrm{tfVSCF}^\mathrm{old} \gets E_\mathrm{tfVSCF}$
            \For{each $m$}
                \State Construct $H_{\mathrm{mf}}^m$ from the latest $\bar h^{m',t}(\beta)$ for $m'\ne m$ \Comment{\cref{eq:H_mf}}
                \State Diagonalize $H_{\mathrm{mf}}^m$ for orthonormal physical modals $\ket{\modal{m}{r^m}}$ and energies $\epsilon_{r^m}^m$ \Comment{\cref{eq:H_mf_diag}}
                \State $\Delta\epsilon_{r^m}^m \gets \epsilon_{r^m}^m-\epsilon_{i^m}^m$, with $i^m$ the lowest modal \Comment{\cref{eq:Z_prop}}
                \State $z_{\mathrm{shift}}^m\gets\sum_{r^m}\exp(-\beta\Delta\epsilon_{r^m}^m)$ \Comment{\cref{eq:Z_prop}}
                \State $p_{r^m}^m\gets\exp(-\beta\Delta\epsilon_{r^m}^m)/z_{\mathrm{shift}}^m$ \Comment{\cref{eq:pmrm}}
                \State Update $\bar h^{m,t}(\beta)$ using the new modals and populations \Comment{\cref{eq:thermal_one_mode_average}}
            \EndFor
            \State $E_\mathrm{tfVSCF} \gets\sum_t c_t\prod_{m\in\mathbf m_t}\bar h^{m,t}(\beta)$ \Comment{\cref{eq:E_tfvscf_expval}}
        \Until{convergence}
        \State $Z_{\mathrm{prod}}\gets\prod_{m=1}^M z_{\mathrm{shift}}^m$ \Comment{\cref{eq:Z_prop}}
        \State $Z_{\mathrm{tfVSCF}}^{\mathrm{rel}}\gets Z_{\mathrm{prod}}$ \Comment{\cref{eq:Z_tfvscf_rel}}
        \State $U \gets E_\mathrm{tfVSCF}$ \Comment{\cref{eq:U_prop}}
        \State $S\gets\frac{1}{T}\sum_m\sum_{r^m}p_{r^m}^m\Delta\epsilon_{r^m}^m+k_B\ln Z_{\mathrm{prod}}$ \Comment{\cref{eq:S_prop}}
        \State $F\gets U-TS$ \Comment{\cref{eq:F_prop}}
        \State $Z_{\mathrm{tfVSCF}}\gets\exp(-\beta F)$ \Comment{\cref{eq:Z_tfvscf}}
    \EndFor
\label{algo: tfVSCF}
\end{algorithmic}
\end{algorithm}

The physical modals $\ket{\modal{m}{r^m}}$ and their populations $p_{r^m}^m=(w_{r^m}^m)^2$ specify the one-mode thermofield states through \cref{eq:pbm}. The implementation stores these quantities and the thermal one-mode averages $\bar h^{m,t}(\beta)$ defined in \cref{eq:thermal_one_mode_average}. Modes are updated sequentially, so each mean-field matrix uses the latest available averages of the other modes.

Convergence is assumed when the relative change in the total energy between consecutive complete mode sweeps falls below the specified threshold.

The sets $t_{\mathrm{act}}(m)$ are determined once from the SOP Hamiltonian. The total energy is evaluated from the full SOP Hamiltonian using \cref{eq:E_tfvscf_expval}. If the equivalent one-mode expression in \cref{eq:E_tfvscf_mf} is used instead, the inactive contributions must be retained.

%The physically relevant solution is assumed to be the converged solution with the lowest Helmholtz free energy. If several solutions are obtained at a given temperature, their Helmholtz free energies should be compared and the solution with the lowest free energy selected. We have not encountered this situation in the calculations presented in this work.

% ---- End sections/impl.tex ----

\section{Computational details}
\label{sec:computation}

% ---- Begin sections/Computational_details.tex ----
Potential-energy surface construction, vibrational calculations, and the associated thermodynamic analyses were performed using MidasCpp.
Except for \ce{H2O2}, the nuclear kinetic energy was described in mass-scaled normal coordinates by $\hat T_{\mathrm{nuc}} = -\frac{1}{2}\sum_{m=1}^M \frac{\partial^2}{\partial Q_m^2}$, expressed in atomic units. The potential energy surfaces (PESs) for these normal-coordinate calculations were generated using the adaptive density-guided approach (ADGA)\cite{adga2009,genfitbas}.  ADGA is a grid-based method in which single-point calculations are added iteratively in the regions of greatest importance, as assessed from the product of the PES and the vibrational density. Simultaneously, the PES is fitted to the SOP form used in eq. \eqref{eq:sop_hamiltonian}, using polynomials of up to twelfth order. Additional details on ADGA calculations for these systems are provided in Section~S1 of the Supporting Information. 

The structures \ce{HSiX} and \ce{COX2}, where X = F, Cl or Br, were optimized at the frozen-core CCSD(T)/cc-pVTZ level \cite{raghavachariCCSDT1989,dunningCorrelationConsistent1989,woonDunningAlAr1993,wilsonGaKr1999} in ORCA version 6.0\cite{orca_6_0}. All three-mode couplings were included in the PES and single-point energies were evaluated at the same level of theory as the structure optimization. Subsequent vibrational structure calculations were performed in a harmonic oscillator (HO) basis. For the three-mode systems, \ce{HSiX}, 21 basis functions were used for each mode. For the six-mode systems, \ce{COX2}, three functions were used for the highest-frequency mode, the C$=$O stretching mode, while six basis functions were used for the remaining modes. See the Supporting Information for a list of frequencies. 

For \ce{H2O2}, we used the polyspherical coordinates described
by Klinting et al.,\cite{polysphc} including an explicit HOOH
torsional angle. The four-mode-coupled PES was taken from the
same work and combined with the full analytical vibrational
kinetic-energy operator used in the reference calculations
of Bader et al.\cite{bader_vibrationally_2023}
The PES contains polynomial terms and Gaussian functions of
the torsional coordinate, while the kinetic-energy operator
contains inverse-coordinate and trigonometric factors and mixed
derivatives.
Each coordinate was represented by 100 B-spline functions
of order 12. We refer to Refs.~54--55 for further details on coordinates, bounds, basis, and operators.

Geometry optimizations of both cis- and trans-isoprene were performed in ORCA at the frozen-core RI-MP2/cc-pVDZ level.\cite{weigendRIMP21998,dunningCorrelationConsistent1989}
VSCF, tfVSCF and VCC[3]\cite{vcc,genvcc09} calculations were performed with separate two-mode coupled PESs for the cis and trans conformers, using a B-spline basis of maximum order 20 and density $\rho =0.8$. The number of basis functions for each mode is $N = \rho(a - b)$, where $a$ and $b$ are the right and left boundaries of the one-mode potential, as determined automatically in ADGA.\cite{bsplinevib} 

Structure optimizations and single-point evaluations for all polycyclic aromatic hydrocarbons (PAHs) considered were performed using the semi-empirical extended tight-binding model GFN2-xTB version 6.3.3.\cite{xtb, Bannwarth2019} The compounds considered for this study can be found in Section~S3 of the Supporting Information. tfVSCF calculations were done with a two-mode coupled PES in a B-spline basis of maximum order 10 and density 0.8. All tfVSCF calculations for the PAHs were obtained on the Grendel Linux cluster\cite{grendel}, using a single core of an Intel Xeon Platinum 8358 processor. 

For all compounds, the structure optimizations used an energy convergence threshold of  $5\times10^{-6}$ hartree. All correlated calculations in ORCA were based on tightly converged SCF references with an energy convergence threshold of $10^{-8}$ hartree.

For all tfVSCF calculations, partition functions were computed according to \cref{eq:Z_tfvscf_rel} while internal energy $U$, entropy $S$ and free energy $F$ were computed according to \cref{eq:U_prop}, \eqref{eq:S_prop} and \eqref{eq:F_prop} respectively.

% ---- End sections/Computational_details.tex ----

\section{Results and discussion}
\label{sec:results}

% ---- Begin sections/results.tex ----
\subsection{Comparison with vVSCF and FVCI}{\label{sec:comp_vVSCF}}
In this section, we compare the tfVSCF method with the vVSCF method discussed in Section \ref{sec:vvscf_connection}. For this purpose, we consider the systems \ce{HSiX} and \ce{COX2} with X = F, Cl or Br. Within the chosen finite vibrational basis, the full VCI (FVCI)\cite{vib_str_rev, bowman_VCI} spaces contain $9\,261$ and $23\,328$ configurations for the three- and six-mode systems, respectively, allowing the complete vibrational spectra to be computed for the chosen PES. The resulting FVCI energy levels therefore provide reference partition functions and thermodynamic properties for assessing the mean-field approximation within that basis. Convergence with respect to basis size must be assessed separately, particularly at higher temperatures.

The shifted vVSCF partition functions were obtained by setting $E_0^{\mathrm{VSCF}}=0$ in \cref{eq:vvscf_additive_energies} and evaluating the partition function using \cref{eq:vvscf_partition}. These values are compared with the shifted FVCI partition function, defined as $Z^{\mathrm{FVCI}}_{\mathrm{shift}} =  \sum_r \exp({-\beta (\epsilon_r - E_0^{\mathrm{FVCI}})})$, where $E_0^{\mathrm{FVCI}}$ denotes the lowest FVCI energy eigenvalue. Thermodynamic properties for vVSCF and FVCI were calculated based on the standard expressions\cite{kittelThermalPhysics} $U = k_BT^2 \left( \partial \ln Z/\partial T \right)$, $S = k_B \ln Z + U/T$ and $F = -k_BT \ln Z$ using non-shifted partition functions. 

\begin{figure}[h!]
    \centering
    \includegraphics[width=\linewidth]{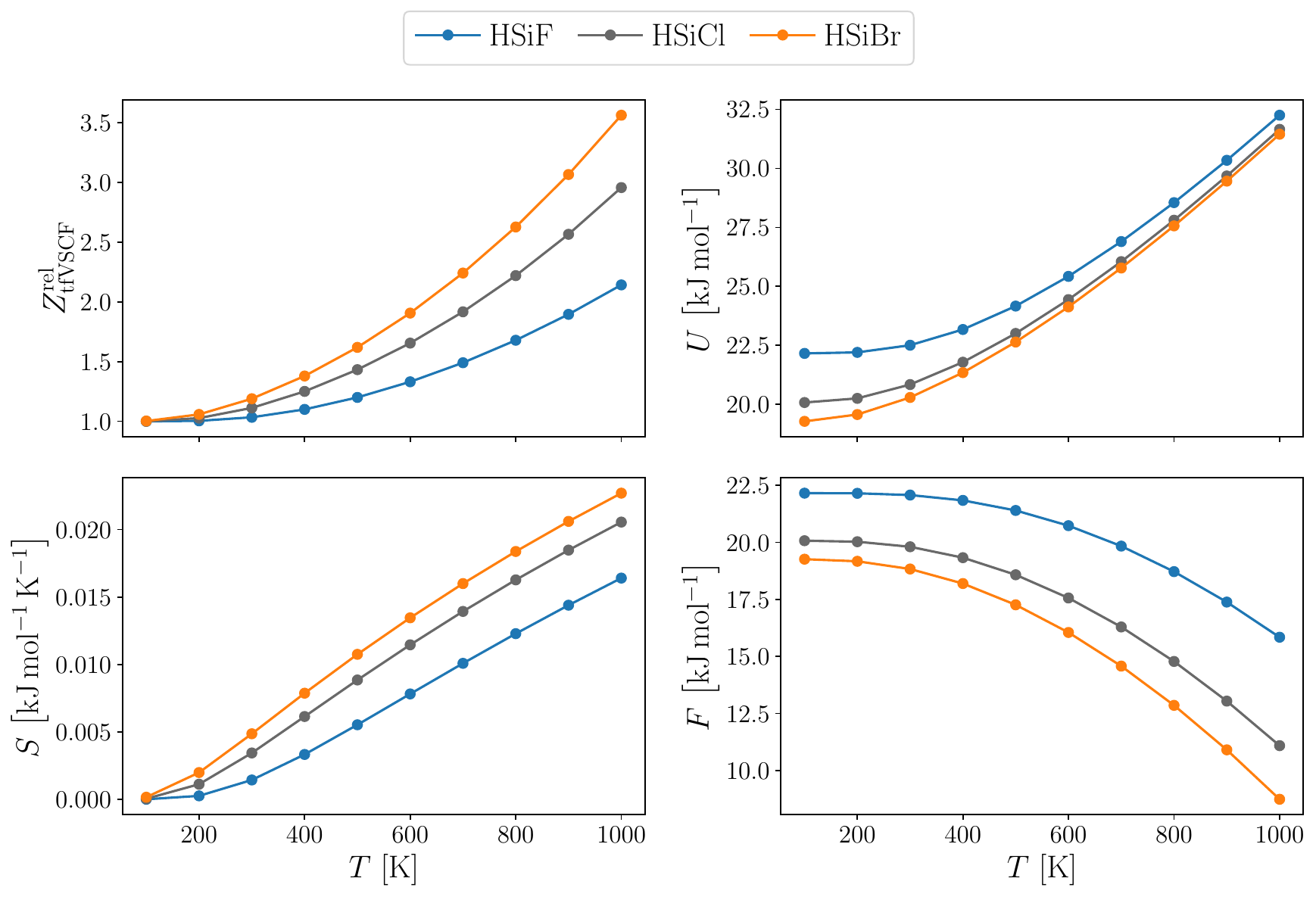}
    \caption{Temperature dependence of the tfVSCF shifted partition function $Z_{\mathrm{tfVSCF}}^{\mathrm{rel}}=Z_{\mathrm{prod}}$, internal energy $U$, entropy $S$, and Helmholtz free energy $F$ for the three-mode systems \ce{HSiX}, with X = F, Cl, and Br. The partition function is defined in \cref{eq:Z_tfvscf_rel}; $U$ and $F$ retain the energy reference of the physical Hamiltonian.}
    \label{fig:tfvscf_props_HSiX}
\end{figure}

\begin{figure}[h]
    \centering
    \includegraphics[width=\linewidth]{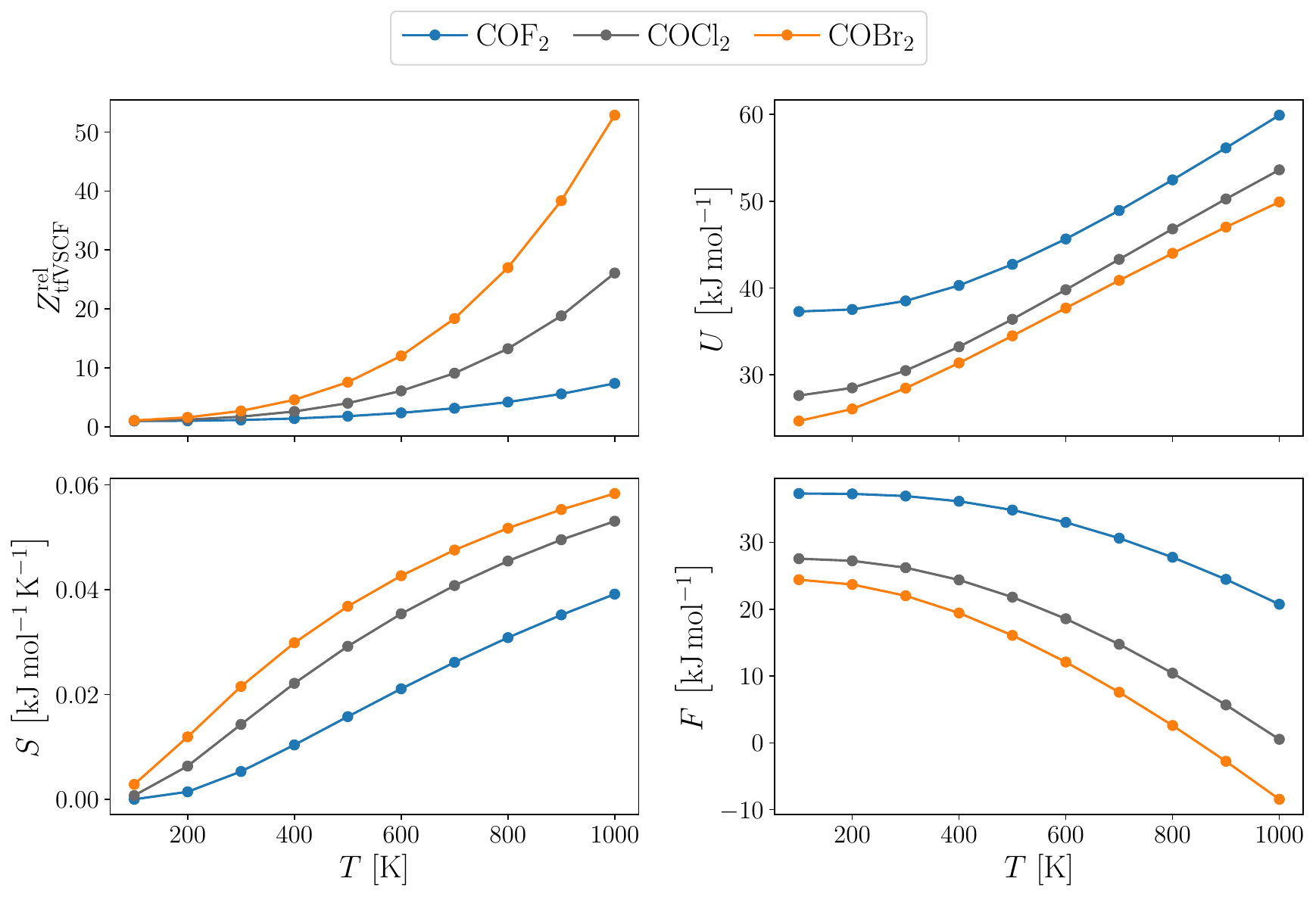}
    \caption{Temperature dependence of the tfVSCF shifted partition function $Z_{\mathrm{tfVSCF}}^{\mathrm{rel}}=Z_{\mathrm{prod}}$, internal energy $U$, entropy $S$, and Helmholtz free energy $F$ for the six-mode systems \ce{COX2}, with X = F, Cl, and Br. The partition function is defined in \cref{eq:Z_tfvscf_rel}. $U$ and $F$ retain the energy reference of the physical Hamiltonian.}
    \label{fig:tfvscf_props_COX2}
\end{figure}

The tfVSCF thermodynamic properties for the three-mode and six-mode systems are shown in Figures~\ref{fig:tfvscf_props_HSiX} and~\ref{fig:tfvscf_props_COX2}, respectively. 
As expected, the shifted partition function $Z_{\mathrm{tfVSCF}}^{\mathrm{rel}}$, internal energy $U$, and entropy $S$ increase with temperature. Several vibrational modes soften with increasing halogen mass, whereas the highest-frequency mode changes comparatively little (Tables~S2 and~S3 in Section~S2 of the Supporting Information). This makes vibrational excitation more accessible and leads to larger values of $Z_{\mathrm{tfVSCF}}^{\mathrm{rel}}$ and $S$ for the heavier halogen species, with the partition function reaching approximately $50$ for \ce{COBr2} at $1000\,\mathrm{K}$. The increasing entropic contribution $TS$ outweighs the rise in $U$, causing the Helmholtz free energy $F=U-TS$ to decrease and become negative for \ce{COBr2} within the investigated temperature range. 

\begin{figure}[h]
    \centering
    \includegraphics[width=1\linewidth]{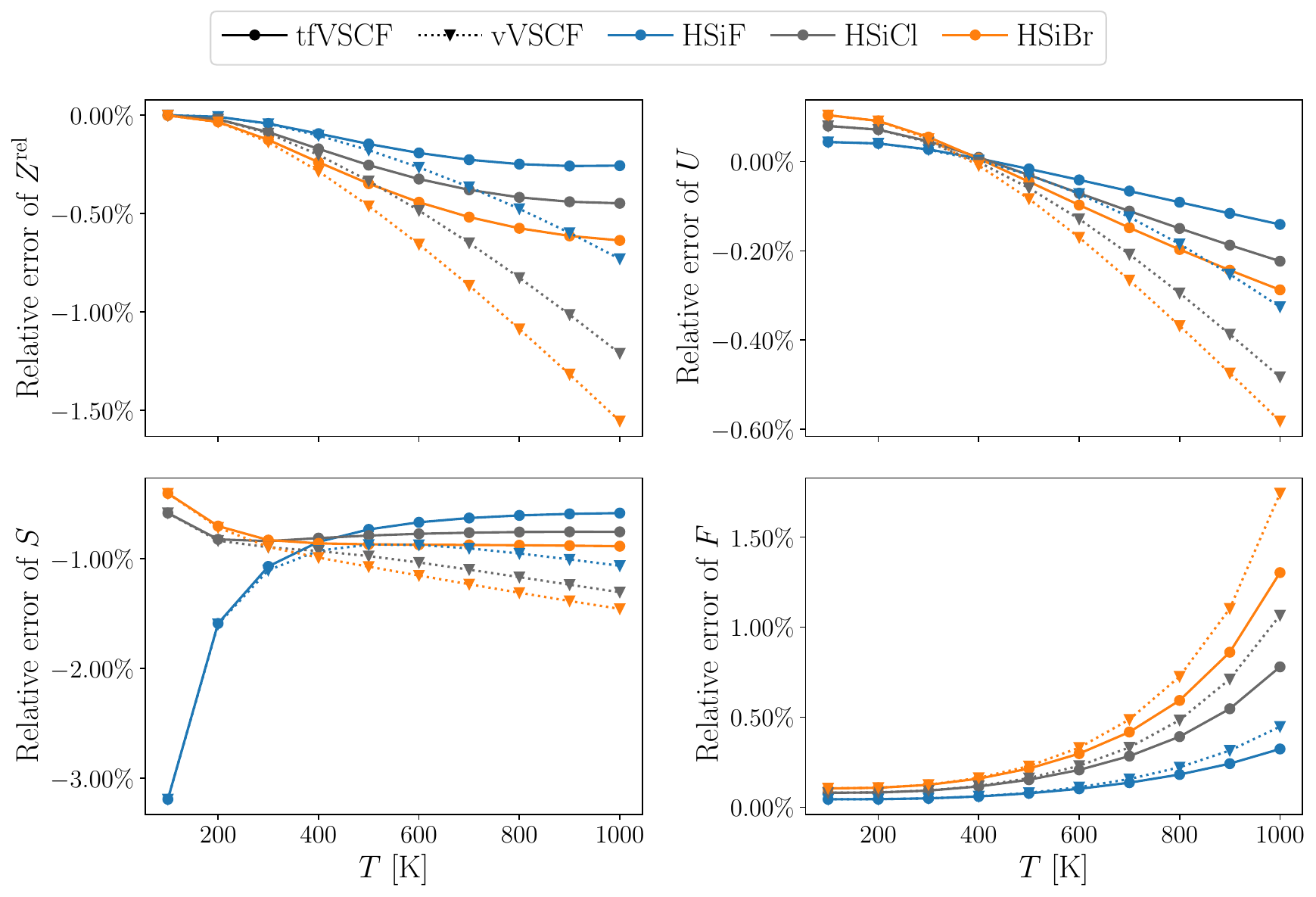}
    \caption{Relative errors (\%) in $Z^{\mathrm{rel}}$, $U$, $S$, and $F$ for tfVSCF and vVSCF relative to FVCI, as functions of temperature for the three-mode systems \ce{HSiX}, with X = F, Cl, and Br. For the partition functions, the error is $100\times (Z^{\mathrm{rel}}-Z^{\mathrm{FVCI}}_{\mathrm{shift}})/Z^{\mathrm{FVCI}}_{\mathrm{shift}}$, and the other errors are defined analogously using their respective FVCI values. The shifted partition functions follow \cref{eq:Z_tfvscf_rel,eq:vvscf_partition} for tfVSCF and vVSCF, respectively, with the ground-state energy factor removed from the latter. $U$ and $F$ retain the energy reference of the physical Hamiltonian.}
    \label{fig:HSiX rel error}
\end{figure}

Turning to the comparison of tfVSCF and vVSCF, we use FVCI as the reference. Figure~\ref{fig:HSiX rel error} shows the relative errors in the calculated properties for the three-mode systems. For both tfVSCF and vVSCF, the errors in the partition function and free energy generally increase with temperature and halogen mass, whereas the errors in internal energy and entropy show a more varied temperature dependence.
Both tfVSCF and vVSCF underestimate the partition function and entropy. While mode coupling is included at the mean-field level, intermode correlation is neglected, resulting here in fewer thermally accessible states than in FVCI. The internal energy is overestimated at low temperatures, where the ground state dominates, but underestimated at higher temperatures. The positive low-temperature deviation reflects the higher VSCF ground-state energy, whereas the thermal increase in internal energy is underestimated relative to FVCI. The tfVSCF reference energy is discussed further in Section~\ref{sec:res_isoprene}. 

\begin{figure}[h]
    \centering
    \includegraphics[width=1\linewidth]{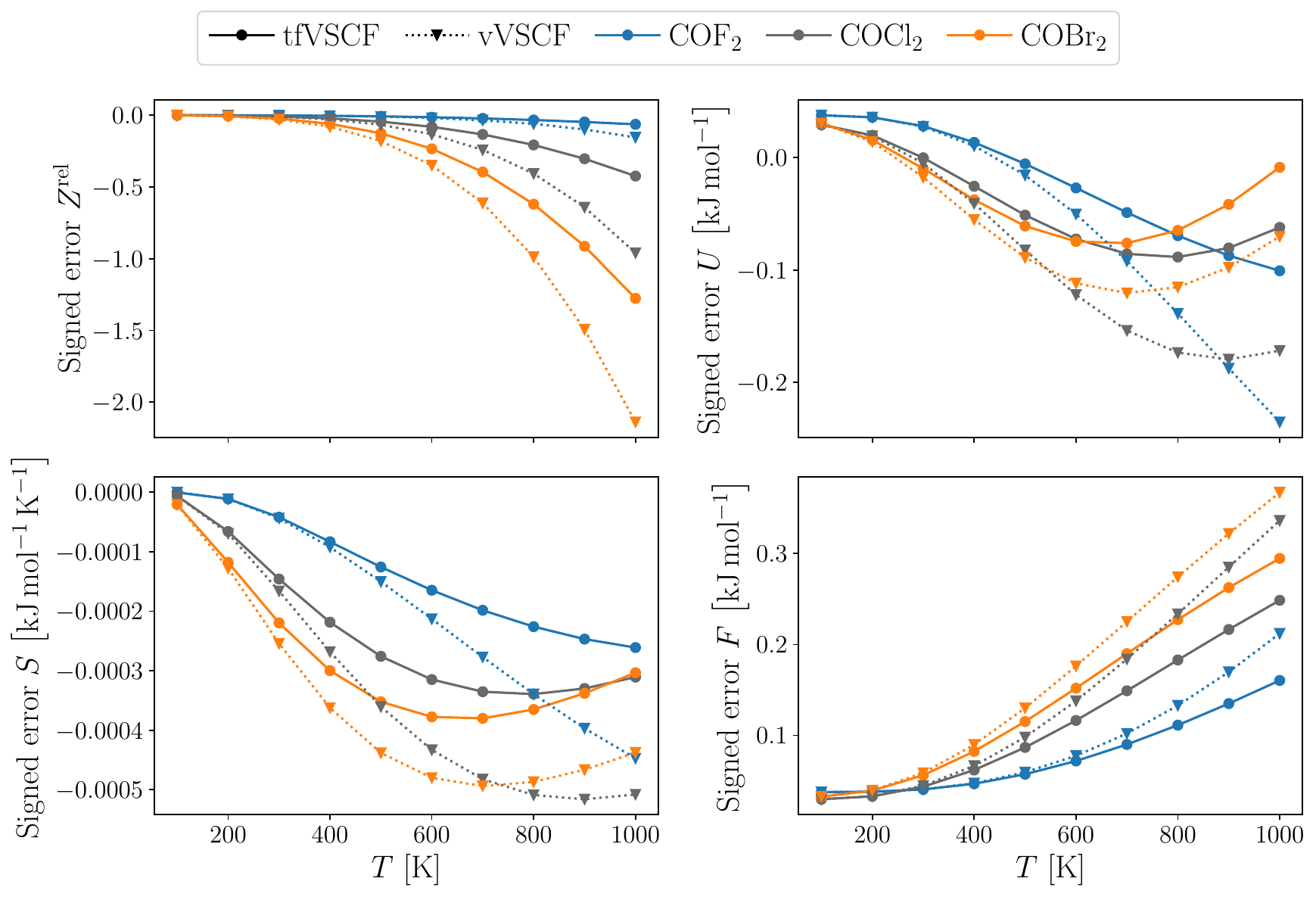}
    \caption{Signed errors in $Z^{\mathrm{rel}}$, $U$, $S$, and $F$ for tfVSCF and vVSCF relative to FVCI, as functions of temperature for the six-mode systems \ce{COX2}, with X = F, Cl, and Br. Each error is the calculated value minus the corresponding FVCI value. The shifted partition functions follow \cref{eq:Z_tfvscf_rel,eq:vvscf_partition} for tfVSCF and vVSCF, respectively, with the ground-state energy factor removed from the latter. The properties $U$ and $F$ retain the energy reference of the physical Hamiltonian; the units of the errors are given on the axes.}
    \label{fig:COBr2 abs error}
\end{figure}

The signed errors in the properties of the six-mode systems shown in Figure \ref{fig:COBr2 abs error} generally follow the same trends as those observed for the three-mode systems. In all cases, tfVSCF remains closer to the FVCI reference than vVSCF.

Overall, the results for the three- and six-mode systems show that tfVSCF generally yields smaller errors than vVSCF throughout the studied temperature range, supporting the benefit of optimizing the mean fields at each temperature. For the systems considered here, the errors in $U$ and $F$ remain below $1\,\mathrm{kJ\,mol^{-1}}$ in magnitude, while the relative errors in $Z^{\mathrm{rel}}$, $U$, and $S$ remain within a few percent. 

Across the three- and six-mode systems, Table~\ref{tab:tfvscf_fracs} shows that tfVSCF recovers 99.14--99.96\% of the FVCI shifted partition functions at $300\,\mathrm{K}$ and 97.64--99.74\% at $1000\,\mathrm{K}$. The corresponding entropy recovery is 98.93--99.22\% and 99.11--99.48\%, respectively. Relative to each method's zero-temperature limit, tfVSCF recovers 98.96--99.22\% of the thermal increase in internal energy at $300\,\mathrm{K}$ and 99.10--99.84\% at $1000\,\mathrm{K}$.
\begin{table}[h]
    \centering
\caption{Ratios of tfVSCF to FVCI properties for \ce{HSiX} and \ce{COX2} (X = F, Cl, Br).}
\label{tab:tfvscf_fracs}

    \renewcommand{\arraystretch}{1.5}
    \begin{tabular}{c c c c c c c }
    \textbf{T = 0 K} & \ce{HSiF} & \ce{HSiCl} & \ce{HSiBr} & \ce{COF2} & \ce{COCl2} & \ce{COBr2}  \\
    \hline
    \hline
    $E_0^{\mathrm{tfVSCF}}/E_0^{\mathrm{FVCI}}$ & $1.0004$ & $1.0008$ & $1.0010$ & $1.0010$ & $1.0011$ & $1.0013$ \\
    \textbf{T = 300 K} & & & & & &  \\
    \hline
    $Z^{\mathrm{rel}}_{\mathrm{tfVSCF}}/Z^{\mathrm{FVCI}}_{\mathrm{shift}}$ & $0.9996$ & $0.9991$ & $0.9987$ & $0.9988$& $0.9949$ & $0.9914$ \\
    $(U - E_0^{\mathrm{tfVSCF}})/(U^{\mathrm{FVCI}} -E_0^{\mathrm{FVCI}}) $ & $0.9898$ & $0.9916$ & $0.9913$ & $0.9922$& $0.9899$& $0.9896$ \\
    $S/S^{\mathrm{FVCI}}$ & $0.9893$ & $0.9916$ & $0.9917$ & $0.9922$ &$0.9899$ & $0.9899$\\
    $F_{\mathrm{tfVSCF}}/F^{\mathrm{FVCI}}$ & $1.0005$ & $1.0009$ & $1.0012$ & $1.0011$& $1.0017$ & $1.0026$\\
    \textbf{T = 1000 K} & & & & & &  \\
    \hline
    $Z^{\mathrm{rel}}_{\mathrm{tfVSCF}}/Z^{\mathrm{FVCI}}_{\mathrm{shift}}$ & $0.9974$ & $0.9955$ & $0.9936$ & $0.9915$& $0.9840$& $0.9764$ \\
    $(U - E_0^{\mathrm{tfVSCF}})/(U^{\mathrm{FVCI}} -E_0^{\mathrm{FVCI}})$ & $0.9946$ & $0.9926$ & $0.9910$ &$0.9939$& $0.9965$& $0.9984$ \\
    $S/S^{\mathrm{FVCI}}$ & $0.9941$ & $0.9924$ & $0.9911$ & $0.9934$ & $0.9942$ & $0.9948$ \\
    $F_{\mathrm{tfVSCF}}/F^{\mathrm{FVCI}}$ & $1.0032$ & $1.0078$ & $1.0130$ & $1.0078$& $1.8876$ & $0.9663$\\
    \hline
    \end{tabular}
\par\smallskip
\begin{minipage}{\linewidth}
\footnotesize\singlespacing\raggedright
The finite-temperature ratios compare $Z^{\mathrm{rel}}$, $U(T)-U(0)$, $S$, and $F$, where $F$ retains the energy reference of the physical Hamiltonian. $E_0^{\mathrm{tfVSCF}}$ is the tfVSCF internal energy at $T=0$ K, which is equal to the VSCF energy as discussed in Section~\ref{sec:vscf_limit} and $E_0^{\mathrm{FVCI}}$ is the ground state FVCI energy.
\end{minipage}
\end{table}

Relative errors in the Helmholtz free energy require separate consideration because the free energies of some six-mode systems approach or cross zero on the adopted energy scale. For the three-mode systems, tfVSCF overestimates the FVCI free energies by 0.05--0.12\% at $300\,\mathrm{K}$ and 0.32--1.30\% at $1000\,\mathrm{K}$. For the six-mode systems, the absolute differences at $1000\,\mathrm{K}$ are approximately 0.160, 0.249, and $0.295 \,\mathrm{kJ\,mol^{-1}}$ for \ce{COF2}, \ce{COCl2}, and \ce{COBr2}, respectively. The particularly large relative error of 88.76\% for \ce{COCl2} arises because its FVCI free energy is close to zero at this particular temperature. Nevertheless, tfVSCF and FVCI predict very similar temperature dependence of the free energy.

Basis-set incompleteness, correlation beyond CCSD(T), neglected core correlation, and omitted relativistic and Born--Oppenheimer corrections can all lead to errors on the $\mathrm{cm^{-1}}$ scale in harmonic vibrational frequencies at the frozen-core CCSD(T)/cc-pVTZ level.\cite{martinKesharwaniHarmonicFrequencies2014,kartonMartinW4Spectroscopy2010} We use this scale to explore how such frequency errors translate into changes in thermodynamic properties. Using standard harmonic expressions with the computed harmonic frequencies shifted by $\pm 10\,\mathrm{cm^{-1}}$ would change the free energies of the six-mode systems by approximately $0.4$--$0.5\,\mathrm{kJ\,mol^{-1}}$ at $300\,\mathrm{K}$ and $0.6$--$1.3\,\mathrm{kJ\,mol^{-1}}$ at $1000\,\mathrm{K}$, compared with tfVSCF--FVCI differences of $0.04$--$0.06$ and $0.16$--$0.30\,\mathrm{kJ\,mol^{-1}}$, respectively. Taken together, the differences between tfVSCF and FVCI are modest compared with the sensitivity to residual errors in the vibrational frequencies. This comparison illustrates that errors in the underlying potential can be at least as important as the mean-field approximation for the systems considered.

 %%%%%%%%%%%%%%%%%%%%%%%%%%%%%%%%%%%%%

\FloatBarrier

\subsection[Hydrogen peroxide]{Hydrogen peroxide}
\label{sec:res_h2o2}

Hydrogen peroxide illustrates the use of tfVSCF with a more general
SOP Hamiltonian in internal coordinates, i.e., beyond a simple
kinetic-energy operator and a potential containing only polynomial
coordinate factors. We also examine how vVSCF and tfVSCF can be combined
to select modal spaces and optimize modals
for subsequent correlated calculations.

\begin{figure}[!htbp]
  \centering
  \includegraphics[width=\linewidth]{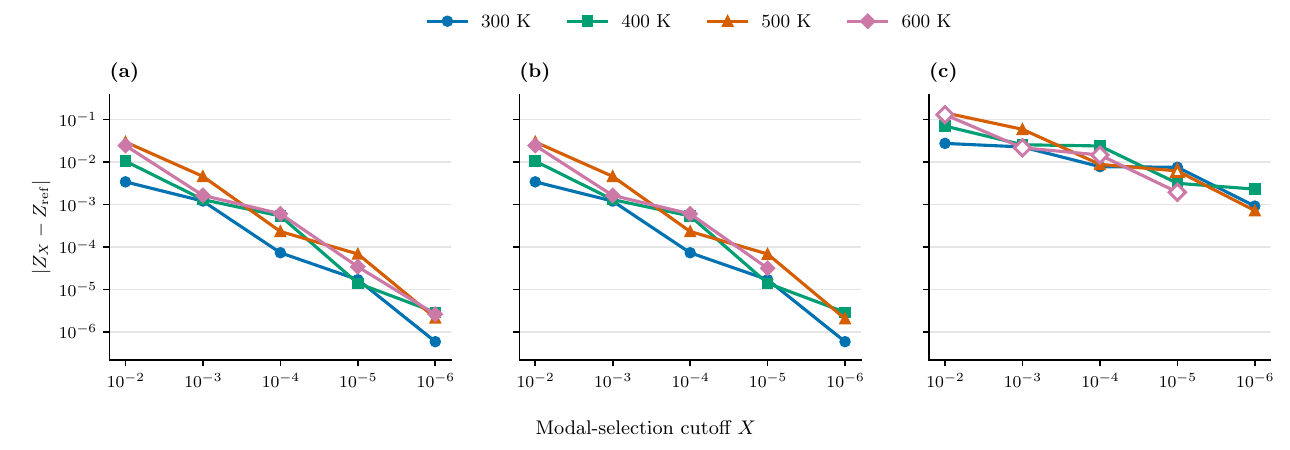}
  \caption{Modal-space convergence of the shifted partition function $Z$ for \ce{H2O2} at 300--600 K as the selection cutoff $X$ decreases from left to right. Panels show $|Z_X-Z_{\mathrm{ref}}|$ for (a) tfVSCF relative to the reference retaining all 100 modals per mode in the chosen primitive basis, and (b) tfVSCF and (c) FVCI relative to their respective $N=14000$ results, corresponding to the largest space selected for any temperature studied. Modal counts and partition-function definitions are given in Table~\ref{tab:h2o2_thermal}. The 600 K points at $X=10^{-6}$ in (b,c) have zero deviation and are omitted. Open FVCI symbols indicate an independently validated recovered spectrum for the selected or reference calculation. All eigenstates of each selected FVCI space are included; these finite-space references do not establish a full FVCI limit.}
  \label{fig:h2o2-Z-convergence}
\end{figure}

We first examined convergence with respect to the number of modals
included in the thermal populations. At each temperature, vVSCF was
used to define a sequence of modal spaces, specified by the vector of
modal counts $(n^1,\ldots,n^M)$. We compare vVSCF, tfVSCF, and FVCI
using these modal counts. For vVSCF and tfVSCF, we also compare with
calculations retaining all 100 modals per mode in the chosen primitive
basis, corresponding to a product space of $100^6=10^{12}$ states.
For each mode, we selected the smallest number of modals, with
$n^m\geq2$, for which the sum of omitted vVSCF Boltzmann factors
satisfied $\sum_{r^m=n^m}^{99}\exp[-\beta\Delta\epsilon_{r^m}^m(0)]<X$.
Here, the modals are indexed from 0 to 99 in order of increasing
zero-temperature mean-field energy, and $X$ is the selection threshold.
Thresholds from $10^{-2}$ to $10^{-6}$ were considered. The tfVSCF
modals and populations were then optimized independently for each set
of modal counts.
Unlike the fixed harmonic-oscillator product spaces used in Section~\ref{sec:comp_vVSCF}, the FVCI calculations here were performed in the corresponding product spaces of the tfVSCF modals, with dimension $N=\prod_m n^m$, resulting in a temperature-dependent FVCI basis.
As the temperature increases and the selection threshold is tightened,
the selected product spaces grow from $N=224$ at $T=300\,\mathrm{K}$
and $X=10^{-2}$ to a maximum of $N=14000$ at $T=600\,\mathrm{K}$
and $X=10^{-6}$.
The complete data are given in Section~S4
of the Supporting Information. The convergence of the shifted partition
function $Z$ is shown in Figure~\ref{fig:h2o2-Z-convergence}(a). The results
for $U$, $S$, and $F$ in Figure~S2 follow broadly
similar trends. 
Tightening the selection threshold brings the tfVSCF results close to the reference retaining all 100 modals per mode, showing that only a small fraction of the available modals is needed to converge the thermal properties within the chosen primitive basis. Retaining all modals is affordable for tfVSCF, but the reduced modal spaces are what make the FVCI calculations feasible.

Figures~\ref{fig:h2o2-Z-convergence}(b) and \ref{fig:h2o2-Z-convergence}(c)
compare the convergence of $Z$ for tfVSCF and FVCI, respectively, against
their own results in the common $N=14000$ reference space, with modal
counts $(7,2,5,2,5,20)$ at all four temperatures. The tfVSCF modals are
optimized separately at each temperature and used in the corresponding
FVCI calculation.
% The 300 K reference uses the colleague's complete, normally terminated
% native spectrum; see external_300K_reference in the numerical provenance.
The corresponding comparisons for $U$, $S$,
and $F$ in Figure~S3 show broadly similar
behaviour. FVCI exhibits slower convergence because the
selection criterion targets mean-field thermal populations rather than
intermode correlation. Configurations contributing to a correlated state
may enter at different thresholds. FVCI may therefore require more
modals than tfVSCF to achieve the same accuracy relative to their
respective finite-space references.

Table~\ref{tab:h2o2_thermal} compares vVSCF and tfVSCF with FVCI in the common reference spaces specified in the table note.
As shown by the convergence study above, the tfVSCF properties in these spaces are already close to those obtained with all $100$ modals per mode, whereas the FVCI results depend more strongly on the selected modal space and should be regarded as finite-space references.
Given the challenging anharmonic nature of the problem, both vVSCF and tfVSCF give results surprisingly close to these FVCI references.
At $300\,\mathrm{K}$, the absolute relative deviations of tfVSCF in $Z^{\mathrm{rel}}$, $U-E_0$, $S$, and $F-E_0$ are approximately 1.8\%, 5.7\%, 3.3\%, and 2.0\%, respectively. At $600\,\mathrm{K}$, the corresponding deviations are 4.5\%, 4.5\%, 3.7\%, and 3.2\%.
Both methods underestimate the shifted partition function, the thermal increase in internal energy, and the entropy, and correspondingly give less negative shifted free energies.
These deviations are slightly smaller for tfVSCF, so thermal optimization gives a modest improvement over vVSCF.

% Numerical source: h2o2-thermal-properties-provenance.json, updated 2026-12-15.
% Reference sources: manuscript-reference-results-20261215.json in the dated update archive;
% 300 K from the colleague native spectrum; 400/500 K native and 600 K recovered local references.
% U-E0 and F-E0 use physical TF and FVCI values from these reports.
% TF uses the same ordinary optimized T=0 VSCF reference at every temperature.
% vVSCF uses the additive modal-gap values; Z uses the modal products/FVCI.
% See manuscript_table in h2o2-thermal-properties-provenance.json.
\begin{table}[!htbp]
\centering
\caption{Vibrational partition functions and thermodynamic properties of \ce{H2O2} at 300--600 K.}
\label{tab:h2o2_thermal}

\small
\setlength{\tabcolsep}{4pt}
\renewcommand{\arraystretch}{1.1}
\begin{tabular}{cccccc}
\hline
\hline
$T$ & Method & $Z^{\mathrm{rel}}$ & $U-E_0$ & $S$ & $F-E_0$ \\
\hline
300 & vVSCF & 2.510 & 1.171 & 11.556 & -2.296 \\
 & tfVSCF & 2.511 & 1.172 & 11.560 & -2.296 \\
 & FVCI & 2.557 & 1.243 & 11.949 & -2.342 \\
\hline
400 & vVSCF & 2.951 & 2.216 & 14.537 & -3.599 \\
 & tfVSCF & 2.952 & 2.218 & 14.543 & -3.600 \\
 & FVCI & 3.036 & 2.348 & 15.103 & -3.693 \\
\hline
500 & vVSCF & 3.501 & 3.631 & 17.680 & -5.209 \\
 & tfVSCF & 3.503 & 3.634 & 17.689 & -5.210 \\
 & FVCI & 3.637 & 3.829 & 18.393 & -5.367 \\
\hline
600 & vVSCF & 4.180 & 5.380 & 20.859 & -7.136 \\
 & tfVSCF & 4.185 & 5.386 & 20.874 & -7.139 \\
 & FVCI & 4.383 & 5.641 & 21.687 & -7.372 \\
\hline
\hline
\end{tabular}
\par\smallskip
\begin{minipage}{\linewidth}
\footnotesize\singlespacing\raggedright
$T$ is in $\mathrm{K}$, $U-E_0$ and $F-E_0$ are in $\mathrm{kJ\,mol^{-1}}$, and $S$ is in $\mathrm{J\,mol^{-1}\,K^{-1}}$; $Z^{\mathrm{rel}}$ is dimensionless. The reference spaces use modal counts $(7,2,5,2,5,20)$, with $N=14000$, at all four temperatures. The tfVSCF modals are optimized separately at each temperature and used in FVCI. The shifted partition functions follow \cref{eq:vvscf_partition} for vVSCF, with the ground-state energy factor removed, \cref{eq:Z_tfvscf_rel} for tfVSCF, and \cref{eq:Z_rel} with the lowest eigenvalue in the selected space for FVCI. The vVSCF values of $U$ and $F$ use the additive virtual-level approximation in \cref{eq:vvscf_additive_energies}. For vVSCF and tfVSCF, $E_0$ is the ordinary VSCF ground-state energy optimized at $T=0$ and used as a fixed reference for all temperatures; for FVCI, it is the lowest eigenvalue in the selected space. These FVCI results are exact within each selected product space.
\end{minipage}
\end{table}

The comparatively good performance of both vVSCF and tfVSCF may partly
reflect their description of the low-lying torsional spectrum, including
the ground-state tunneling splitting. Table~S8
in the Supporting Information lists the first five excitation energies
for the $600\,\mathrm{K}$ comparison. In the vVSCF and tfVSCF spectra,
these excitations involve only the torsional mode, and their energies
differ from the five lowest FVCI excitation energies by less than
$25\,\mathrm{cm^{-1}}$. The lowest excitation energy is 9.97, 9.39, and
$9.52\,\mathrm{cm^{-1}}$ for FVCI, vVSCF, and tfVSCF, respectively.
The ground state and first five excited FVCI states carry approximately
97.7\% of the population at $300\,\mathrm{K}$ and 76.1\% at
$600\,\mathrm{K}$, supporting their importance.
This close agreement in the low-lying excitation
energies helps explain the good thermodynamic performance of both
mean-field methods in this case, although comparable VSCF accuracy cannot
generally be assumed for excitation energies and tunneling splittings
involving multiple coupled large-amplitude motions.

\FloatBarrier
\subsection{Isoprene}{\label{sec:res_isoprene}}

Isoprene is a reactive hydrocarbon estimated to account for 44\% of the annual global natural emissions of non-methane volatile organic compounds (VOCs) on a carbon basis.\cite{Isoprene_emissions} It is believed to be the starting point for a range of complex oxidation reactions, many of which are not yet completely understood.\cite{isoprene_reactions, isoprene_reactions2} Accurate determination of the relative free energies, and consequently population ratios, of the cis and trans conformers is therefore of interest, as the two conformers might exhibit different reactivity and distinct reaction pathways. Franke and Douberly\cite{isoprene_rotamers} presented a computational study of the relative free energies of the isoprene conformers. We initiated our optimizations from their reported structures and used isoprene to demonstrate the application of tfVSCF to free-energy calculations for double-well many-mode systems.

\begin{figure}[!htbp]
    \centering
    \includegraphics[width=0.5\linewidth]{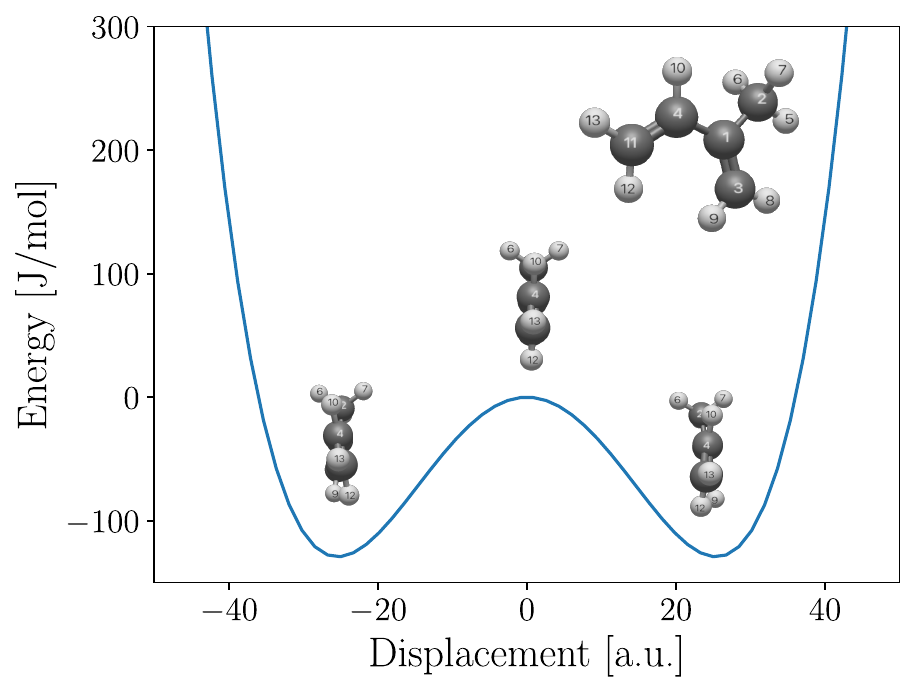}
    \caption{Potential energy surface of the lowest-frequency vibrational mode $m_0$ of cis-isoprene as a function of displacement along the mass-scaled normal coordinate}
    \label{fig:DW}
\end{figure}

Using zero-based mode numbering, we denote the out-of-plane mode by $m_0$. In the cis conformer, this lowest-frequency mode corresponds to torsion about the central C--C bond and exhibits a double-well potential (see Figure \ref{fig:DW}), which cannot be adequately described by the harmonic oscillator approximation. The trans conformer has a single-well potential along the corresponding torsional coordinate.

\begin{figure}[!htbp]
    \centering
    \includegraphics[width=1\linewidth]{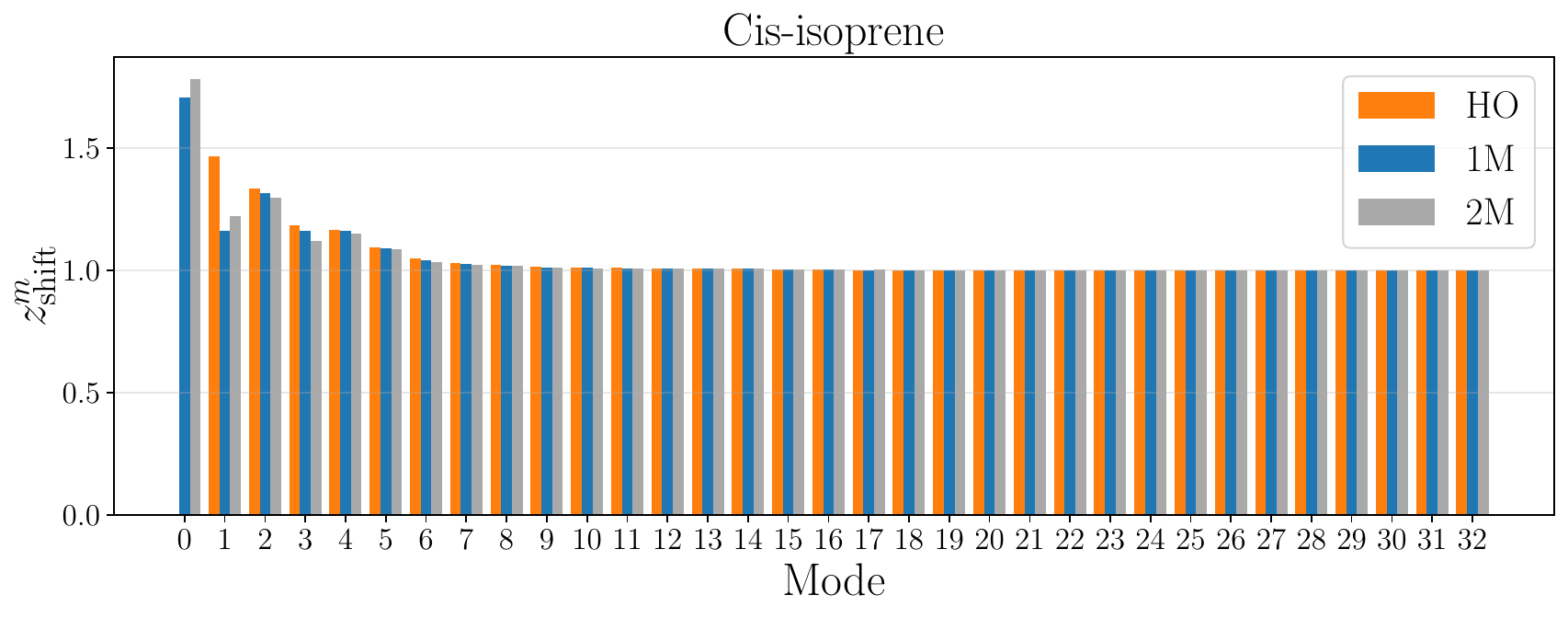}
    \caption{Shifted one-mode partition functions $z_{\mathrm{shift}}^m$, defined in \cref{eq:Z_prop}, for cis-isoprene at $T=298.15\,\mathrm{K}$. HO denotes the harmonic approximation, 1M the uncoupled anharmonic potential, and 2M the potential including pairwise mode couplings, treated with tfVSCF. Modes are numbered from zero. The HO bar for $m_0$ is omitted because the harmonic frequency of this mode is imaginary.}
    \label{fig:cis_zm}
\end{figure}

\begin{figure}[!htbp]
    \centering
    \includegraphics[width=1\linewidth]{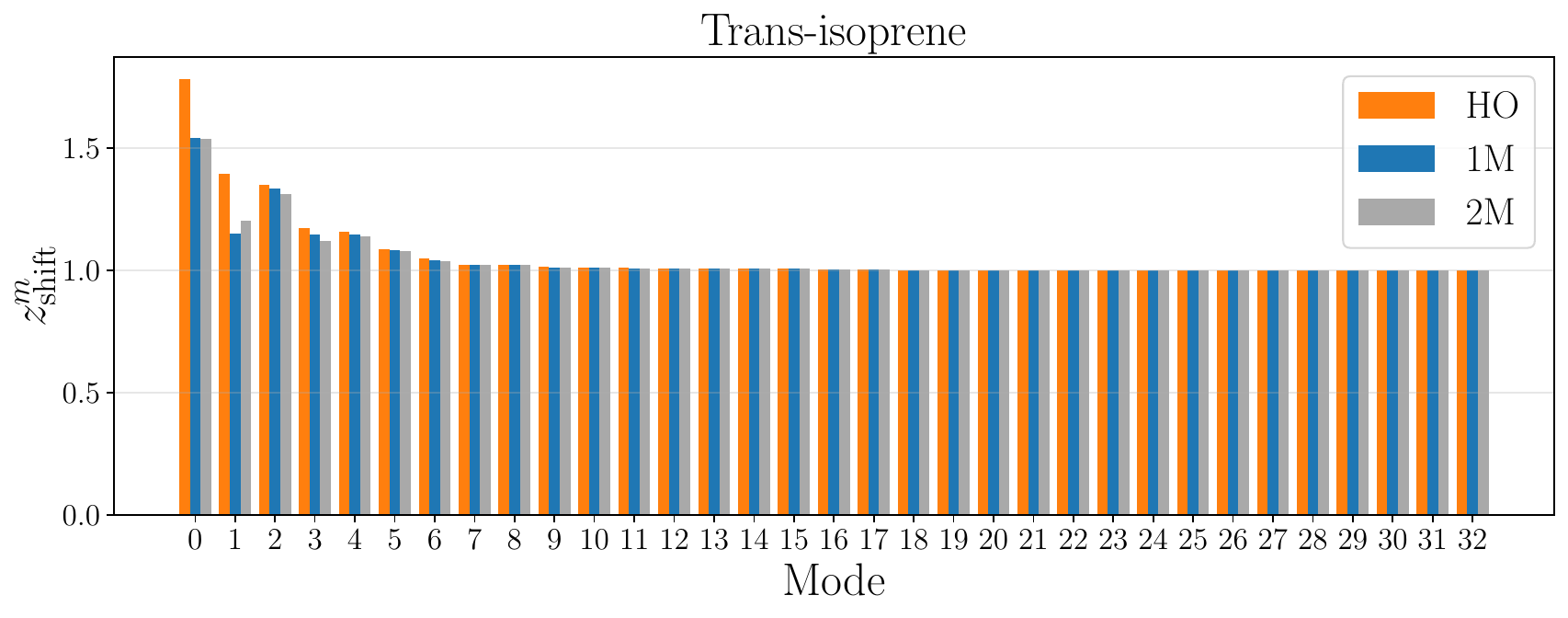}
    \caption{Shifted one-mode partition functions $z_{\mathrm{shift}}^m$, defined in \cref{eq:Z_prop}, for trans-isoprene at $T=298.15\,\mathrm{K}$. HO denotes the harmonic approximation, 1M the uncoupled anharmonic potential, and 2M the potential including pairwise mode couplings, treated with tfVSCF. Modes are numbered from zero.}
    \label{fig:trans_zm}
\end{figure}

Table \ref{tab:HO_to_2M} compares different treatments of anharmonicity and mode coupling in the calculation of the vibrational partition function and thermodynamic properties. Including $m_0$ substantially increases both $Z^{\mathrm{rel}}$ and $S$. The shifted one-mode partition functions in Figures \ref{fig:cis_zm} and \ref{fig:trans_zm} show that $m_0$ provides the largest individual factor in $Z^{\mathrm{rel}}$ for both conformers. Generally,  anharmonicity in the one-mode potentials tends to lower the partition functions. This is most pronounced in the methyl torsion mode $m_1$ and, for the trans isomer, the C--C torsion $m_0$ as well. For these modes, the harmonic approximation significantly overestimates the contributions to $Z^{\mathrm{rel}}$. Plots of the harmonic and anharmonic one-mode potentials for $m_0$ and $m_1$ can be found in Section~S5 of the Supporting Information. The lower entropy of trans-isoprene in Table \ref{tab:HO_to_2M} is consistent with the larger entropy contribution from the double-well torsion $m_0$ of cis-isoprene, as seen in the uncoupled calculations.

\begin{table}[!htbp]
    \centering
\caption{Vibrational partition functions and thermodynamic properties of cis- and trans-isoprene at 298.15 K.}
\label{tab:HO_to_2M}

\begin{tabular}{lcccc}
\hline
\hline
\textbf{Cis-isoprene} & $Z^{\mathrm{rel}}$ & $U$ & $S$ & $F$ \\
\hline
HO w.o. $m_0$ & 3.482 & 304.07 & 0.031156 & 294.78 \\
HO/1M in $m_0$ & 5.939 & 305.92 & 0.039826 & 294.05 \\
1M & 4.447 & 307.33 & 0.035140 & 296.85 \\
2M & 4.528 & 304.05 & 0.034824 & 293.67 \\
\textbf{Trans-isoprene} & & & & \\
\hline
HO w.o. $m_0$ & 3.248 & 304.67 & 0.029998 & 295.72 \\
HO & 5.785 & 307.04 & 0.039588 & 295.24 \\
HO/1M in $m_0$ & 5.006 & 307.05 & 0.037896 & 295.75 \\
1M & 3.893 & 308.56 & 0.033632 & 298.53 \\
2M & 3.835 & 305.02 & 0.033308 & 295.09 \\
\hline
\hline
\end{tabular}
\par\smallskip
\begin{minipage}{\linewidth}
\footnotesize\singlespacing\raggedright
$U$ and $F$ are in $\mathrm{kJ\,mol^{-1}}$, $S$ is in $\mathrm{kJ\,mol^{-1}\,K^{-1}}$, and $Z^{\mathrm{rel}}$ is dimensionless. HO denotes the harmonic approximation. HO w.o.\ $m_0$ omits the lowest-frequency mode, while HO/1M in $m_0$ treats that mode anharmonically and the remaining modes harmonically. 1M denotes uncoupled anharmonic one-mode potentials; 2M additionally includes pairwise mode coupling, treated with tfVSCF.
\end{minipage}
\end{table}

\FloatBarrier

\FloatBarrier

The internal energy, on the other hand, increases upon introducing anharmonicity in $m_0$ alone and in the full uncoupled description. Its subsequent decrease upon including pairwise mode couplings may partly reflect a lowering of the ground-state energy. The internal energy of the cis conformer is almost identical for the harmonic approximation excluding $m_0$ and the full two-mode coupled anharmonic description. This near agreement results from cancellation between the effects of omitting $m_0$, treating the remaining modes harmonically, and neglecting mode coupling.

The different physical contributions to the cis--trans free-energy difference at $T=298.15\,\mathrm{K}$ are collected in Table \ref{tab:contribs_to_probs}. The electronic contribution favours trans-isoprene, while the vibrational zero-point and vibrational thermal contributions reduce the free-energy difference. The resulting total free-energy difference is $14.28\,\mathrm{kJ\,mol^{-1}}$, favouring the trans conformer.

\begin{table}[!htbp]
    \centering
\caption{Contributions to the cis--trans Helmholtz free-energy difference of isoprene at 298.15 K.}
\label{tab:contribs_to_probs}

    \begin{tabular}{l c c c c c c }
         Contribution & $U^{\mathrm{cis}} $ & $U^{\mathrm{trans}}$  & $TS^{\mathrm{cis}} $ & $TS^{\mathrm{trans}} $  & $\Delta F\, $\\
         \hline
         \hline
          Electronic & $-511051.81$ & $-511067.57$ & 0 & 0 & $15.76$\\
           Translation & $3.72$ & $3.72$ & $48.12$ & $48.12$ & 0 \\
        Rotation & $3.72$ & $3.72$ & $31.98$ & $31.93$ & $-0.05$ \\
        Vibrational ZPE & $297.31$& $298.39$& 0 & 0& $-1.08$ \\
        Vibrational thermal correction & $6.74$ & $6.63$& $10.38$& $9.93$ & $-0.34$ \\
         \hline
         Total & $-510740.33$ & $-510755.11$ & $90.48$ & $89.98$ & $\mathbf{14.28}$ \\ 
         \hline
         Literature\cite{isoprene_rotamers} & & & & & $\mathbf{15.4}$\textsuperscript{a} \\
         \hline
         \hline
    \end{tabular}
\par\smallskip
\begin{minipage}{\linewidth}
\footnotesize\singlespacing\raggedright
All values are in $\mathrm{kJ\,mol^{-1}}$. Here $\Delta F=F^{\mathrm{cis}}-F^{\mathrm{trans}}$. The translational contributions were calculated in the ideal-gas, high-temperature limit, and the rotational contributions using the rigid-rotor approximation in the high-temperature limit. The vibrational ZPE is the tfVSCF energy at $T=0\,\mathrm{K}$. In the vibrational thermal-correction row, the internal-energy entries are $U-U(0)$, while the entropy entries are $TS$. \par\smallskip\textsuperscript{a}Franke and Douberly's value of $15.4\,\mathrm{kJ\,mol^{-1}}$ is the Gibbs free energy of the planar cis transition state relative to the trans minimum, with the skeletal torsional mode excluded. Their corresponding value for each of the two symmetry-related nonplanar gauche conformers is approximately $10.5\,\mathrm{kJ\,mol^{-1}}$. We compare with their planar cis result, but include torsional motion across both wells in our tfVSCF calculation. For the ideal-gas conformers at the same temperature, the molar $pV=RT$ contributions cancel, so $\Delta G=\Delta F$.
\end{minipage}
\end{table}

\FloatBarrier

We also use isoprene to illustrate the temperature dependence of the tfVSCF reference energy.
Based on eq. \eqref{eq:Z_tfvscf}, the reference energy, denoted $C \equiv U - \sum_m\sum_{r^m}p_{r^m}^m\Delta \epsilon_{r^m}^m$, is determined as $C = -k_BT\ln\left(\frac{Z_{\mathrm{tfVSCF}}}{Z_{\mathrm{prod}}}\right)$.
Figure \ref{fig:ref_E} shows $C$ as a function of temperature for cis- and trans-isoprene. As shown in Appendix~\ref{appendix:thermo_props}, $C(T)$ is the lowest eigenvalue of the effective Hamiltonian $H_0(T)$. Its temperature dependence is a peculiarity of using temperature-dependent mean-field Hamiltonians. We also see that the reference energy is considerably higher than the VCC[3] energy, paralleling the positive low-temperature deviations in internal energy for tfVSCF relative to FVCI discussed in Section \ref{sec:comp_vVSCF}.
In the zero-temperature limit, only the reference state is populated, and $U=C=E_0^{\mathrm{VSCF}}$, as discussed in Section \ref{sec:vscf_limit}. For isoprene, the increase in $C(T)$ between 100 and $300\,\mathrm{K}$ is approximately $0.1 \,\mathrm{kJ\,mol^{-1}}$ for the cis conformer and $0.03 \, \mathrm{kJ \, mol^{-1}}$ for the trans conformer, which is considerably smaller than the difference in ground-state energies between VSCF and VCC[3].

\begin{figure}[!htbp]
\centering
\begin{minipage}{0.51\textwidth}
    \centering
    \subcaptionbox{}{\includegraphics[width=\linewidth]{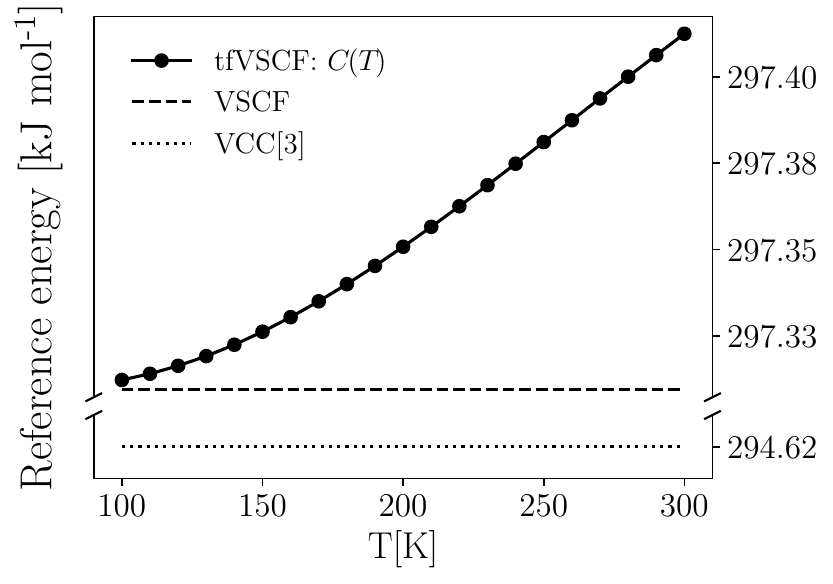}}
\end{minipage}%
\hfill
\begin{minipage}{0.47\textwidth}
    \centering
    \subcaptionbox{}
    {\includegraphics[width=\linewidth]{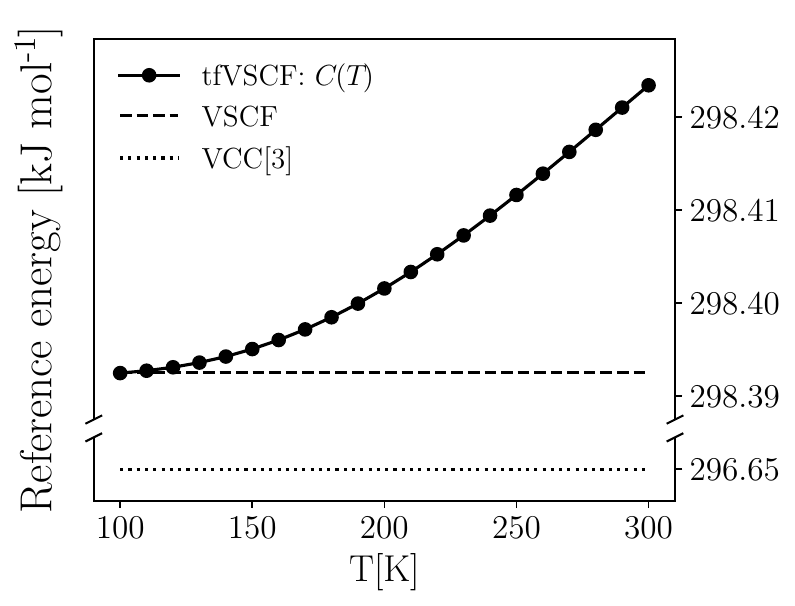}}
\end{minipage}%
\caption{Temperature-dependent tfVSCF reference energy $C(T)$ for (a) cis-isoprene and (b) trans-isoprene, compared with the temperature-independent VSCF and VCC[3] ground-state energies. The reference energy is $C(T)=U-\sum_m\sum_{r^m}p_{r^m}^m\Delta\epsilon_{r^m}^m$.}
\label{fig:ref_E}
\end{figure}

\FloatBarrier

Finally, our cis--trans free-energy difference of $14.28\,\mathrm{kJ\,mol^{-1}}$ at $298.15\,\mathrm{K}$ can be compared with the value of $15.4\,\mathrm{kJ\,mol^{-1}}$ reported by Franke and Douberly\cite{isoprene_rotamers}. Their electronic energies were obtained by focal-point analysis, including basis-set extrapolation and higher-order correlation corrections. Their tabulated harmonic vibrational thermal corrections to the internal energy, with no skeletal C--C-torsion contribution included for the cis transition state, are $6.57$ and $8.03\,\mathrm{kJ\,mol^{-1}}$ for cis- and trans-isoprene, respectively, compared with our tfVSCF values of $6.74$ and $6.63\,\mathrm{kJ\,mol^{-1}}$. The cis values are similar, whereas the trans correction is lower with tfVSCF. A more precise comparison is difficult because of the different electronic-structure levels and treatments of anharmonicity and torsional motion.

\FloatBarrier

\subsection{PAHs}{\label{sec:PAH}}
In this section we present tfVSCF shifted partition functions at $T=298\,\mathrm{K}$ for a series of polycyclic aromatic hydrocarbons (PAHs) and examine the computational cost of the calculations as a function of the number of vibrational modes. The reported CPU times do not include the computational time for constructing the PES. 
\begin{figure}[h]
\centering
\begin{minipage}{0.51\textwidth}
    \centering
    \subcaptionbox{Total CPU times}{\includegraphics[width=\linewidth]{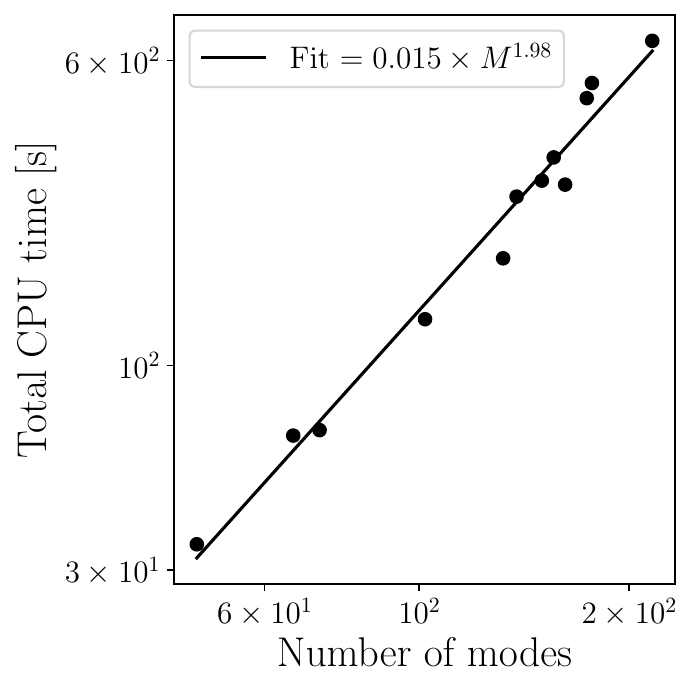}}
\end{minipage}%
\hfill
\begin{minipage}{0.47\textwidth}
    \centering
    \subcaptionbox{Shifted partition functions}{\includegraphics[width=\linewidth]{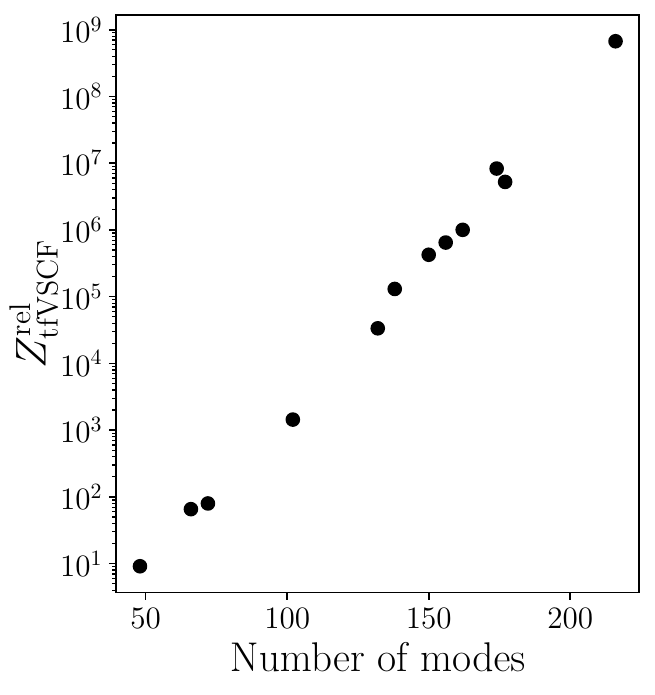}}
\end{minipage}%
\caption{tfVSCF calculations at $T=298\,\mathrm{K}$ for PAHs of increasing size, using a two-mode coupled potential energy operator. (a) Total CPU time, excluding PES construction, as a function of the number of modes $M$, together with the ordinary least-squares fit to the log-transformed data. (b) Shifted partition functions $Z_{\mathrm{tfVSCF}}^{\mathrm{rel}}$ from \cref{eq:Z_tfvscf_rel}, shown on a logarithmic vertical scale.}
\label{fig:PAHs}
\end{figure}

For the procedure outlined in \Cref{alg:tfvscf}, construction of the thermal mean-field matrices $H_{\mathrm{mf}}^m$ from eq. \eqref{eq:H_mf} is expected to dominate the scaling with respect to the number of modes in the system.

For a fully coupled $K$-mode PES expansion, the active-term construction of all mean-field matrices scales as $\mathcal{O}(M^K)$ per iteration, assuming fixed one-mode basis sizes and a fixed number of SOP terms per mode combination.\cite{ls_vscf09} The total cost also depends on the number of iterations. For the two-mode coupled PESs used in Figure~\ref{fig:PAHs}(a), the measured total CPU times scale approximately as $M^{1.98}$ over the systems studied, consistent with the expected quadratic scaling per iteration. The 12 systems contain 48--216 modes, with CPU times of approximately 35--674~s using the basis settings described in Section~\ref{sec:computation}.

Quadratic scaling was also reported for evaluating thermal averages of two-mode operators in vVSCF, whereas evaluating its partition function scales linearly with the number of modes once the VSCF reference state is available.\cite{vvscf} In tfVSCF, the mean-field equations must be solved self-consistently at each temperature. For comparable iteration counts, the cost grows approximately linearly with the number of temperatures, although using the preceding solution as the initial guess can reduce the optimization effort.

Figure~\ref{fig:PAHs}(b) shows that the shifted partition functions increase approximately exponentially across this series, reflecting the growing contribution of thermally accessible vibrational excitations.

It is interesting to note that a shifted partition function approaching $10^9$ is obtained in approximately 11 minutes on a single CPU core, excluding PES construction. The product formulation allows tfVSCF to account for contributions from a vast number of anharmonic product-state combinations without explicitly enumerating them, illustrating its computational advantage over explicit state-sum approaches.

\FloatBarrier

% ---- End sections/results.tex ----

\section{Summary and outlook}
\label{sec:summary}

% ---- Begin sections/summary.tex ----
We have formulated and tested the thermofield vibrational self-consistent field (tfVSCF) method for calculating anharmonic vibrational free energies. The method combines thermofield theory with the VSCF framework by introducing temperature-dependent self-consistent mean fields. It treats one-mode anharmonicity variationally and coupling between modes at the mean-field level, while retaining the one-mode equation structure of conventional VSCF. Thermodynamic properties are obtained without explicit enumeration of the full many-mode product basis.

Benchmarks against FVCI for three- and six-mode systems show that tfVSCF generally provides more accurate shifted partition functions and thermodynamic properties than vVSCF within the chosen finite vibrational spaces. The six-mode \ce{HOOH} example extends these tests to a torsional double-well potential in internal coordinates, with nonpolynomial potential terms and a coordinate-dependent kinetic-energy operator.
The application to isoprene illustrates the treatment of a double-well potential and its effect on the vibrational contribution to conformational free-energy differences.

For fixed one-mode basis sizes, potential coupling order, and number of operator terms per mode combination, the construction of the thermal mean-field operators exhibits the same polynomial scaling with the number of modes as conventional VSCF.
Approximately quadratic scaling was confirmed numerically for two-mode coupled PESs, excluding the cost of PES construction.
Calculations on molecules containing up to 74 atoms demonstrate applicability to larger systems, provided sufficiently accurate PESs are available.

The tfVSCF method therefore provides an efficient framework for anharmonic vibrational thermodynamics within the mean-field approximation.

The present results also highlight several promising directions for future work.
First, tfVSCF provides a reference for the development of correlated treatments of vibrational thermodynamics beyond the mean-field approximation.
Second, more efficient PES construction strategies should be developed specifically for free-energy calculations.
The present calculations use PES construction methods developed primarily for vibrational spectroscopy. Given the low computational cost of tfVSCF itself, constructing the PES is expected to account for a substantial part of the total computational effort.
Developing methods that target the accuracy required for thermodynamic properties may therefore offer significant efficiency gains.
Finally, the present formulation focuses on vibrational contributions to equilibrium thermodynamic properties. Future work could explore efficient extensions that include rotational motion and rovibrational coupling, which would be of particular interest for gas-phase applications.

% ---- End sections/summary.tex ----

\section*{Supporting Information}
ADGA computational settings; harmonic vibrational frequencies for \ce{HSiX} and \ce{COX2}; PAH structures; \ce{H2O2} thermal properties, modal-space convergence, and low-lying excitation energies; and isoprene one-mode potentials (PDF).

\section*{Data and Software Availability}
Numerical results and additional computational details are provided in this article and its Supporting Information. The tfVSCF implementation described here will be made generally available as part of the MidasCpp program.

\section*{Competing Interests}
The authors declare no competing financial interest.

\section*{ACKNOWLEDGEMENTS}
This work was supported by the Innovation Fund Denmark (Grand Solutions, grant no. 5366-00009B), the National Quantum Algorithm Academy (NQAA) under Danish e-infrastructure Consortium (DeiC) (case 5259-00012B), and the Danish National Research Foundation (Grant No. DNRF172) through the Center of Excellence for Chemistry of Clouds.
The numerical results presented in this paper were obtained at the Centre for Scientific Computing Aarhus (CSCAA).

During manuscript preparation, ChatGPT (OpenAI; GPT-6 Astra, Extra High) and Claude (Anthropic; Opus 5.5, extra) were used for language editing, checks of equation and notation consistency, and assistance with scripts for numerical data analysis. The authors reviewed and verified the resulting material and take responsibility for the final manuscript.

\appendix
\section{Additional derivations}
\label{appendix:derivations}

% ---- Begin sections/appendix.tex ----
\subsection{General state}
\subsubsection{Trace-variation identity}\label{appendix:trace_variation}
We prove \cref{eq:trace_variation_identity} in a finite-dimensional Hilbert space for a Hermitian positive definite matrix $\rho$ and an arbitrary Hermitian variation $\delta\rho$. Neither normalization nor commutation of $\rho$ and $\delta\rho$ is assumed. Since the smallest eigenvalue of $\rho$ is positive, $\rho(s)=\rho+s\,\delta\rho$ remains positive for sufficiently small real $s$.

Let $\rho(s)\ket{i(s)}=p_i(s)\ket{i(s)}$. Differentiating at $s=0$ and taking the inner product with $\ket{i}$ gives
\begin{equation}
    \bra{i}\delta\rho\ket{i}+p_i\bra{i}\frac{\mathrm d\ket{i}}{\mathrm ds}
    =\frac{\mathrm dp_i}{\mathrm ds}+p_i\bra{i}\frac{\mathrm d\ket{i}}{\mathrm ds},
    \qquad \frac{\mathrm dp_i}{\mathrm ds}=\bra{i}\delta\rho\ket{i}.
\end{equation}
Although the eigenvectors may vary, the terms containing their derivatives cancel in the expression for the eigenvalue derivative. For a degenerate eigenvalue, choose the corresponding eigenvectors so that the matrix with elements $\bra{i}\delta\rho\ket{j}$ is diagonal within that degenerate subspace. The same first-order relation then applies, so nondegeneracy is not required.

The trace is the sum over eigenvalues, and hence
\begin{align}
    \delta\tr(\rho\ln\rho)
    &=\left.\frac{\mathrm d}{\mathrm ds}\sum_i p_i(s)\ln p_i(s)\right|_{s=0}\nonumber\\*
    &=\sum_i(\ln p_i+1)\frac{\mathrm dp_i}{\mathrm ds}\nonumber\\*
    &=\sum_i(\ln p_i+1)\bra{i}\delta\rho\ket{i}\nonumber\\*
    &=\tr\!\bigl[(\ln\rho+I)\delta\rho\bigr].
    \label{eq:trace_variation_proof}
\end{align}
This proves the identity for general Hermitian variations, including those that do not commute with $\rho$.
The product rule for $\tr(\rho\ln\rho)$ gives $\delta\tr(\rho\ln\rho)=\tr(\delta\rho\,\ln\rho)+\tr[\rho\,\delta(\ln\rho)]$, and comparison with \cref{eq:trace_variation_proof}, using the cyclic property of the trace, therefore gives
\begin{equation}
    \tr\!\bigl[\rho\,\delta(\ln\rho)\bigr]=\tr(\delta\rho).
\end{equation}
This equality holds inside the trace. The operator identity $\delta(\ln\rho)=\rho^{-1}\delta\rho$ is generally valid only when $\rho$ and $\delta\rho$ commute.

For variations that preserve normalization, $\tr(\delta\rho)=0$, so the identity contribution vanishes. For unrestricted variations, the identity contribution remains, but in the constrained minimization it can be absorbed into a redefinition of the Lagrange multiplier.

At $T>0$, the canonical density operator in a finite basis has strictly positive eigenvalues and therefore satisfies the positivity assumption used above. The zero-temperature case is considered through the limit $T\to0^+$.

\subsubsection{Minimizing the Helmholtz free energy as a functional of density}
\label{appendix:freeE_dens}
The alternative density-operator route minimizes the free-energy functional
\begin{align}
    \mathcal{F}[\rho] &= \mathcal{U}[\rho] - T \mathcal{S}[\rho], \label{eq:F_rho} \\
    \mathcal{U}[\rho] = \tr_{\mathcal{H}}(\rho H) , &\qquad
    \mathcal{S}[\rho] = - k_B \tr_\mathcal{H} (\rho \ln \rho) . \label{eq:U_S_rho}
\end{align}
We use the same finite-basis and positivity assumptions as in Appendix~\ref{appendix:trace_variation} and impose $\tr_{\mathcal H}\rho=1$. Introducing a Lagrange multiplier $\lambda'$ gives the stationary condition
\begin{equation}
    \delta \mathcal{F}[\rho, \lambda'] 
    = \delta \big(\!
    \tr_{\mathcal{H}}(\rho H) 
    + k_B T \tr_{\mathcal{H}}(\rho \ln \rho) 
    - \lambda' (\tr_{\mathcal{H}}(\rho) - 1) 
    \big) 
    = 0.
    \label{eq:dF}
\end{equation}
Variation with respect to the Lagrange multiplier, $\delta\lambda'$, yields the normalization condition
\begin{equation}
    \delta \mathcal{F}[\rho, \lambda'] 
    = - \delta \lambda' \big(\tr_{\mathcal{H}}(\rho)-1 \big) = 0 
    \ \Longrightarrow \ 
    \tr_{\mathcal{H}}(\rho)-1 = 0
    \ \iff \ 
    \tr_{\mathcal{H}}(\rho) = 1.
    \label{eq:gibbs-condition2}
\end{equation}
Taking the first variation with respect to the density operator, $\delta\rho$, and using \cref{eq:trace_variation_proof} gives
\begin{subequations}
\begin{align}
    \delta \mathcal{F}[\rho, \lambda'] 
    &= \tr_{\mathcal{H}}\!\big(\delta(\rho) H \big) 
    + k_B T \tr_{\mathcal{H}}\!\big(\delta(\rho) \ln \rho + \rho \delta(\ln \rho) \big) 
    - \lambda' \delta\!\big(\tr_{\mathcal{H}}(\rho)-1 \big) \\
    &= \tr_{\mathcal{H}}\! \Big( \delta \rho \big( H + k_B T (\ln \rho  + I ) - \lambda' I \big) \Big) \\
    &= 0,
\end{align}
\end{subequations}
yielding 
\begin{equation}
    H + k_B T (\ln\rho + I) -\lambda' I = 0.
\end{equation}
The extra $k_B T$ term can be absorbed into the multiplier, giving the shifted multiplier $\lambda$
\begin{equation}
    H + k_B T \ln\rho  = (\lambda' - k_B T)I = \lambda I.
    \label{eq:app_condition}
\end{equation}
The solution of \cref{eq:app_condition} is obtained by solving for $\rho$:
\begin{equation}
    \ln\rho = \frac{\lambda I}{k_B T} - \frac{H}{k_B T} = \beta \lambda I - \beta H 
    \iff \rho = \e^{\beta \lambda} \e^{-\beta H}
\end{equation}
Employing the normalization condition $\tr_{\mathcal{H}}(\rho) = 1$ yields the scalar $\e^{\beta \lambda}$
\begin{equation}
    1 = \tr_{\mathcal{H}}(\rho) = \tr_{\mathcal{H}}\! \big(\e^{\beta \lambda} \e^{-\beta H} \big) = \e^{\beta \lambda} \tr_{\mathcal{H}}\! \big(\e^{-\beta H} \big) 
    \iff \e^{\beta \lambda} = \frac{1}{\tr_{\mathcal{H}}\! \big(\e^{-\beta H} \big)}.
\end{equation}
Thus the solution to \cref{eq:app_condition} becomes
\begin{equation}
    \rho = \frac{\e^{-\beta H}}{\tr_{\mathcal{H}}\! \big(\e^{-\beta H} \big)},
\end{equation}
which is the canonical density operator from \cref{eq:canonical_ensemble}.

\subsubsection{Minimizing the Helmholtz free energy as a functional of a general thermofield state} \label{appendix:freeE_general}
Based on \cref{eq:F_psi,eq:U_Psi,eq:S_Psi}, and by imposing normalization through the Lagrange multiplier $\lambda'$, the Helmholtz free energy functional becomes
\begin{equation}
    \mathcal F[\Psi_\beta,\lambda']
    = \bra{\Psi_\beta}H\ket{\Psi_\beta}
    +k_BT\tr_{\mathcal H}(\rho[\Psi_\beta] \ln \rho[\Psi_\beta])
    -\lambda'\bigl(\braket{\Psi_\beta|\Psi_\beta}-1\bigr).
    \label{eq:L_general_tf}
\end{equation}
The variation of the physical density operator is
\begin{equation}
    \delta\rho[\Psi_\beta]
    =\tr_{\tilde{\mathcal H}}\!\left(
       \ket{\delta\Psi_\beta}\bra{\Psi_\beta}
       +\ket{\Psi_\beta}\bra{\delta\Psi_\beta}\right).
    \label{eq:delta_rho_general}
\end{equation}
Using the identity
\begin{equation}
    \delta\tr_{\mathcal H}(\rho\ln\rho)
    =\tr_{\mathcal H}\!\bigl[(\ln\rho+I)\delta\rho\bigr],
    \label{eq:trace_variation_identity}
\end{equation}
proved with its assumptions in Appendix~\ref{appendix:trace_variation}, the partial trace gives
\begin{align}
    \delta\tr_{\mathcal H}(\rho\ln\rho)
    &=\bra{\delta\Psi_\beta}(\ln\rho+I)\ket{\Psi_\beta}
      +\bra{\Psi_\beta}(\ln\rho+I)\ket{\delta\Psi_\beta}\nonumber\\
    &=2\operatorname{Re}\bra{\delta\Psi_\beta}(\ln\rho+I)\ket{\Psi_\beta}.
\end{align}
The complete first variation is therefore
\begin{equation}
    \delta \mathcal F[\Psi_\beta,\lambda']
    =2\operatorname{Re}\bra{\delta\Psi_\beta}
       \bigl[H+k_BT(\ln\rho+I)-\lambda'I\bigr]\ket{\Psi_\beta}
    -\bigl(\braket{\Psi_\beta|\Psi_\beta}-1\bigr)\delta\lambda' = 0 .
    \label{eq:delta_L_general_tf}
\end{equation}
Independent variations of $\lambda'$ and the thermofield state yield
\begin{align}
    \braket{\Psi_\beta|\Psi_\beta}&=1,\\
    \bigl(H+k_BT\ln\rho\bigr)\ket{\Psi_\beta}
    &=\lambda\ket{\Psi_\beta},
    \label{eq:general_tf_stationary}
\end{align}
where $\lambda=\lambda'-k_BT$ absorbs the identity contribution. The physical operators in these equations are implicitly extended by the auxiliary identity, as in \cref{eq:tfd_average}.

Multiplying \cref{eq:general_tf_stationary} from the right by $\bra{\Psi_\beta}$ and tracing over the auxiliary space gives
\begin{equation}
    \bigl(H+k_BT\ln\rho\bigr)\rho=\lambda\rho.
\end{equation}
Since $\rho$ is positive definite, multiplication from the right by $\rho^{-1}$ yields
\begin{equation}
    H+k_BT\ln\rho=\lambda I \implies \rho=\text{e}^{\beta\lambda}\text{e}^{-\beta H}.
\end{equation}
Normalization of the thermofield state implies $\tr_{\mathcal H}\rho=1$, giving
\begin{equation}
    \text{e}^{\beta\lambda}=\frac{1}{Z} 
    \qquad
    \rho=\frac{\text{e}^{-\beta H}}{Z},
    \qquad
    Z=\tr_{\mathcal H}(\text{e}^{-\beta H}),
\end{equation}
proving \cref{eq:canonical_from_tf_variation}.
The unrestricted thermofield variation thus recovers the canonical density operator. 
The free-energy variational bound establishes that this solution is a global minimum of the Helmholtz free energy.\cite{feynmanStatisticalMechanics,desernoRayleighRitzGibbsBogoliubov}

Finally, taking the expectation value of \cref{eq:general_tf_stationary} gives
\begin{equation}
    \lambda=U+k_BT\tr_{\mathcal H}(\rho\ln\rho)
    =U-TS=F=-k_BT\ln Z.
    \label{eq:F_exact_from_tf}
\end{equation}
This identifies the shifted Lagrange multiplier with the exact Helmholtz free energy.\cite{kittelThermalPhysics}

\subsection{Many-mode product state}
\subsubsection{The von Neumann entropy as a sum of one-mode entropies}
\label{appendix:one-mode-entropies}
In the von Neumann entropy for the physical density matrix  
\begin{equation}
S[\Pb] = -k_B\tr_{{\mathcal{H}}}(\rho [\Pb]\ln \rho [\Pb]),
\label{eq:entropy_definition}
\end{equation}
the logarithm leads to a sum over modes
\begin{equation}
    \ln \rho[\Pb] 
    = \ln \left( \bigotimes_{m=1}^M \rho^m [\pb{m}] \right) 
    = \sum_{m=1}^M \left( \ln\rho^m [\pb{m}] \bigotimes_{m'\neq m}^M I^{m'} \right).
\label{eq:log_product}
\end{equation}
The von Neumann entropy then becomes
\begin{subequations}
\begin{align}
    S[\Pb] &= -k_B \tr_{{\mathcal{H}}} \!\left( 
    \left(\bigotimes_{\bar m = 1}^M \rho^{\bar m} [\pb{\bar m}]\right) 
    \left(\sum_{m=1}^M \left( \ln\rho^{m} [\pb{m}] \bigotimes_{m' \neq m}^M I^{m'}\right) \right) \right) \\
    &= -k_B \sum_m \tr_{{\mathcal{H}}} \!\left( 
    \left(\bigotimes_{\bar m = 1}^M \rho^{\bar m} [\pb{\bar m}] \right)
    \! \left( \ln\rho^{m} [\pb{m}] \bigotimes_{m' \neq m}^M I^{m'}\right)
    \right) \\ 
    &= -k_B \sum_m \tr_{{\mathcal{H}}} \!\left( 
    \left( \rho^{m} [\pb{m}] \ln\rho^{m} [\pb{m}] \right)
    \bigotimes_{m' \neq m}^M \rho^{m'} [\pb{m'}]
    \right) \\
    &= -k_B \sum_m \tr_{{\mathcal{H}^m}} \!\left( \rho^{m} [\pb{m}] \ln\rho^{m} [\pb{m}] \right)
    \prod_{m' \neq m}^M \tr_{\mathcal{H}^{m'}} \!\left( \rho^{m'} [\pb{m'}] \right) \\
    &= \sum_m -k_B  \tr_{{\mathcal{H}^m}} \!\left( \rho^{m} [\pb{m}] \ln\rho^{m} [\pb{m}] \right) , \label{eq:S_sum_m}
\end{align}
\end{subequations}
where the last equality follows from the normalization of the one-mode densities
\begin{equation}
    \tr_{\mathcal{H}^{m'}} \!\left( \rho^{m'} [\pb{m'}] \right) = 1. 
\end{equation}
\Cref{eq:S_sum_m} shows that the total entropy is additive with respect to the modes and may therefore be written as
\begin{equation}
\mathcal S[\Pb] = \sum_m  -k_B \tr_{{\mathcal{H}^m}} \!\left( \rho^{m} [\pb{m}] \ln\rho^{m} [\pb{m}] \right)
= \sum_m \mathcal S^m [\pb{m}]
\end{equation}
where $S^m [\pb{m}]$ is the entropy of mode $m$.

\subsubsection{Minimizing the free energy as a functional of the thermofield product state}
\label{appendix:freeE_wf}
The equilibrium condition from \cref{eq:dF-tfvscf} is
\begin{gather}
    \begin{aligned}
    \delta \mathcal{F}[\pb{m}, \lambda^{m\prime}] 
    &= \delta \bigg( \sum_t c_t \prod_{m\in\mathbf m_t} \bra{\pb{m}} (h^{m,t} \otimes \tilde I^m) \ket{\pb{m}} \\ 
     &+ k_B T \sum_{m=1}^M \tr_{{\mathcal{H}}^m} \!\left( \rho^m [\pb{m}]\ln \rho^m [\pb{m}] \right)
    - \sum_{m=1}^M \lambda^{m\prime} (\braket{\pb{m}|\pb{m}} - 1) \bigg) 
    = 0
    \label{eq:dF_app}
    \end{aligned}
\end{gather}
where normalization of the one-mode state $\ket{\pb{m}}$ is enforced through the Lagrange multiplier $\lambda^{m\prime}$. 
Variation with respect to the multiplier for mode $m$, $\delta\lambda^{m\prime}$, yields the normalization condition
\begin{equation}
    \begin{aligned}
    \delta \mathcal{F}[\pb{m}, \lambda^{m\prime}] 
    &= - \delta \lambda^{m\prime} (\braket{\pb{m}|\pb{m}} - 1) = 0\\
    &\Longrightarrow \ 
    \braket{\pb{m}|\pb{m}} - 1 = 0
    \ \iff \ 
    \braket{\pb{m}|\pb{m}} = 1.
    \end{aligned}
\end{equation}

The variation with respect to $\ket{\pb{m}}$ and its Hermitian conjugate for mode $m$ is for convenience decomposed into three contributions 
\begin{equation}
    \delta \mathcal F 
    = \delta \mathcal U - T \delta \mathcal S - \delta \mathcal L.
    \label{eq:dF_three_contrib}
\end{equation}

In the explicit SOP functional in \cref{eq:dF_app}, terms inactive for mode $m$ do not depend on $\ket{\pb{m}}$ and therefore give no contribution to its variation. The contribution to the free energy variation arising from the internal energy term therefore becomes
\begin{subequations}
\begin{align}
    \delta \mathcal U 
    &= \sum_{t\in t_{\mathrm{act}}(m)} c_t 
    \delta \left( \prod_{m'\in\mathbf m_t} \bra{\pb{m'}} (h^{m',t} \otimes \tilde I^{m'}) \ket{\pb{m'}} \right) \\
    &= \sum_{t\in t_{\mathrm{act}}(m)} c_t 
    \left( \bra{\delta\pb{m}} (h^{m,t} \otimes \tilde I^m) \ket{\pb{m}} 
    + \bra{\pb{m}} (h^{m,t} \otimes \tilde I^m) \ket{\delta\pb{m}} \right) \nonumber \\
    &\quad \left(\prod_{m'\in\mathbf m_t\setminus\{m\}}\!\! \bra{\pb{m'}} (h^{m'\!,t} \otimes \tilde I^{m'}) \ket{\pb{m'}} \right) \\
    &= 2 \operatorname{Re}
    \left\{ \bra{\delta\pb{m}} (H_{\mathrm{mf}}^m \otimes \tilde I^m) \ket{\pb{m}} \right\} \label{eq:dU_app}
\end{align}
\end{subequations}
The last equality follows by assembling the terms into the Hermitian mean-field operator $H_{\mathrm{mf}}^m$.
The contribution to the free energy variation arising from the entropy term becomes
\begin{subequations}
\begin{align}
    \delta \mathcal S 
    &= -k_B \delta \Big(\tr_{{\mathcal{H}}^m} 
    \!\big(\rho^m [\pb{m}]\ln \rho^m[\pb{m}] \big) \!\Big) \\
    &= -k_B \tr_{{\mathcal{H}}^m} \!\left( (\ln \rho^m [\pb{m}] + I^m) \delta\rho^m [\pb{m}] \right) \label{eq:dS_1}\\
    &= -k_B \tr_{{\mathcal{H}}^m} \!\Big(\! (\ln \rho^m [\pb{m}] + I^m) 
    \tr_{\mathcal{\tilde H}^m} \!\big( \ket{\delta\pb{m}} \bra{\pb{m}} + \ket{\pb{m}} \bra{\delta\pb{m}} \big) \Big) \label{eq:dS_3}\\
    &= -k_B \tr_{{\mathcal{H}}^m \otimes {\tilde{\mathcal{H}}}^m} 
    \!\Big(
    \big[(\ln\rho^m[\pb{m}]+I^m) \otimes \tilde I^m\big] \nonumber \\
    &\qquad \times\big[\ket{\delta\pb{m}} \bra{\pb{m}}
    + \ket{\pb{m}} \bra{\delta\pb{m}}\big]
    \Big) \\
    &= - 2 k_B  \text{Re} \big\{ \bra{\delta\pb{m}} \big[(\ln\rho^m[\pb{m}]+I^m) \otimes \tilde I^m\big] \ket{\pb{m}} \big\}. \label{eq:dS_app}
\end{align}
\end{subequations}
In \cref{eq:dS_1}, the property $\delta (\tr_\mathcal{H}(\rho \ln \rho)) = \tr_\mathcal{H} ((\ln \rho  + I)\delta \rho )$ derived in Appendix \ref{appendix:trace_variation} has been used for the one-mode density. 
Because normalization is enforced by a Lagrange multiplier, the state variations are unrestricted and $\tr(\delta\rho^m)=\delta\braket{\pb{m}|\pb{m}}$ need not vanish. The identity contribution is therefore retained until it is combined with the multiplier term.
\Cref{eq:dS_3} follows from the definition of the physical one-mode density in \cref{eq:rhom}.

The contribution to the free energy variation arising from the multiplier term becomes
\begin{subequations}
\begin{align}
    \delta \mathcal L 
    &= \lambda^{m\prime} \delta \left(\braket{\pb{m}|\pb{m}} - 1 \right) \\
    &= \lambda^{m\prime} \left(\braket{\delta\pb{m}|\pb{m}} + \braket{\pb{m}|\delta\pb{m}} \right) \\
    &= \lambda^{m\prime} 2 \text{Re}\left\{\braket{\delta\pb{m}|\pb{m}} \right\} \label{eq:dL_app}
\end{align}
\end{subequations}

Combining \cref{eq:dU_app,eq:dS_app,eq:dL_app}, assuming that the Hamiltonian and the thermofield one-mode states are real, and dividing out the common factor of two yields
\begin{gather}
    \begin{aligned}
    \tfrac12\delta \mathcal{F}[\pb{m}, \lambda^{m\prime}] 
    &= \sum_{t\in t_{\mathrm{act}}(m)} c_t \bra{\delta\pb{m}} (h^{m,t} \otimes \tilde I^m) \ket{\pb{m}}\\*
    &\quad\times\prod_{m'\in\mathbf m_t\setminus\{m\}} \bra{\pb{m'}} (h^{m'\!,t} \otimes \tilde I^{m'}) \ket{\pb{m'}}\\ 
    & + k_B T \bra{\delta\pb{m}} \big[(\ln \rho^m[\pb{m}]+I^m) \otimes \tilde I^m\big] \ket{\pb{m}}\\*
    & - \lambda^{m\prime} \braket{\delta\pb{m}|\pb{m}}
    = 0
    \end{aligned}
\end{gather}
The identity contribution is $k_BT\braket{\delta\pb{m}|\pb{m}}$. Combining it with the multiplier term defines the shifted multiplier $\lambda^m=\lambda^{m\prime}-k_BT$, just as in the unrestricted derivation. Using the convention that physical operators are implicitly extended by the auxiliary identity, the stationary expression reduces to \cref{eq:dF-pbm}
\begin{gather}
    \begin{aligned}
    \tfrac12\delta \mathcal{F}[\pb{m}, \lambda^{m\prime}] 
    &= \sum_{t\in t_{\mathrm{act}}(m)} c_t \bra{\delta\pb{m}} h^{m,t} \ket{\pb{m}}
    \!\!\prod_{m'\in\mathbf m_t\setminus\{m\}}\!\! \bra{\pb{m'}} h^{m'\!,t} \ket{\pb{m'}}\\ 
    & + k_B T \bra{\delta\pb{m}} \ln \rho^m[\pb{m}] \ket{\pb{m}}
    - \lambda^m \braket{\delta\pb{m}|\pb{m}} = 0.
    \label{eq:dF_pbm_appendix}
    \end{aligned}
\end{gather}

\subsubsection[Direct variation of modal coefficients and populations]{Direct variation of modal coefficients and populations}
\label{appendix:modal_population_variation}
Consider an explicit parameterization of a complete set of physical modals in a
finite orthonormal basis $\{\chi_{\alpha^m}^m\}$, using real coefficients
$C_{\alpha^m r^m}^m$:
\begin{equation}
 |\phi_{r^m}^m\rangle
 =\sum_{\alpha^m}C_{\alpha^m r^m}^m|\chi_{\alpha^m}^m\rangle,
 \qquad
 (\mathbf C^m)^{\mathsf T}\mathbf C^m=\mathbf I,
 \qquad
 p_{r^m}^m\geq0,
 \quad\sum_{r^m}p_{r^m}^m=1.
 \label{eq:modal_variation_parameterization}
\end{equation}
A fixed nonorthogonal primitive set, such as B-splines, can be orthonormalized
without changing its span, so this choice entails no loss of generality.
The columns of $\mathbf C^m$ contain the modal coefficients, and $p_{r^m}^m$
are the modal populations. Let $\mathbf P^m=\diag(p_{r^m}^m)$ and let
$\mathbf H_{\mathrm{mf}}^m$ be the real symmetric matrix of the active mean-field
operator in \cref{eq:H_mf}. We now select a fixed mode $m$ and vary only
its coefficients and populations, holding the states of all other modes fixed.
The parts of $\mathcal U$ and $\mathcal S$ that depend on these variables are the
population-weighted energy
$\sum_{r^m}p_{r^m}^m\langle\phi_{r^m}^m|H_{\mathrm{mf}}^m|\phi_{r^m}^m\rangle$
and the one-mode entropy $-k_B\sum_{r^m}p_{r^m}^m\ln p_{r^m}^m$, respectively.
Writing the energy in matrix form and adding the two constraints to
$\mathcal F=\mathcal U-T\mathcal S$ gives the constrained functional for this
selected mode $m$. Omitting terms constant with respect to $\mathbf C^m$ and
$\mathbf P^m$, we obtain
\begin{align}
 \mathcal L^m={}&
 \tr\!\left[\mathbf P^m(\mathbf C^m)^{\mathsf T}
                  \mathbf H_{\mathrm{mf}}^m\mathbf C^m\right]
 +k_BT\sum_{r^m}p_{r^m}^m\ln p_{r^m}^m\nonumber\\
 &-\lambda^{m\prime}\left(\sum_{r^m}p_{r^m}^m-1\right)
 -\tr\!\left[\boldsymbol\Lambda^m
       \big((\mathbf C^m)^{\mathsf T}\mathbf C^m-\mathbf I\big)\right],
 \label{eq:modal_variation_lagrangian}
\end{align}
The first two terms are the energy and entropy contributions to the free
energy. The scalar multiplier $\lambda^{m\prime}$ enforces population
normalization, while the symmetric matrix $\boldsymbol\Lambda^m$ enforces
modal orthonormality. The omitted constant contains the inactive energy terms
and the entropy contributions from the other modes.
At $T>0$, the minimum in this finite basis has positive populations.
The well-known zero-temperature VSCF limit is not considered here.

Defining $e_{r^m}^m=[(\mathbf C^m)^{\mathsf T}\mathbf H_{\mathrm{mf}}^m
\mathbf C^m]_{r^m r^m}$, we vary the coefficients at fixed populations and the
populations at fixed coefficients, holding the other modes and multipliers
fixed. The two stationarity conditions are
\begin{align}
 \frac{\partial\mathcal L^m}{\partial C_{\alpha^m r^m}^m}
 &=2p_{r^m}^m\sum_{\gamma^m}
   (\mathbf H_{\mathrm{mf}}^m)_{\alpha^m\gamma^m}C_{\gamma^m r^m}^m
   -2\sum_{s^m}C_{\alpha^m s^m}^m\Lambda_{s^m r^m}^m=0,
 \label{eq:modal_variation_coefficient_derivative}\\
 \frac{\partial\mathcal L^m}{\partial p_{r^m}^m}
 &=e_{r^m}^m+k_BT(\ln p_{r^m}^m+1)-\lambda^{m\prime}=0.
 \label{eq:modal_variation_populations}
\end{align}
Collecting \cref{eq:modal_variation_coefficient_derivative} in matrix form and dividing
by two gives
\begin{equation}
 \mathbf H_{\mathrm{mf}}^m\mathbf C^m\mathbf P^m
 =\mathbf C^m\boldsymbol\Lambda^m.
 \label{eq:modal_variation_coefficients}
\end{equation}
Multiplying \cref{eq:modal_variation_coefficients} from the left by $(\mathbf C^m)^{\mathsf T}$
and using symmetry of both the mean-field matrix and the multiplier matrix
yields
\begin{equation}
 (p_{r^m}^m-p_{s^m}^m)
 \langle\phi_{s^m}^m|H_{\mathrm{mf}}^m|\phi_{r^m}^m\rangle=0.
 \label{eq:modal_variation_offdiagonal}
\end{equation}
Matrix elements between differently populated modals therefore vanish.
Rotations within an equally populated subspace leave the functional unchanged.
At a joint minimum, these modals may also be chosen to diagonalize the mean-field
operator. At the optimal point, in this basis, $e_{r^m}^m=\epsilon_{r^m}^m$ and
$\boldsymbol\Lambda^m=\boldsymbol\epsilon^m\mathbf P^m$, where
$\boldsymbol\epsilon^m=\diag(\epsilon_{r^m}^m)$. Since all populations are
positive, $\mathbf P^m$ is invertible and can therefore be removed from
\cref{eq:modal_variation_coefficients}. With $\lambda^m=\lambda^{m\prime}-k_BT$,
\cref{eq:modal_variation_populations} and normalization consequently give
\begin{equation}
 \mathbf H_{\mathrm{mf}}^m\mathbf C^m=\mathbf C^m\boldsymbol\epsilon^m,
 \qquad
 p_{r^m}^m
 =\frac{\mathrm e^{-\beta\epsilon_{r^m}^m}}{z^m},
 \qquad z^m=\sum_{s^m}\mathrm e^{-\beta\epsilon_{s^m}^m}.
 \label{eq:modal_variation_solution}
\end{equation}
These are precisely the modal eigenvalue and population equations given in
\cref{eq:H_mf_diag,eq:pmrm}, obtained in the main text by
varying the one-mode thermofield states. The nonnegative thermofield weights
follow as $w_{r^m}^m=\sqrt{p_{r^m}^m}$.

\subsubsection{The Thermofield VSCF Energy} \label{appendix:E_tfvscf}
The final thermofield energy is defined as the thermal expectation value of the Hamiltonian with the Hartree-product thermofield wave function,
\begin{equation} 
    E_\text{tfVSCF}
    = \bra{\Phi_\beta} H \ket{\Phi_\beta}
    = \sum_t c_t \prod_{\bar m \in\mathbf m_t} \bra{\pb{\bar m}} h^{\bar m, t} \ket{\pb{\bar m}}.
\end{equation}
Expanding the thermofield one-mode states in the modal basis gives \cref{eq:E_tfvscf_app_full}. For an arbitrarily chosen but fixed mode $m$, we then separate the Hamiltonian terms into those active for that mode and those inactive for it, giving \cref{eq:E_tfvscf_app}.
\begin{subequations}
\begin{align}
    E_\text{tfVSCF}
    &=\sum_t c_t\prod_{m'\in\mathbf m_t}
      \sum_{r^{m'}} p_{r^{m'}}^{m'}\bra{\modal{m'}{r^{m'}}}h^{m',t}\ket{\modal{m'}{r^{m'}}}\label{eq:E_tfvscf_app_full}\\
    &=\sum_{t\in t_{\mathrm{act}}(m)}c_t
      \sum_{r^{m}} p_{r^{m}}^{m}\bra{\modal{m}{r^{m}}}h^{m,t}\ket{\modal{m}{r^{m}}}\nonumber\\*
    &\quad\times\prod_{m'\in\mathbf m_t\setminus\{m\}}
      \sum_{s^{m'}} p_{s^{m'}}^{m'}\bra{\modal{m'}{s^{m'}}}h^{m',t}\ket{\modal{m'}{s^{m'}}}
      +E_{\mathrm{inact}}^m.
    \label{eq:E_tfvscf_app}
\end{align}
\end{subequations}
Here $E_{\mathrm{inact}}^m$ is defined in \cref{eq:E_inact}. By the definition of the active-term mean-field Hamiltonian in \cref{eq:H_mf}, its eigenvalues satisfy
\begin{subequations}
\begin{align}
    \epsilon_{r^{m}}^{m}
    &=\bra{\modal{m}{r^{m}}}H^m_\text{mf}\ket{\modal{m}{r^{m}}}\\*
    &=\sum_{t\in t_{\mathrm{act}}(m)}c_t
      \bra{\modal{m}{r^{m}}}h^{m,t}\ket{\modal{m}{r^{m}}}\nonumber\\*
    &\quad\times\prod_{m'\in\mathbf m_t\setminus\{m\}}
      \sum_{s^{m'}} p_{s^{m'}}^{m'}\bra{\modal{m'}{s^{m'}}}h^{m',t}\ket{\modal{m'}{s^{m'}}}.
    \label{eq:eps_m_r}
\end{align}
\end{subequations}
Substituting \cref{eq:eps_m_r} into \cref{eq:E_tfvscf_app} gives
\begin{align}
    E_\text{tfVSCF}
    &=\sum_{r^{m}} p_{r^{m}}^{m}\epsilon_{r^{m}}^{m}+E_{\mathrm{inact}}^m\nonumber\\
    &=\bra{\pb{m}}H^m_\text{mf}\ket{\pb{m}}+E_{\mathrm{inact}}^m,
    \label{eq:E_tfvscf_final}
\end{align}
which proves \cref{eq:E_tfvscf_mf} for every mode $m$. The expectation value of the active-term mean-field Hamiltonian alone contains only the energy contributions involving that mode.

\subsubsection{Thermodynamic Properties} \label{appendix:thermo_props}
The internal energy is given as the thermal expectation value
\begin{equation}
    U = \braket{H}_\beta = \bra{\Pb} H \ket{\Pb} = E_\text{tfVSCF},
    \label{eq:U_calc}
\end{equation}
which equals the final tfVSCF energy. 

The von Neumann entropy for a quantum system is defined as \cite{feynmanStatisticalMechanics, neumann}
\begin{equation}
S[\rho] = -k_B\tr_{{\mathcal{H}}}[\rho \ln \rho].
\label{eq:total_entropy}
\end{equation}
Using the decomposition into one-mode entropies derived in Appendix~\ref{appendix:one-mode-entropies}, we obtain
\begin{align}
    S[\rho] 
    = \sum_{m=1}^M S^m[\rho^m]
    = \sum_{m=1}^M -k_B\tr_{{\mathcal{H}}^m}[\rho^m \ln \rho^m] .
\end{align}
The one-mode density is diagonal in the modal basis
\begin{equation}
    \rho^{m}_{r^{m} r^{m}}
    =\frac{\text{e}^{-\beta \Delta \epsilon^{m}_{r^{m}}}}{z_{\mathrm{shift}}^m}
    \equiv p_{r^{m}}^{m} ,
    \qquad \tr_{\mathcal H^m}(\rho^m)=\sum_{r^{m}}p_{r^{m}}^{m}=1.
\end{equation}
We therefore obtain
\begin{subequations}
\begin{align}
    S[\rho]
    &= \sum_{m=1}^M \left(-k_B \sum_{r^{m}} \rho^{m}_{r^{m} r^{m}} \ln \rho^{m}_{r^{m} r^{m}} \right) \\
    &= \sum_{m=1}^M \left(-k_B \sum_{r^{m}} p_{r^{m}}^{m} \ln p_{r^{m}}^{m} \right) \\
    &= \sum_{m=1}^M \left(-k_B \sum_{r^{m}} p_{r^{m}}^{m} \ln\left(\frac{\text{e}^{-\beta \Delta \epsilon^{m}_{r^{m}}}}{{z_{\mathrm{shift}}^m}} \right)\right) \\
    &= \sum_{m=1}^M \left(-k_B \sum_{r^{m}} p_{r^{m}}^{m} \big(- \beta \Delta \epsilon^{m}_{r^{m}} - \ln {z_{\mathrm{shift}}^m} \big) \right) \\
     &= \sum_m \sum_{r^{m}} \frac{1}{T} p_{r^{m}}^{m} \Delta \epsilon^{m}_{r^{m}} + \sum_m k_B \ln {z_{\mathrm{shift}}^m} \\
    &= \frac{1}{T} \sum_m \sum_{r^{m}}  p_{r^{m}}^{m} \Delta \epsilon^{m}_{r^{m}} + k_B \ln Z_{\mathrm{prod}}.
    \label{eq:S_calc}
\end{align}
\end{subequations}

The Helmholtz free energy is defined as \cite{kittelThermalPhysics}
\begin{equation}
    F = U - TS.
\end{equation}
Using \Cref{eq:U_calc,eq:S_calc}, the Helmholtz free energy can be calculated as
\begin{equation}
    F = E_\text{tfVSCF} - \sum_m \sum_{r^{m}}  p_{r^{m}}^{m} \Delta \epsilon^{m}_{r^{m}} - k_B T \ln Z_{\mathrm{prod}}.
\end{equation}

At the converged tfVSCF solution, the sum of the one-mode mean-field Hamiltonians generates the optimized product density, but its expectation value generally differs from the physical internal energy $U$. We therefore introduce a separable effective Hamiltonian with the same density and with $\braket{H_0}_\beta=U$:
\begin{equation}
    H_0=U I+\sum_m\left(H^m_{\mathrm{mf}}-\braket{H^m_{\mathrm{mf}}}_\beta I\right).
    \label{eq:H0_tfvscf}
\end{equation}
The scalar contribution aligns the mean energy with that of the physical Hamiltonian, including the correction for repeated counting of mode couplings.

To express this operator in terms of modal excitation energies, we subtract the lowest eigenvalue $\epsilon_{i^m}^m$ from each one-mode Hamiltonian and include the corresponding sum in the scalar contribution:
\begin{align}
    H_0 &=\left[U-\sum_m\left(\braket{H^m_{\mathrm{mf}}}_\beta-\epsilon_{i^m}^m\right)\right]I\nonumber \\*
        &\quad+\sum_m\left(H^m_{\mathrm{mf}}-\epsilon_{i^m}^m I\right)\nonumber \\*
        &=C I+\sum_m\left(H^m_{\mathrm{mf}}-\epsilon_{i^m}^m I\right),
    \label{eq:H0_tfvscf_shifted}
\end{align}
where $C$ is the scalar reference energy defined below.
Using
\begin{equation}
    \braket{H^m_{\mathrm{mf}}}_\beta
    =\sum_{r^m}p_{r^m}^m\epsilon_{r^m}^m,
    \qquad \sum_{r^m}p_{r^m}^m=1,
\end{equation}
the reference energy becomes
\begin{align}
    C &=U-\sum_m\sum_{r^m}p_{r^m}^m
       \left(\epsilon_{r^m}^m-\epsilon_{i^m}^m\right)\nonumber\\*
      &=U-\sum_m\sum_{r^m}p_{r^m}^m\Delta\epsilon_{r^m}^m.
    \label{eq:mf_energy_correction}
\end{align}
The reference energy $C(T)$ generally depends on temperature and is evaluated from the converged tfVSCF solution at each temperature.
Since operators for different modes commute, applying $\text{e}^{-\beta H_0/2}$ to the unnormalized identity state $\ket{\mathcal I}=\bigotimes_m\left(\sum_{r^{m}}\ket{\modal{m}{r^{m}}}\otimes\ket{\tmodal{m}{r^{m}}}\right)$ gives the unnormalized thermofield state
\begin{equation}
    \ket{\Phi_\beta^{\mathrm{un}}}
    = \text{e}^{-\beta C/2}\bigotimes_{m=1}^M
      \left(\sum_{r^{m}} \text{e}^{-\beta\Delta\epsilon_{r^{m}}^{m}/2}\ket{\modal{m}{r^{m}}}\otimes\ket{\tmodal{m}{r^{m}}}\right).
    \label{eq:tfvscf_unnormalized}
\end{equation}
\begin{samepage}
Normalizing this state recovers $\ket{\Pb}$. The orthonormality of the physical and auxiliary modals then yields
\begin{align}{\label{eq: reference energy}}
    \braket{\Phi_\beta^{\mathrm{un}}|\Phi_\beta^{\mathrm{un}}}
    &=\text{e}^{-\beta C}\prod_m\sum_{r^{m}}\text{e}^{-\beta\Delta\epsilon_{r^{m}}^{m}}\nonumber\\*
    &=\text{e}^{-\beta C}Z_{\mathrm{prod}}=Z_{\mathrm{tfVSCF}}.
\end{align}
\end{samepage}
Consequently,
\begin{equation}
    -k_BT\ln Z_{\mathrm{tfVSCF}}
    = U-\sum_m\sum_{r^m}p_{r^{m}}^{m}\Delta\epsilon_{r^{m}}^{m}-k_BT\ln Z_{\mathrm{prod}}
    = F_{\mathrm{tfVSCF}},
\end{equation}
in agreement with the free energy obtained above from $U-TS$.
Thus \cref{eq:Z_tfvscf} follows from the thermofield norm with the scalar energy correction included.
This is the partition function of the mean-field Hamiltonian $H_0$ at the chosen temperature and is an approximation to the exact $Z=\tr_{\mathcal H}(\text{e}^{-\beta H})$.

To obtain the relative partition function in \cref{eq:Z_tfvscf_rel}, we first identify the lowest eigenvalue of $H_0(T)$.
The physical mean-field modals form a complete orthonormal product basis, and \cref{eq:H_mf_diag,eq:H0_tfvscf_shifted} give
\begin{equation}
    H_0(T)\bigotimes_{m=1}^M\ket{\modal{m}{r^m}}
    =\left(C(T)+\sum_m\Delta\epsilon_{r^m}^m(T)\right)
      \bigotimes_{m=1}^M\ket{\modal{m}{r^m}}.
    \label{eq:H0_product_eigenvalues}
\end{equation}
All shifted modal energies are nonnegative, and choosing the lowest modal $r^m=i^m$ for every mode makes their sum zero. The lowest eigenvalue of $H_0(T)$ is therefore $C(T)$. Shifting this energy to zero yields
\begin{align}
    Z_{\mathrm{tfVSCF}}^{\mathrm{rel}}
    &=\tr_{\mathcal H}\!\left(\text{e}^{-\beta[H_0(T)-C(T)I]}\right)\nonumber\\*
    &=\text{e}^{\beta C(T)}Z_{\mathrm{tfVSCF}}
     =Z_{\mathrm{prod}},
    \label{eq:Z_tfvscf_rel_app}
\end{align}
which proves \cref{eq:Z_tfvscf_rel}.

%The constant volume heat capacity \cite{kittelThermalPhysics} p. 63.

% ---- End sections/appendix.tex ----

\pagebreak
\begingroup
\makeatletter
\renewcommand{\@biblabel}[1]{(#1)}
\makeatother

\endgroup


\begin{thebibliography}{99}

\bibitem{baroneAnharmonicThermodynamics2004}
Barone, V. Vibrational zero-point energies and thermodynamic functions beyond the
harmonic approximation. \emph{J. Chem. Phys.} \textbf{2004}, \textit{120},
3059--3065.

\bibitem{grimmeBindingThermodynamics2012}
Grimme, S. Supramolecular binding thermodynamics by dispersion-corrected density
functional theory. \emph{Chem. Eur. J.} \textbf{2012}, \textit{18}, 9955--9964.

\bibitem{bloinoPerturbativeThermodynamics2012}
Bloino, J.; Biczysko, M.; Barone, V. General Perturbative Approach for Spectroscopy,
Thermodynamics, and Kinetics: Methodological Background and Benchmark Studies.
\emph{J. Chem. Theory Comput.} \textbf{2012}, \textit{8}, 1015--1036.

\bibitem{bowmanVSCF1978}
Bowman, J. M. Self-consistent field energies and wavefunctions for coupled oscillators.
\emph{J. Chem. Phys.} \textbf{1978}, \textit{68}, 608--610.

\bibitem{gerberRatnerSCF1979}
Gerber, R. B.; Ratner, M. A. A semiclassical self-consistent field ({SC SCF})
approximation for eigenvalues of coupled-vibration systems. \emph{Chem. Phys. Lett.}
\textbf{1979}, \textit{68}, 195--198.

\bibitem{bowman_VCI}
Bowman, J. M.; Christoffel, K.; Tobin, F. Application of SCF-SI theory to vibrational
motion in polyatomic molecules. \emph{J. Phys. Chem.} \textbf{1979},
\textit{83}, 905--912.

\bibitem{bowmanMultimode2003}
Bowman, J. M.; Carter, S.; Huang, X. {MULTIMODE}: A code to calculate rovibrational
energies of polyatomic molecules. \emph{Int. Rev. Phys. Chem.} \textbf{2003},
\textit{22}, 533--549.

\bibitem{rauhutVCISelection2007}

Rauhut, G. Configuration selection as a route towards efficient vibrational configuration
interaction calculations. \emph{J. Chem. Phys.} \textbf{2007}, \textit{127},
184109.

\bibitem{schroederRauhutVCI2022}
Schröder, B.; Rauhut, G. In \emph{Vibrational Dynamics of Molecules}, Bowman, J. M.,
Ed.; World Scientific: Singapore, 2022; Chapter 1, pp 1--40.

\bibitem{vcc}
Christiansen, O. {Vibrational coupled cluster theory}. \emph{J. Chem. Phys.}
\textbf{2004}, \textit{120}, 2149--2159.

\bibitem{vib_str_rev}
Christiansen, O. Vibrational structure theory: New vibrational wave functions methods for
calculation of anharmonic vibrational energies and vibrational contributions to molecular
properties. \emph{Phys. Chem. Chem. Phys.} \textbf{2007}, \textit{9},
2942--2953.

\bibitem{vcc_book_22}
Christiansen, O. In \emph{Vibrational Dynamics of Molecules}, Bowman, J. M., Ed.;
World Scientific: Singapore, 2022; Chapter 2, pp 41--79.

\bibitem{qinHirataThermalVCI2021}
Qin, X.; Hirata, S. Finite-temperature vibrational full configuration interaction. \emph{Mol.
Phys.} \textbf{2021}, \textit{119}, e1949503.

\bibitem{bowmanMethanePartition2001}
Bowman, J. M.; Wang, D.; Huang, X.; Huarte-Larrañaga, F.; Manthe, U. The importance of
an accurate {CH$_4$} vibrational partition function in full dimensionality calculations of
the {H + CH$_4$ $\rightarrow $ H$_2$ + CH$_3$} reaction. \emph{J. Chem. Phys.}
\textbf{2001}, \textit{114}, 9683--9684.

\bibitem{chakrabortyTruhlarEthane2006}
Chakraborty, A.; Truhlar, D. G. Converged vibrational energy levels and quantum
mechanical vibrational partition function of ethane. \emph{J. Chem. Phys.}
\textbf{2006}, \textit{124}, 184310.

\bibitem{vib_term_ccl4}

Kongsted, J.; Christiansen, O. Vibrational and thermal effects on the dipole polarizability of
methane and carbon tetrachloride from vibrational structure calculations. \emph{J. Chem.
Phys.} \textbf{2007}, \textit{127}, 154315--9.

\bibitem{chakrabortyMethaneRovibrational2004}
Chakraborty, A.; Truhlar, D. G.; Bowman, J. M.; Carter, S. Calculation of converged
rovibrational energies and partition function for methane using vibrational-rotational
configuration interaction. \emph{J. Chem. Phys.} \textbf{2004}, \textit{121},
2071--2084.

\bibitem{chakrabortyMethaneRovibrationalErratum2011}
Chakraborty, A.; Truhlar, D. G.; Bowman, J. M.; Carter, S. Erratum: ``Calculation of
converged rovibrational energies and partition function for methane using
vibrational-rotational configuration interaction'' [{J. Chem. Phys.} 121, 2071 (2004)].
\emph{J. Chem. Phys.} \textbf{2011}, \textit{135}, 119904.

\bibitem{truhlarIsaacsonEquilibrium1991}
Truhlar, D. G.; Isaacson, A. D. Simple perturbation theory estimates of equilibrium
constants from force fields. \emph{J. Chem. Phys.} \textbf{1991}, \textit{94},
357--359.

\bibitem{baroneAutomatedVPT22005}
Barone, V. Anharmonic vibrational properties by a fully automated second-order
perturbative approach. \emph{J. Chem. Phys.} \textbf{2005}, \textit{122}, 014108.

\bibitem{qinHirataThermalMBPT2023}
Qin, X.; Hirata, S. Finite-temperature many-body perturbation theory for anharmonic
vibrations: Recursions, algebraic reduction, second-quantized reduction, diagrammatic
rules, linked-diagram theorem, finite-temperature self-consistent field, and general-order
algorithm. \emph{J. Chem. Phys.} \textbf{2023}, \textit{159}, 084114.

\bibitem{vvscf}
Hansen, M. B.; Christiansen, O.; Toffoli, D.; Kongsted, J. A virtual vibrational
self-consistent-field method for efficient calculation of molecular vibrational partition
functions and thermal effects on molecular properties. \emph{J. Chem. Phys.}
\textbf{2008}, \textit{128}, 174106.

\bibitem{royPrasadThermalVSCF2009}
Roy, T. K.; Durga Prasad, M. A thermal self-consistent field theory for the calculation of
molecular vibrational partition functions. \emph{J. Chem. Phys.} \textbf{2009},
\textit{131}, 114102.

\bibitem{banikRoyPrasadThermalAverages2013}
Banik, S.; Roy, T. K.; Durga Prasad, M. A comparative study of independent particle model
based approaches for thermal averages. \emph{J. Chem. Sci.} \textbf{2013},
\textit{125}, 1267--1275.

\bibitem{monserratPeriodicVSCF2013}
Monserrat, B.; Drummond, N. D.; Needs, R. J. Anharmonic vibrational properties in
periodic systems: Energy, electron-phonon coupling, and stress. \emph{Phys. Rev. B}
\textbf{2013}, \textit{87}, 144302.

\bibitem{kapilAnharmonicFreeEnergies2019}
Kapil, V.; Engel, E.; Rossi, M.; Ceriotti, M. Assessment of Approximate Methods for
Anharmonic Free Energies. \emph{J. Chem. Theory Comput.} \textbf{2019},
\textit{15}, 5845--5857.

\bibitem{yagiWeightAveragedSpectra2015}
Yagi, K.; Li, P.-C.; Shirota, K.; Kobayashi, T.; Sugita, Y. A weight averaged approach for
predicting amide vibrational bands of a sphingomyelin bilayer. \emph{Phys. Chem. Chem.
Phys.} \textbf{2015}, \textit{17}, 29113--29123.

\bibitem{takahashiThermoFieldDynamics}
Takahashi, Y.; Umezawa, H. {Thermo} {Field} {Dynamics}. \emph{Int. J. Mod. Phys. B}
\textbf{1996}, \textit{10}, 1755--1805.

\bibitem{umezawaThermoFieldDynamics1982}
Umezawa, H.; Matsumoto, H.; Tachiki, M., \textit{Thermo Field Dynamics and Condensed
States}; North-Holland: Amsterdam, 1982.

\bibitem{harshaThermofieldQuantumChemistry2019}
Harsha, G.; Henderson, T. M.; Scuseria, G. E. Thermofield theory for finite-temperature
quantum chemistry. \emph{J. Chem. Phys.} \textbf{2019}, \textit{150}, 154109.

\bibitem{harshaThermofieldCoupledCluster2019}
Harsha, G.; Henderson, T. M.; Scuseria, G. E. Thermofield Theory for Finite-Temperature
Coupled Cluster. \emph{J. Chem. Theory Comput.} \textbf{2019}, \textit{15},
6127--6136.

\bibitem{harshaThermofieldElectronicStructure2023}

Harsha, G.; Henderson, T. M.; Scuseria, G. E. Thermofield Theory for Finite-Temperature
Electronic Structure. \emph{J. Phys. Chem. A} \textbf{2023}, \textit{127},
3063--3071.

\bibitem{gelinBorrelliThermalSchrodinger2017}
Gelin, M. F.; Borrelli, R. Thermal {Schrödinger} Equation: Efficient Tool for Simulation of
Many-Body Quantum Dynamics at Finite Temperature. \emph{Ann. Phys. (Berlin)}
\textbf{2017}, \textit{529}, 1700200.

\bibitem{borrelliGelinElectronVibrational2016}
Borrelli, R.; Gelin, M. F. Quantum electron-vibrational dynamics at finite temperature:
Thermo field dynamics approach. \emph{J. Chem. Phys.} \textbf{2016},
\textit{145}, 224101.

\bibitem{borrelliGelinExcitonicDynamics2017}
Borrelli, R.; Gelin, M. F. Simulation of Quantum Dynamics of Excitonic Systems at Finite
Temperature: an efficient method based on Thermo Field Dynamics. \emph{Sci. Rep.}
\textbf{2017}, \textit{7}, 9127.

\bibitem{borrelliGelinThermofieldReview2021}
Borrelli, R.; Gelin, M. F. Finite temperature quantum dynamics of complex systems:
Integrating thermo-field theories and tensor-train methods. \emph{Wiley Interdiscip. Rev.:
Comput. Mol. Sci.} \textbf{2021}, \textit{11}, e1539.

\bibitem{nooijenBaoThermalNormalOrdered2021}
Nooijen, M.; Bao, S. Normal ordered exponential approach to thermal properties and
time-correlation functions: general theory and simple examples. \emph{Mol. Phys.}
\textbf{2021}, \textit{119}, e1980832.

\bibitem{baoVibrationalThermofieldCoupledCluster2024}
Bao, S.; Raymond, N.; Zeng, T.; Nooijen, M. Vibrational Electronic-Thermofield Coupled
Cluster ({VE-TFCC}) Theory for Quantum Simulations of Vibronic Coupling Systems at
Thermal Equilibrium. \emph{J. Chem. Theory Comput.} \textbf{2024},
\textit{20}, 5882--5900.

\bibitem{kittelThermalPhysics}
Kittel, C.; Kroemer, H., \textit{Thermal physics}, 2d ed; W. H. Freeman: San Francisco,
1980.

\bibitem{sakuraiModernQuantumMechanics}
Sakurai, J. J.; Napolitano, J., \textit{Modern Quantum Mechanics}, 3rd ed.; Cambridge
University Press: 2020.

\bibitem{feynmanStatisticalMechanics}
Feynman, R. P., \textit{Statistical Mechanics: A Set of Lectures}; Advanced Book Classics;
Westview Press: Boulder, CO, 1998.

\bibitem{desernoRayleighRitzGibbsBogoliubov}
Deserno, M. Rayleigh-{Ritz} and {Gibbs}-{Bogoliubov}. \emph{Department of Chemistry
and Biochemistry, UCLA, USA} \textbf{2004}.

\bibitem{neumann}
Von Neumann, J., \textit{Mathematical Foundations of quantum mechanics}; Princeton
University Press: 1955.

\bibitem{ManyModeSq}
Christiansen, O. A second quantization formulation of multi-mode dynamics. \emph{J.
Chem. Phys.} \textbf{2004}, \textit{120}, 2140--2148.

\bibitem{ls_vscf09}
Hansen, M. B.; Sparta, M.; Seidler, P.; Toffoli, D.; Christiansen, O. New formulation and
implementation of vibrational self-consistent field theory. \emph{J. Chem. Theory
Comput.} \textbf{2010}, \textit{6}, 235--248.

\bibitem{MidasCpp2026100}
Christiansen, O. et al. {MidasCpp}, \url
{https://source.coderefinery.org/midascpp/midascpp}, version 2026.10.0, 2026.

\bibitem{adga2009}
Sparta, M.; Toffoli, D.; Christiansen, O. An Adaptive Density-Guided Approach for the
generation of potential energy surfaces of polyatomic molecules. \emph{Theor. Chem.
Acc.} \textbf{2009}, \textit{123}, 413--429.

\bibitem{genfitbas}
Klinting, E. L.; Thomsen, B.; Godtliebsen, I. H.; Christiansen, O. Employing general
fit-bases for construction of potential energy surfaces with an adaptive density-guided
approach. \emph{J. Chem. Phys.} \textbf{2018}, \textit{148}, 064113.

\bibitem{raghavachariCCSDT1989}
Raghavachari, K.; Trucks, G. W.; Pople, J. A.; Head-Gordon, M. A fifth-order perturbation
comparison of electron correlation theories. \emph{Chem. Phys. Lett.}
\textbf{1989}, \textit{157}, 479--483.

\bibitem{dunningCorrelationConsistent1989}
Dunning Jr., T. H. Gaussian basis sets for use in correlated molecular calculations. {I}. The
atoms boron through neon and hydrogen. \emph{J. Chem. Phys.} \textbf{1989},
\textit{90}, 1007--1023.

\bibitem{woonDunningAlAr1993}
Woon, D. E.; Dunning Jr., T. H. Gaussian basis sets for use in correlated molecular
calculations. {III}. The atoms aluminum through argon. \emph{J. Chem. Phys.}
\textbf{1993}, \textit{98}, 1358--1371.

\bibitem{wilsonGaKr1999}
Wilson, A. K.; Woon, D. E.; Peterson, K. A.; Dunning Jr., T. H. Gaussian basis sets for use
in correlated molecular calculations. {IX}. The atoms gallium through krypton. \emph{J.
Chem. Phys.} \textbf{1999}, \textit{110}, 7667--7676.

\bibitem{orca_6_0}
Neese, F. Software Update: The ORCA Program System---Version 6.0. \emph{Wiley
Interdiscip. Rev.: Comput. Mol. Sci.} \textbf{2025}, \textit{15}, DOI: \href
{https://doi.org/10.1002/wcms.70019} {\nolinkurl {10.1002/wcms.70019}}.

\bibitem{polysphc}
Klinting, E. L.; Lauvergnat, D.; Christiansen, O. Vibrational Coupled Cluster Computations
in Polyspherical Coordinates with the Exact Analytical Kinetic Energy Operator. \emph{J.
Chem. Theory Comput.} \textbf{2020}, \textit{16}, 4505--4520.

\bibitem{bader_vibrationally_2023}
Bader, F.; Lauvergnat, D.; Christiansen, O. Vibrationally correlated calculations in
polyspherical coordinates: {Taylor} expansion-based kinetic energy operators. \emph{J.
Chem. Phys.} \textbf{2023}, \textit{159}, 214107.

\bibitem{weigendRIMP21998}
Weigend, F.; Häser, M.; Patzelt, H.; Ahlrichs, R. {RI-MP2}: Optimized auxiliary basis sets
and demonstration of efficiency. \emph{Chem. Phys. Lett.} \textbf{1998},
\textit{294}, 143--152.

\bibitem{genvcc09}
Seidler, P.; Christiansen, O. Automatic derivation and evaluation of vibrational coupled
cluster theory equations. \emph{J. Chem. Phys.} \textbf{2009}, \textit{131},
234109--15.

\bibitem{bsplinevib}
Toffoli, D.; Sparta, M.; Christiansen, O. Accurate multimode vibrational calculations using
a {B}-spline basis: theory, tests and application to dioxirane and diazirinone. \emph{Mol.
Phys.} \textbf{2011}, \textit{109}, 673--685.

\bibitem{xtb}
Bannwarth, C.; Caldeweyher, E.; Ehlert, S.; Hansen, A.; Pracht, P.; Seibert, J.; Spicher, S.;
Grimme, S. Extended tight-binding quantum chemistry methods. \emph{Wiley Interdiscip.
Rev.: Comput. Mol. Sci.} \textbf{2021}, \textit{11}, e1493.

\bibitem{Bannwarth2019}
Bannwarth, C.; Ehlert, S.; Grimme, S. {GFN2-xTB}---An Accurate and Broadly
Parametrized Self-Consistent Tight-Binding Quantum Chemical Method with Multipole
Electrostatics and Density-Dependent Dispersion Contributions. \emph{J. Chem. Theory
Comput.} \textbf{2019}, \textit{15}, 1652--1671.

\bibitem{grendel}
Centre for {S}cientific {C}omputing, {A}arhus {U}niversity,
http://www.cscaa.dk/index.php.

\bibitem{martinKesharwaniHarmonicFrequencies2014}
Martin, J. M. L.; Kesharwani, M. K. Assessment of {CCSD(T)-F12} Approximations and
Basis Sets for Harmonic Vibrational Frequencies. \emph{J. Chem. Theory Comput.}
\textbf{2014}, \textit{10}, 2085--2090.

\bibitem{kartonMartinW4Spectroscopy2010}
Karton, A.; Martin, J. M. L. Performance of {W4} Theory for Spectroscopic Constants and
Electrical Properties of Small Molecules. \emph{J. Chem. Phys.} \textbf{2010},
\textit{133}, 144102.

\bibitem{Isoprene_emissions}
Guenther, A. et al. A global model of natural volatile organic compound emissions.
\emph{J. Geophys. Res.: Atmos.} \textbf{1995}, \textit{100}, 8873--8892.

\bibitem{isoprene_reactions}
Claeys, M.; Graham, B.; Vas, G.; Wang, W.; Vermeylen, R.; Pashynska, V.; Cafmeyer, J.;
Guyon, P.; Andreae, M. O.; Artaxo, P.; Maenhaut, W. Formation of Secondary Organic
Aerosols Through Photooxidation of Isoprene. \emph{Science} \textbf{2004},
\textit{303}, 1173--1176.

\bibitem{isoprene_reactions2}
Stone, D.; Evans, M. J.; Edwards, P. M.; Commane, R.; Ingham, T.; Rickard, A. R.;
Brookes, D. M.; Hopkins, J.; Leigh, R. J.; Lewis, A. C.; Monks, P. S.; Oram, D.;
Reeves, C. E.; Stewart, D.; Heard, D. E. Isoprene oxidation mechanisms: measurements and
modelling of OH and HO$_{2}$ over a South-East Asian tropical rainforest during the OP3
field campaign. \emph{Atmos. Chem. Phys.} \textbf{2011}, \textit{11},
6749--6771.

\bibitem{isoprene_rotamers}
Franke, P. R.; Douberly, G. E. Rotamers of Isoprene: Infrared Spectroscopy in Helium
Droplets and Ab Initio Thermochemistry. \emph{J. Phys. Chem. A} \textbf{2018},
\textit{122}, 148--158.

\end{thebibliography}
\end{document}

\maketitle

\section{ADGA computational details}\label{si:adga}
\textit{Electronic theory} specifies the level of electronic structure theory used for the single-point energy calculations. \textit{Basis} specifies the type of vibrational basis used in the VSCF calculations that provide the ADGA density. \textit{Analyze states} specifies the number of individually optimized VSCF states whose densities are averaged to guide the placement of single points. The \textit{scaling factor} controls the extension of the coordinate domain covered by the basis beyond the ADGA grid boundaries. \textit{Max extension} specifies the maximum extension of the basis boundaries in units of the mass-scaled normal coordinates $Q_m$. 
For all ADGA calculations, the default thresholds $\epsilon_{\mathrm{rel}} = 10^{-2}$, $\epsilon_{\mathrm{abs}} = 10^{-6}$ and $\epsilon_{\rho} = 10^{-3}$ were used.

\begin{table}[h]
    \centering
\caption{ADGA settings for potential-energy surface construction (X = F, Cl, or Br).}
\label{tab:appendix_ADGA_settings}

    \begin{tabular}{c c c c c c }
    \hline
    \hline
        & \textbf{Electronic theory} & \textbf{Basis} & \textbf{Analyze states}  & \textbf{Scaling factor} & \textbf{Max extension} \\
        \textbf{\ce{HSiX}} & CCSD(T)/cc-pVTZ& B-spline & 10 & 1.1 & 15\\
        \textbf{\ce{COX2}} & CCSD(T)/cc-pVTZ & B-spline & 10 & 1.1 & 15 \\
        \textbf{Isoprene}  & RI-MP2/cc-pVDZ & B-spline & 6  & 1.1 & 10\\
        \textbf{PAHs}      & xTB &  B-spline & 6  & 1.1 & 15  \\
        \hline
    \end{tabular}
\end{table}
\clearpage

\section{Harmonic vibrational frequencies}\label{si:harmonic_frequencies}
\begin{table}[h]
    \centering
\caption{Harmonic vibrational frequencies of \ce{HSiX} (X = F, Cl, Br).}
\label{tab:harmonic_frequencies_HSiX}

    \begin{tabular}{c c c c }
          & \ce{HSiF} & \ce{HSiCl} & \ce{HSiBr} \\
         \hline
         \hline 
         $\nu_1 [\mathrm{cm^{-1}}]$ & $852.9$ & $526.4$ & $415.9$ \\
         $\nu_2 [\mathrm{cm^{-1}}]$ & $881.5$ & $817.3$ & $783.2$  \\
         $\nu_3 [\mathrm{cm^{-1}}]$ & $2002$ & $2042$ & $2049$ \\
         \hline
    \end{tabular}
\end{table}
\begin{table}[h]
    \centering
\caption{Harmonic vibrational frequencies of \ce{COX2} (X = F, Cl, Br).}
\label{tab:harmonic_frequencies_COX2}

    \begin{tabular}{c c c c}
         & \ce{COF2} & \ce{COCl2} & \ce{COBr2} \\
         \hline
         \hline
         $\nu_1 [\mathrm{cm^{-1}}]$ & $588.7$ & $301.9$ & $181.3$ \\
         $\nu_2 [\mathrm{cm^{-1}}]$ & $626.1$ & $445.0$  & $354.5$\\
         $\nu_3 [\mathrm{cm^{-1}}]$ & $786.1$ & $573.1$ & $433.2$\\
         $\nu_4 [\mathrm{cm^{-1}}]$ & $983.5$ & $587.1$ & $522.4$\\
         $\nu_5 [\mathrm{cm^{-1}}]$ & $1294$ & $861.1$ & $763.6$ \\
         $\nu_6 [\mathrm{cm^{-1}}]$ & $1978$ & $1851$ & $1846$\\ 
         \hline 
    \end{tabular}
\end{table}
\clearpage
\section{PAH structures}{\label{si:PAH_struct}}
\begin{figure}[h!]
    \centering
    \includegraphics[width=1.0\linewidth]{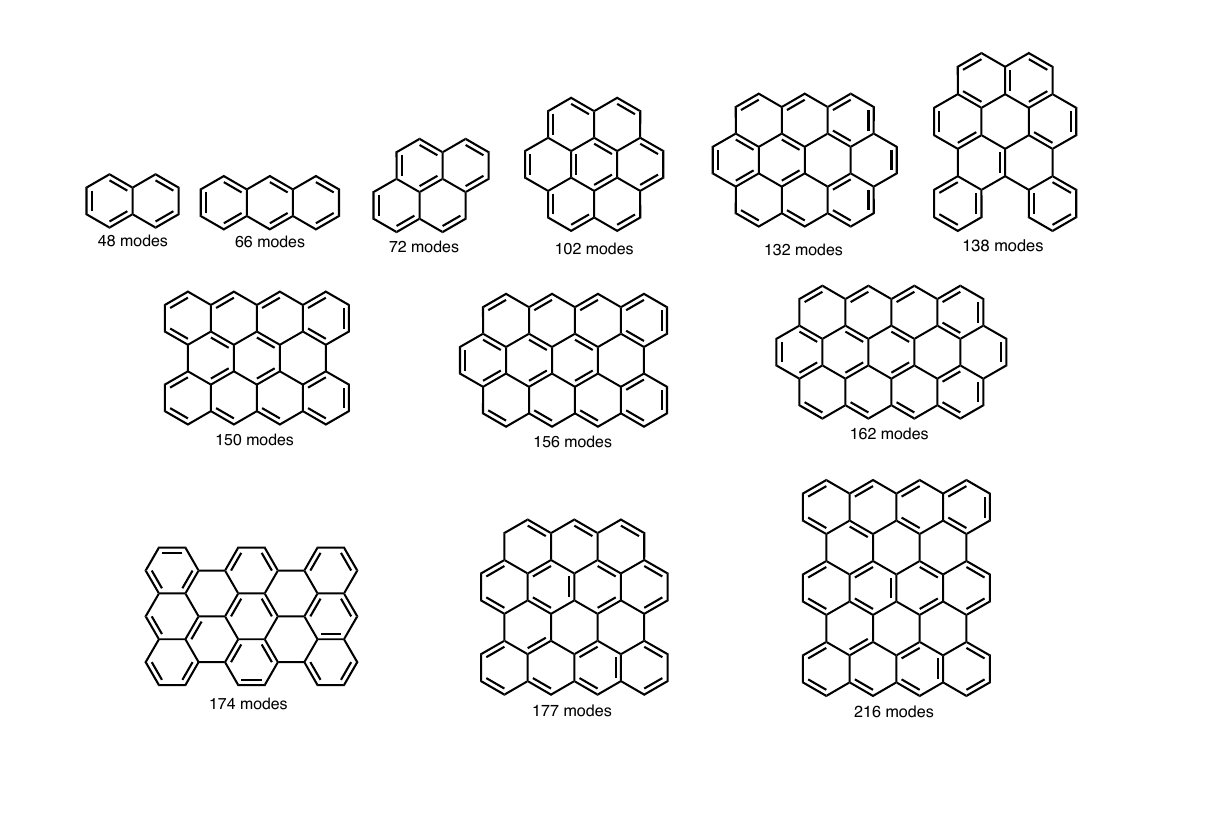}
    \caption{Structures of the polycyclic aromatic hydrocarbons (PAHs) used in the tfVSCF timing calculations.}
    \label{fig:PAH_struct}
\end{figure}

\clearpage
\section{\texorpdfstring{H$_2$O$_2$}{H2O2} thermal properties and modal-space convergence}\label{si:h2o2_thermal_properties}

% ---- Begin sections/h2o2-thermal-properties-300-600K.tex ----
% Include from si.tex with \input{sections/h2o2-thermal-properties-300-600K}.
% Required packages: amsmath, booktabs, longtable, array, caption, setspace.
\begingroup
\singlespacing
\setlength{\parindent}{0pt}
\setlength{\LTcapwidth}{\linewidth}
\setlength{\LTleft}{\fill}
\setlength{\LTright}{\fill}
\captionsetup{font=small,labelfont=bf,justification=raggedright,singlelinecheck=false}
\newsavebox{\hTwoOTwoTableMeasure}

\begingroup
\fontsize{10}{12}\selectfont
\setlength{\tabcolsep}{3.0pt}
\renewcommand{\arraystretch}{1.00}
\sbox{\hTwoOTwoTableMeasure}{%
\begin{tabular}{@{}lcrrrrrrr@{}}
$X$ & $(n^1,\ldots,n^6)$ & $N$ & $Z^{\mathrm{rel}}_{\mathrm{vVSCF}}$ & $\delta Z^{\mathrm{rel}}_{\mathrm{v}}$ & $Z^{\mathrm{rel}}_{\mathrm{tfVSCF}}$ & $\delta Z^{\mathrm{rel}}_{\mathrm{tfVSCF}}$ & $Z^{\mathrm{rel}}_{\mathrm{FVCI}}$ & $\Delta Z^{\mathrm{rel}}$ \\
\multicolumn{9}{@{}l}{\textbf{$T=300$ K}} \\*
\addlinespace[2pt]
$10^{-2}$ & $(2,2,2,2,2,7)$ & $224$ & $2.5070613$ & $3.4\times10^{-3}$ & $2.5075934$ & $3.4\times10^{-3}$ & $2.5297834$ & $2.2\times10^{-2}$ \\
$10^{-3}$ & $(2,2,2,2,2,8)$ & $256$ & $2.5092666$ & $1.2\times10^{-3}$ & $2.5098049$ & $1.2\times10^{-3}$ & $2.5346392$ & $2.5\times10^{-2}$ \\
$10^{-4}$ & $(3,2,2,2,2,10)$ & $480$ & $2.5103908$ & $7.3\times10^{-5}$ & $2.5109357$ & $7.3\times10^{-5}$ & $2.5494828$ & $3.9\times10^{-2}$ \\
$10^{-5}$ & $(3,2,2,2,2,12)$ & $576$ & $2.5104465$ & $1.7\times10^{-5}$ & $2.5109917$ & $1.7\times10^{-5}$ & $2.5497343$ & $3.9\times10^{-2}$ \\
$10^{-6}$ & $(4,2,3,2,3,13)$ & $1872$ & $2.5104630$ & $5.8\times10^{-7}$ & $2.5110081$ & $5.9\times10^{-7}$ & $2.5563497$ & $4.5\times10^{-2}$ \\
 & $(6,2,4,2,4,18)$ & $6912$ &  &  & $2.5110087$ & $5.2\times10^{-11}$ & $2.5572054$ & $4.6\times10^{-2}$ \\
 & $(7,2,5,2,5,20)$ & $14000$ &  &  & $2.5110087$ & $4.6\times10^{-13}$ & $2.5572678$ & $4.6\times10^{-2}$ \\
\addlinespace[2pt]
\textit{Full} & $100\ \mathrm{each}$ & $10^{12}$ & $2.5104636$ &  & $2.5110087$ &  & \textemdash & \textemdash \\
\addlinespace[7pt]
\multicolumn{9}{@{}l}{\textbf{$T=400$ K}} \\*
\addlinespace[2pt]
$10^{-2}$ & $(2,2,2,2,2,8)$ & $256$ & $2.9404313$ & $1.0\times10^{-2}$ & $2.9417475$ & $1.0\times10^{-2}$ & $2.9652366$ & $2.3\times10^{-2}$ \\
$10^{-3}$ & $(3,2,2,2,2,10)$ & $480$ & $2.9495447$ & $1.3\times10^{-3}$ & $2.9509332$ & $1.3\times10^{-3}$ & $3.0100311$ & $5.9\times10^{-2}$ \\
$10^{-4}$ & $(3,2,2,2,2,12)$ & $576$ & $2.9503093$ & $5.4\times10^{-4}$ & $2.9517014$ & $5.4\times10^{-4}$ & $3.0116451$ & $6.0\times10^{-2}$ \\
$10^{-5}$ & $(4,2,3,2,3,14)$ & $2016$ & $2.9508330$ & $1.4\times10^{-5}$ & $2.9522234$ & $1.4\times10^{-5}$ & $3.0324015$ & $8.0\times10^{-2}$ \\
$10^{-6}$ & $(5,2,3,2,3,16)$ & $2880$ & $2.9508439$ & $3.0\times10^{-6}$ & $2.9522345$ & $2.9\times10^{-6}$ & $3.0332581$ & $8.1\times10^{-2}$ \\
 & $(6,2,4,2,4,18)$ & $6912$ &  &  & $2.9522373$ & $3.7\times10^{-8}$ & $3.0353233$ & $8.3\times10^{-2}$ \\
 & $(7,2,5,2,5,20)$ & $14000$ &  &  & $2.9522374$ & $7.8\times10^{-10}$ & $3.0355605$ & $8.3\times10^{-2}$ \\
\addlinespace[2pt]
\textit{Full} & $100\ \mathrm{each}$ & $10^{12}$ & $2.9508468$ &  & $2.9522374$ &  & \textemdash & \textemdash \\
\addlinespace[7pt]
\multicolumn{9}{@{}l}{\textbf{$T=500$ K}} \\*
\addlinespace[2pt]
$10^{-2}$ & $(2,2,2,2,2,9)$ & $288$ & $3.4713119$ & $2.9\times10^{-2}$ & $3.4735353$ & $3.0\times10^{-2}$ & $3.4922989$ & $1.9\times10^{-2}$ \\
$10^{-3}$ & $(3,2,2,2,2,12)$ & $576$ & $3.4961004$ & $4.6\times10^{-3}$ & $3.4986614$ & $4.6\times10^{-3}$ & $3.5776422$ & $7.9\times10^{-2}$ \\
$10^{-4}$ & $(4,2,3,2,3,14)$ & $2016$ & $3.5004600$ & $2.3\times10^{-4}$ & $3.5030235$ & $2.3\times10^{-4}$ & $3.6277953$ & $1.2\times10^{-1}$ \\
$10^{-5}$ & $(5,2,3,2,3,16)$ & $2880$ & $3.5006190$ & $6.9\times10^{-5}$ & $3.5031866$ & $6.8\times10^{-5}$ & $3.6304344$ & $1.3\times10^{-1}$ \\
$10^{-6}$ & $(6,2,4,2,4,18)$ & $6912$ & $3.5006859$ & $2.1\times10^{-6}$ & $3.5032527$ & $2.1\times10^{-6}$ & $3.6358896$ & $1.3\times10^{-1}$ \\
 & $(7,2,5,2,5,20)$ & $14000$ &  &  & $3.5032547$ & $9.6\times10^{-8}$ & $3.6366079$ & $1.3\times10^{-1}$ \\
\addlinespace[2pt]
\textit{Full} & $100\ \mathrm{each}$ & $10^{12}$ & $3.5006881$ &  & $3.5032548$ &  & \textemdash & \textemdash \\
\addlinespace[7pt]
\multicolumn{9}{@{}l}{\textbf{$T=600$ K}} \\*
\addlinespace[2pt]
$10^{-2}$ & $(3,2,2,2,2,11)$ & $528$ & $4.1561792$ & $2.4\times10^{-2}$ & $4.1605680$ & $2.4\times10^{-2}$ & $4.2523196$ & $9.2\times10^{-2}$ \\
$10^{-3}$ & $(4,2,3,2,3,14)$ & $2016$ & $4.1788717$ & $1.6\times10^{-3}$ & $4.1833658$ & $1.6\times10^{-3}$ & $4.3610735$ & $1.8\times10^{-1}$ \\
$10^{-4}$ & $(5,2,3,2,3,16)$ & $2880$ & $4.1798743$ & $6.1\times10^{-4}$ & $4.1843987$ & $6.0\times10^{-4}$ & $4.3680780$ & $1.8\times10^{-1}$ \\
$10^{-5}$ & $(6,2,4,2,4,18)$ & $6912$ & $4.1804473$ & $3.4\times10^{-5}$ & $4.1849693$ & $3.4\times10^{-5}$ & $4.3807698$ & $2.0\times10^{-1}$ \\
$10^{-6}$ & $(7,2,5,2,5,20)$ & $14000$ & $4.1804787$ & $2.5\times10^{-6}$ & $4.1850009$ & $2.6\times10^{-6}$ & $4.3827167$ & $2.0\times10^{-1}$ \\
\addlinespace[2pt]
\textit{Full} & $100\ \mathrm{each}$ & $10^{12}$ & $4.1804812$ &  & $4.1850035$ &  & \textemdash & \textemdash \\
\addlinespace[7pt]
\end{tabular}}
\typeout{TABLE-Z-WIDTH: \the\wd\hTwoOTwoTableMeasure; AVAILABLE: \the\linewidth}
\ifdim\wd\hTwoOTwoTableMeasure>\linewidth
\PackageError{thermal-tables}{Table Z exceeds text width}{Adjust the table formatting.}
\fi
\begin{longtable}{@{}lcrrrrrrr@{}}
\caption{Shifted vibrational partition functions $Z^{\mathrm{rel}}$ of \ce{H2O2} at 300--600 K.}\label{tab:si-h2o2-Z}\\
\toprule
$X$ & $(n^1,\ldots,n^6)$ & $N$ & $Z^{\mathrm{rel}}_{\mathrm{vVSCF}}$ & $\delta Z^{\mathrm{rel}}_{\mathrm{v}}$ & $Z^{\mathrm{rel}}_{\mathrm{tfVSCF}}$ & $\delta Z^{\mathrm{rel}}_{\mathrm{tfVSCF}}$ & $Z^{\mathrm{rel}}_{\mathrm{FVCI}}$ & $\Delta Z^{\mathrm{rel}}$ \\
\midrule
\endfirsthead
\caption[]{Shifted vibrational partition functions $Z^{\mathrm{rel}}$ of \ce{H2O2} at 300--600 K (continued).}\\
\toprule
$X$ & $(n^1,\ldots,n^6)$ & $N$ & $Z^{\mathrm{rel}}_{\mathrm{vVSCF}}$ & $\delta Z^{\mathrm{rel}}_{\mathrm{v}}$ & $Z^{\mathrm{rel}}_{\mathrm{tfVSCF}}$ & $\delta Z^{\mathrm{rel}}_{\mathrm{tfVSCF}}$ & $Z^{\mathrm{rel}}_{\mathrm{FVCI}}$ & $\Delta Z^{\mathrm{rel}}$ \\
\midrule
\endhead
\midrule
\multicolumn{9}{r}{\footnotesize Continued on next page}\\
\endfoot
\bottomrule
\endlastfoot
\multicolumn{9}{@{}l}{\textbf{$T=300$ K}} \\*
\addlinespace[2pt]
$10^{-2}$ & $(2,2,2,2,2,7)$ & $224$ & $2.5070613$ & $3.4\times10^{-3}$ & $2.5075934$ & $3.4\times10^{-3}$ & $2.5297834$ & $2.2\times10^{-2}$ \\
$10^{-3}$ & $(2,2,2,2,2,8)$ & $256$ & $2.5092666$ & $1.2\times10^{-3}$ & $2.5098049$ & $1.2\times10^{-3}$ & $2.5346392$ & $2.5\times10^{-2}$ \\
$10^{-4}$ & $(3,2,2,2,2,10)$ & $480$ & $2.5103908$ & $7.3\times10^{-5}$ & $2.5109357$ & $7.3\times10^{-5}$ & $2.5494828$ & $3.9\times10^{-2}$ \\
$10^{-5}$ & $(3,2,2,2,2,12)$ & $576$ & $2.5104465$ & $1.7\times10^{-5}$ & $2.5109917$ & $1.7\times10^{-5}$ & $2.5497343$ & $3.9\times10^{-2}$ \\
$10^{-6}$ & $(4,2,3,2,3,13)$ & $1872$ & $2.5104630$ & $5.8\times10^{-7}$ & $2.5110081$ & $5.9\times10^{-7}$ & $2.5563497$ & $4.5\times10^{-2}$ \\
 & $(6,2,4,2,4,18)$ & $6912$ &  &  & $2.5110087$ & $5.2\times10^{-11}$ & $2.5572054$ & $4.6\times10^{-2}$ \\
 & $(7,2,5,2,5,20)$ & $14000$ &  &  & $2.5110087$ & $4.6\times10^{-13}$ & $2.5572678$ & $4.6\times10^{-2}$ \\
\addlinespace[2pt]
\textit{Full} & $100\ \mathrm{each}$ & $10^{12}$ & $2.5104636$ &  & $2.5110087$ &  & \textemdash & \textemdash \\
\addlinespace[7pt]
\multicolumn{9}{@{}l}{\textbf{$T=400$ K}} \\*
\addlinespace[2pt]
$10^{-2}$ & $(2,2,2,2,2,8)$ & $256$ & $2.9404313$ & $1.0\times10^{-2}$ & $2.9417475$ & $1.0\times10^{-2}$ & $2.9652366$ & $2.3\times10^{-2}$ \\
$10^{-3}$ & $(3,2,2,2,2,10)$ & $480$ & $2.9495447$ & $1.3\times10^{-3}$ & $2.9509332$ & $1.3\times10^{-3}$ & $3.0100311$ & $5.9\times10^{-2}$ \\
$10^{-4}$ & $(3,2,2,2,2,12)$ & $576$ & $2.9503093$ & $5.4\times10^{-4}$ & $2.9517014$ & $5.4\times10^{-4}$ & $3.0116451$ & $6.0\times10^{-2}$ \\
$10^{-5}$ & $(4,2,3,2,3,14)$ & $2016$ & $2.9508330$ & $1.4\times10^{-5}$ & $2.9522234$ & $1.4\times10^{-5}$ & $3.0324015$ & $8.0\times10^{-2}$ \\
$10^{-6}$ & $(5,2,3,2,3,16)$ & $2880$ & $2.9508439$ & $3.0\times10^{-6}$ & $2.9522345$ & $2.9\times10^{-6}$ & $3.0332581$ & $8.1\times10^{-2}$ \\
 & $(6,2,4,2,4,18)$ & $6912$ &  &  & $2.9522373$ & $3.7\times10^{-8}$ & $3.0353233$ & $8.3\times10^{-2}$ \\
 & $(7,2,5,2,5,20)$ & $14000$ &  &  & $2.9522374$ & $7.8\times10^{-10}$ & $3.0355605$ & $8.3\times10^{-2}$ \\
\addlinespace[2pt]
\textit{Full} & $100\ \mathrm{each}$ & $10^{12}$ & $2.9508468$ &  & $2.9522374$ &  & \textemdash & \textemdash \\
\addlinespace[7pt]
\multicolumn{9}{@{}l}{\textbf{$T=500$ K}} \\*
\addlinespace[2pt]
$10^{-2}$ & $(2,2,2,2,2,9)$ & $288$ & $3.4713119$ & $2.9\times10^{-2}$ & $3.4735353$ & $3.0\times10^{-2}$ & $3.4922989$ & $1.9\times10^{-2}$ \\
$10^{-3}$ & $(3,2,2,2,2,12)$ & $576$ & $3.4961004$ & $4.6\times10^{-3}$ & $3.4986614$ & $4.6\times10^{-3}$ & $3.5776422$ & $7.9\times10^{-2}$ \\
$10^{-4}$ & $(4,2,3,2,3,14)$ & $2016$ & $3.5004600$ & $2.3\times10^{-4}$ & $3.5030235$ & $2.3\times10^{-4}$ & $3.6277953$ & $1.2\times10^{-1}$ \\
$10^{-5}$ & $(5,2,3,2,3,16)$ & $2880$ & $3.5006190$ & $6.9\times10^{-5}$ & $3.5031866$ & $6.8\times10^{-5}$ & $3.6304344$ & $1.3\times10^{-1}$ \\
$10^{-6}$ & $(6,2,4,2,4,18)$ & $6912$ & $3.5006859$ & $2.1\times10^{-6}$ & $3.5032527$ & $2.1\times10^{-6}$ & $3.6358896$ & $1.3\times10^{-1}$ \\
 & $(7,2,5,2,5,20)$ & $14000$ &  &  & $3.5032547$ & $9.6\times10^{-8}$ & $3.6366079$ & $1.3\times10^{-1}$ \\
\addlinespace[2pt]
\textit{Full} & $100\ \mathrm{each}$ & $10^{12}$ & $3.5006881$ &  & $3.5032548$ &  & \textemdash & \textemdash \\
\addlinespace[7pt]
\multicolumn{9}{@{}l}{\textbf{$T=600$ K}} \\*
\addlinespace[2pt]
$10^{-2}$ & $(3,2,2,2,2,11)$ & $528$ & $4.1561792$ & $2.4\times10^{-2}$ & $4.1605680$ & $2.4\times10^{-2}$ & $4.2523196$ & $9.2\times10^{-2}$ \\
$10^{-3}$ & $(4,2,3,2,3,14)$ & $2016$ & $4.1788717$ & $1.6\times10^{-3}$ & $4.1833658$ & $1.6\times10^{-3}$ & $4.3610735$ & $1.8\times10^{-1}$ \\
$10^{-4}$ & $(5,2,3,2,3,16)$ & $2880$ & $4.1798743$ & $6.1\times10^{-4}$ & $4.1843987$ & $6.0\times10^{-4}$ & $4.3680780$ & $1.8\times10^{-1}$ \\
$10^{-5}$ & $(6,2,4,2,4,18)$ & $6912$ & $4.1804473$ & $3.4\times10^{-5}$ & $4.1849693$ & $3.4\times10^{-5}$ & $4.3807698$ & $2.0\times10^{-1}$ \\
$10^{-6}$ & $(7,2,5,2,5,20)$ & $14000$ & $4.1804787$ & $2.5\times10^{-6}$ & $4.1850009$ & $2.6\times10^{-6}$ & $4.3827167$ & $2.0\times10^{-1}$ \\
\addlinespace[2pt]
\textit{Full} & $100\ \mathrm{each}$ & $10^{12}$ & $4.1804812$ &  & $4.1850035$ &  & \textemdash & \textemdash \\
\addlinespace[7pt]
\end{longtable}
\endgroup
\begin{minipage}{\linewidth}\fontsize{9}{11}\selectfont
$Z^{\mathrm{rel}}$ is dimensionless. Modal counts and population cutoffs $X$ are shown. A blank entry in the $X$ column denotes an additional reference calculation with fixed modal counts.\par\smallskip
$\delta Z^{\mathrm{rel}}_{\mathrm{v}}=Z^{\mathrm{rel}}_{\mathrm{v},\mathrm{full}}-Z^{\mathrm{rel}}_{\mathrm{v},n}$; $\delta Z^{\mathrm{rel}}_{\mathrm{tfVSCF}}=Z^{\mathrm{rel}}_{\mathrm{tfVSCF},\mathrm{full}}-Z^{\mathrm{rel}}_{\mathrm{tfVSCF},n}$; $\Delta Z^{\mathrm{rel}}=Z^{\mathrm{rel}}_{\mathrm{FVCI},n}-Z^{\mathrm{rel}}_{\mathrm{tfVSCF},n}$. All differences are signed. $N=\prod_m n^m$. The full reference calculations retain 100 modals per mode.\par\smallskip $Z^{\mathrm{rel}}_{\mathrm{vVSCF}}$ and $Z^{\mathrm{rel}}_{\mathrm{tfVSCF}}$ are products of one-mode partition functions evaluated with each modal spectrum referenced to its lowest energy. $Z^{\mathrm{rel}}_{\mathrm{FVCI}}=\sum_i\exp[-(E_i-E_0)/(k_{\mathrm B}T)]$ uses the complete spectrum of each selected space. 
\end{minipage}
\clearpage
\begingroup
\fontsize{10}{12}\selectfont
\setlength{\tabcolsep}{3.0pt}
\renewcommand{\arraystretch}{1.08}
\sbox{\hTwoOTwoTableMeasure}{%
\begin{tabular}{@{}lcrrrrr@{}}
$X$ & $(n^1,\ldots,n^6)$ & $N$ & $(U-E_0)_{\mathrm{tfVSCF}}$ & $\delta (U-E_0)_{\mathrm{tfVSCF}}$ & $(U-E_0)_{\mathrm{FVCI}}$ & $\Delta(U-E_0)$ \\
\multicolumn{7}{@{}l}{\textbf{$T=300$ K}} \\*
\addlinespace[2pt]
$10^{-2}$ & $(2,2,2,2,2,7)$ & $224$ & $1149.868$ & $2.2\times10^{1}$ & $1144.252$ & $-5.6\times10^{0}$ \\
$10^{-3}$ & $(2,2,2,2,2,8)$ & $256$ & $1162.453$ & $9.4\times10^{0}$ & $1161.660$ & $-7.9\times10^{-1}$ \\
$10^{-4}$ & $(3,2,2,2,2,10)$ & $480$ & $1171.094$ & $7.7\times10^{-1}$ & $1215.477$ & $4.4\times10^{1}$ \\
$10^{-5}$ & $(3,2,2,2,2,12)$ & $576$ & $1171.643$ & $2.2\times10^{-1}$ & $1216.989$ & $4.5\times10^{1}$ \\
$10^{-6}$ & $(4,2,3,2,3,13)$ & $1872$ & $1171.857$ & $8.7\times10^{-3}$ & $1239.348$ & $6.7\times10^{1}$ \\
 & $(6,2,4,2,4,18)$ & $6912$ & $1171.865$ & $1.3\times10^{-6}$ & $1242.461$ & $7.1\times10^{1}$ \\
 & $(7,2,5,2,5,20)$ & $14000$ & $1171.865$ & $9.7\times10^{-9}$ & $1242.713$ & $7.1\times10^{1}$ \\
\addlinespace[2pt]
\textit{Full} & $100\ \mathrm{each}$ & $10^{12}$ & $1171.865$ &  & \textemdash & \textemdash \\
\addlinespace[7pt]
\multicolumn{7}{@{}l}{\textbf{$T=400$ K}} \\*
\addlinespace[2pt]
$10^{-2}$ & $(2,2,2,2,2,8)$ & $256$ & $2145.419$ & $7.2\times10^{1}$ & $2104.432$ & $-4.1\times10^{1}$ \\
$10^{-3}$ & $(3,2,2,2,2,10)$ & $480$ & $2205.417$ & $1.2\times10^{1}$ & $2250.953$ & $4.6\times10^{1}$ \\
$10^{-4}$ & $(3,2,2,2,2,12)$ & $576$ & $2211.734$ & $6.0\times10^{0}$ & $2260.816$ & $4.9\times10^{1}$ \\
$10^{-5}$ & $(4,2,3,2,3,14)$ & $2016$ & $2217.500$ & $2.0\times10^{-1}$ & $2335.352$ & $1.2\times10^{2}$ \\
$10^{-6}$ & $(5,2,3,2,3,16)$ & $2880$ & $2217.655$ & $4.9\times10^{-2}$ & $2339.134$ & $1.2\times10^{2}$ \\
 & $(6,2,4,2,4,18)$ & $6912$ & $2217.704$ & $8.2\times10^{-4}$ & $2347.158$ & $1.3\times10^{2}$ \\
 & $(7,2,5,2,5,20)$ & $14000$ & $2217.704$ & $2.0\times10^{-5}$ & $2348.207$ & $1.3\times10^{2}$ \\
\addlinespace[2pt]
\textit{Full} & $100\ \mathrm{each}$ & $10^{12}$ & $2217.704$ &  & \textemdash & \textemdash \\
\addlinespace[7pt]
\multicolumn{7}{@{}l}{\textbf{$T=500$ K}} \\*
\addlinespace[2pt]
$10^{-2}$ & $(2,2,2,2,2,9)$ & $288$ & $3436.942$ & $2.0\times10^{2}$ & $3358.039$ & $-7.9\times10^{1}$ \\
$10^{-3}$ & $(3,2,2,2,2,12)$ & $576$ & $3590.941$ & $4.3\times10^{1}$ & $3613.883$ & $2.3\times10^{1}$ \\
$10^{-4}$ & $(4,2,3,2,3,14)$ & $2016$ & $3631.179$ & $2.9\times10^{0}$ & $3790.516$ & $1.6\times10^{2}$ \\
$10^{-5}$ & $(5,2,3,2,3,16)$ & $2880$ & $3633.098$ & $9.8\times10^{-1}$ & $3803.369$ & $1.7\times10^{2}$ \\
$10^{-6}$ & $(6,2,4,2,4,18)$ & $6912$ & $3634.035$ & $3.9\times10^{-2}$ & $3825.662$ & $1.9\times10^{2}$ \\
 & $(7,2,5,2,5,20)$ & $14000$ & $3634.072$ & $2.1\times10^{-3}$ & $3829.186$ & $2.0\times10^{2}$ \\
\addlinespace[2pt]
\textit{Full} & $100\ \mathrm{each}$ & $10^{12}$ & $3634.074$ &  & \textemdash & \textemdash \\
\addlinespace[7pt]
\multicolumn{7}{@{}l}{\textbf{$T=600$ K}} \\*
\addlinespace[2pt]
$10^{-2}$ & $(3,2,2,2,2,11)$ & $528$ & $5200.025$ & $1.9\times10^{2}$ & $5167.865$ & $-3.2\times10^{1}$ \\
$10^{-3}$ & $(4,2,3,2,3,14)$ & $2016$ & $5368.585$ & $1.7\times10^{1}$ & $5543.569$ & $1.7\times10^{2}$ \\
$10^{-4}$ & $(5,2,3,2,3,16)$ & $2880$ & $5378.651$ & $7.2\times10^{0}$ & $5577.640$ & $2.0\times10^{2}$ \\
$10^{-5}$ & $(6,2,4,2,4,18)$ & $6912$ & $5385.363$ & $5.3\times10^{-1}$ & $5630.520$ & $2.5\times10^{2}$ \\
$10^{-6}$ & $(7,2,5,2,5,20)$ & $14000$ & $5385.841$ & $4.8\times10^{-2}$ & $5640.660$ & $2.5\times10^{2}$ \\
\addlinespace[2pt]
\textit{Full} & $100\ \mathrm{each}$ & $10^{12}$ & $5385.889$ &  & \textemdash & \textemdash \\
\addlinespace[7pt]
\end{tabular}}
\typeout{TABLE-U-WIDTH: \the\wd\hTwoOTwoTableMeasure; AVAILABLE: \the\linewidth}
\ifdim\wd\hTwoOTwoTableMeasure>\linewidth
\PackageError{thermal-tables}{Table U exceeds text width}{Adjust the table formatting.}
\fi
\begin{longtable}{@{}lcrrrrr@{}}
\caption{Shifted vibrational internal energies $U-E_0$ of \ce{H2O2} at 300--600 K.}\label{tab:si-h2o2-U}\\
\toprule
$X$ & $(n^1,\ldots,n^6)$ & $N$ & $(U-E_0)_{\mathrm{tfVSCF}}$ & $\delta (U-E_0)_{\mathrm{tfVSCF}}$ & $(U-E_0)_{\mathrm{FVCI}}$ & $\Delta(U-E_0)$ \\
\midrule
\endfirsthead
\caption[]{Shifted vibrational internal energies $U-E_0$ of \ce{H2O2} at 300--600 K (continued).}\\
\toprule
$X$ & $(n^1,\ldots,n^6)$ & $N$ & $(U-E_0)_{\mathrm{tfVSCF}}$ & $\delta (U-E_0)_{\mathrm{tfVSCF}}$ & $(U-E_0)_{\mathrm{FVCI}}$ & $\Delta(U-E_0)$ \\
\midrule
\endhead
\midrule
\multicolumn{7}{r}{\footnotesize Continued on next page}\\
\endfoot
\bottomrule
\endlastfoot
\multicolumn{7}{@{}l}{\textbf{$T=300$ K}} \\*
\addlinespace[2pt]
$10^{-2}$ & $(2,2,2,2,2,7)$ & $224$ & $1149.868$ & $2.2\times10^{1}$ & $1144.252$ & $-5.6\times10^{0}$ \\
$10^{-3}$ & $(2,2,2,2,2,8)$ & $256$ & $1162.453$ & $9.4\times10^{0}$ & $1161.660$ & $-7.9\times10^{-1}$ \\
$10^{-4}$ & $(3,2,2,2,2,10)$ & $480$ & $1171.094$ & $7.7\times10^{-1}$ & $1215.477$ & $4.4\times10^{1}$ \\
$10^{-5}$ & $(3,2,2,2,2,12)$ & $576$ & $1171.643$ & $2.2\times10^{-1}$ & $1216.989$ & $4.5\times10^{1}$ \\
$10^{-6}$ & $(4,2,3,2,3,13)$ & $1872$ & $1171.857$ & $8.7\times10^{-3}$ & $1239.348$ & $6.7\times10^{1}$ \\
 & $(6,2,4,2,4,18)$ & $6912$ & $1171.865$ & $1.3\times10^{-6}$ & $1242.461$ & $7.1\times10^{1}$ \\
 & $(7,2,5,2,5,20)$ & $14000$ & $1171.865$ & $9.7\times10^{-9}$ & $1242.713$ & $7.1\times10^{1}$ \\
\addlinespace[2pt]
\textit{Full} & $100\ \mathrm{each}$ & $10^{12}$ & $1171.865$ &  & \textemdash & \textemdash \\
\addlinespace[7pt]
\multicolumn{7}{@{}l}{\textbf{$T=400$ K}} \\*
\addlinespace[2pt]
$10^{-2}$ & $(2,2,2,2,2,8)$ & $256$ & $2145.419$ & $7.2\times10^{1}$ & $2104.432$ & $-4.1\times10^{1}$ \\
$10^{-3}$ & $(3,2,2,2,2,10)$ & $480$ & $2205.417$ & $1.2\times10^{1}$ & $2250.953$ & $4.6\times10^{1}$ \\
$10^{-4}$ & $(3,2,2,2,2,12)$ & $576$ & $2211.734$ & $6.0\times10^{0}$ & $2260.816$ & $4.9\times10^{1}$ \\
$10^{-5}$ & $(4,2,3,2,3,14)$ & $2016$ & $2217.500$ & $2.0\times10^{-1}$ & $2335.352$ & $1.2\times10^{2}$ \\
$10^{-6}$ & $(5,2,3,2,3,16)$ & $2880$ & $2217.655$ & $4.9\times10^{-2}$ & $2339.134$ & $1.2\times10^{2}$ \\
 & $(6,2,4,2,4,18)$ & $6912$ & $2217.704$ & $8.2\times10^{-4}$ & $2347.158$ & $1.3\times10^{2}$ \\
 & $(7,2,5,2,5,20)$ & $14000$ & $2217.704$ & $2.0\times10^{-5}$ & $2348.207$ & $1.3\times10^{2}$ \\
\addlinespace[2pt]
\textit{Full} & $100\ \mathrm{each}$ & $10^{12}$ & $2217.704$ &  & \textemdash & \textemdash \\
\addlinespace[7pt]
\multicolumn{7}{@{}l}{\textbf{$T=500$ K}} \\*
\addlinespace[2pt]
$10^{-2}$ & $(2,2,2,2,2,9)$ & $288$ & $3436.942$ & $2.0\times10^{2}$ & $3358.039$ & $-7.9\times10^{1}$ \\
$10^{-3}$ & $(3,2,2,2,2,12)$ & $576$ & $3590.941$ & $4.3\times10^{1}$ & $3613.883$ & $2.3\times10^{1}$ \\
$10^{-4}$ & $(4,2,3,2,3,14)$ & $2016$ & $3631.179$ & $2.9\times10^{0}$ & $3790.516$ & $1.6\times10^{2}$ \\
$10^{-5}$ & $(5,2,3,2,3,16)$ & $2880$ & $3633.098$ & $9.8\times10^{-1}$ & $3803.369$ & $1.7\times10^{2}$ \\
$10^{-6}$ & $(6,2,4,2,4,18)$ & $6912$ & $3634.035$ & $3.9\times10^{-2}$ & $3825.662$ & $1.9\times10^{2}$ \\
 & $(7,2,5,2,5,20)$ & $14000$ & $3634.072$ & $2.1\times10^{-3}$ & $3829.186$ & $2.0\times10^{2}$ \\
\addlinespace[2pt]
\textit{Full} & $100\ \mathrm{each}$ & $10^{12}$ & $3634.074$ &  & \textemdash & \textemdash \\
\addlinespace[7pt]
\multicolumn{7}{@{}l}{\textbf{$T=600$ K}} \\*
\addlinespace[2pt]
$10^{-2}$ & $(3,2,2,2,2,11)$ & $528$ & $5200.025$ & $1.9\times10^{2}$ & $5167.865$ & $-3.2\times10^{1}$ \\
$10^{-3}$ & $(4,2,3,2,3,14)$ & $2016$ & $5368.585$ & $1.7\times10^{1}$ & $5543.569$ & $1.7\times10^{2}$ \\
$10^{-4}$ & $(5,2,3,2,3,16)$ & $2880$ & $5378.651$ & $7.2\times10^{0}$ & $5577.640$ & $2.0\times10^{2}$ \\
$10^{-5}$ & $(6,2,4,2,4,18)$ & $6912$ & $5385.363$ & $5.3\times10^{-1}$ & $5630.520$ & $2.5\times10^{2}$ \\
$10^{-6}$ & $(7,2,5,2,5,20)$ & $14000$ & $5385.841$ & $4.8\times10^{-2}$ & $5640.660$ & $2.5\times10^{2}$ \\
\addlinespace[2pt]
\textit{Full} & $100\ \mathrm{each}$ & $10^{12}$ & $5385.889$ &  & \textemdash & \textemdash \\
\addlinespace[7pt]
\end{longtable}
\endgroup
\begin{minipage}{\linewidth}\fontsize{9}{11}\selectfont
All energies are in J\,mol$^{-1}$. Modal counts and population cutoffs $X$ are shown. A blank entry in the $X$ column denotes an additional reference calculation with fixed modal counts.\par\smallskip
$\delta (U-E_0)_{\mathrm{tfVSCF}}=(U-E_0)_{\mathrm{tfVSCF},\mathrm{full}}-(U-E_0)_{\mathrm{tfVSCF},n}$; $\Delta(U-E_0)=(U-E_0)_{\mathrm{FVCI},n}-(U-E_0)_{\mathrm{tfVSCF},n}$. All differences are signed. $N=\prod_m n^m$. The full reference calculations retain 100 modals per mode.\par\smallskip $(U-E_0)_{\mathrm{tfVSCF}}=\mathrm{Tr}(\rho_{\mathrm{tfVSCF}}H)-E_0^{\mathrm{VSCF}}$. The ordinary optimized $T=0$ VSCF energy, $E_0^{\mathrm{VSCF}}=0.02465930485260210\,E_{\mathrm h}$, is fixed for all temperatures, cutoffs and full references. $(U-E_0)_{\mathrm{FVCI}}=\sum_i p_i(E_i-E_0)$. \par\smallskip Conversion to SI units: $1\,E_{\mathrm h}=4.3597447222060\times10^{-18}$ J and $N_{\mathrm A}=6.02214076\times10^{23}$ mol$^{-1}$. 
\end{minipage}
\clearpage
\begingroup
\fontsize{10}{12}\selectfont
\setlength{\tabcolsep}{3.0pt}
\renewcommand{\arraystretch}{1.08}
\sbox{\hTwoOTwoTableMeasure}{%
\begin{tabular}{@{}lcrrrrrrr@{}}
$X$ & $(n^1,\ldots,n^6)$ & $N$ & $S_{\mathrm{vVSCF}}$ & $\delta S_{\mathrm{v}}$ & $S_{\mathrm{tfVSCF}}$ & $\delta S_{\mathrm{tfVSCF}}$ & $S_{\mathrm{FVCI}}$ & $\Delta S$ \\
\multicolumn{9}{@{}l}{\textbf{$T=300$ K}} \\*
\addlinespace[2pt]
$10^{-2}$ & $(2,2,2,2,2,7)$ & $224$ & $11.471836$ & $8.4\times10^{-2}$ & $11.475702$ & $8.5\times10^{-2}$ & $11.531117$ & $5.5\times10^{-2}$ \\
$10^{-3}$ & $(2,2,2,2,2,8)$ & $256$ & $11.521062$ & $3.5\times10^{-2}$ & $11.524972$ & $3.5\times10^{-2}$ & $11.605086$ & $8.0\times10^{-2}$ \\
$10^{-4}$ & $(3,2,2,2,2,10)$ & $480$ & $11.553503$ & $2.8\times10^{-3}$ & $11.557511$ & $2.8\times10^{-3}$ & $11.833027$ & $2.8\times10^{-1}$ \\
$10^{-5}$ & $(3,2,2,2,2,12)$ & $576$ & $11.555513$ & $8.0\times10^{-4}$ & $11.559525$ & $8.0\times10^{-4}$ & $11.838888$ & $2.8\times10^{-1}$ \\
$10^{-6}$ & $(4,2,3,2,3,13)$ & $1872$ & $11.556283$ & $3.1\times10^{-5}$ & $11.560292$ & $3.1\times10^{-5}$ & $11.934962$ & $3.7\times10^{-1}$ \\
 & $(6,2,4,2,4,18)$ & $6912$ &  &  & $11.560323$ & $4.6\times10^{-9}$ & $11.948120$ & $3.9\times10^{-1}$ \\
 & $(7,2,5,2,5,20)$ & $14000$ &  &  & $11.560323$ & $3.3\times10^{-11}$ & $11.949163$ & $3.9\times10^{-1}$ \\
\addlinespace[2pt]
\textit{Full} & $100\ \mathrm{each}$ & $10^{12}$ & $11.556313$ &  & $11.560323$ &  & \textemdash & \textemdash \\
\addlinespace[7pt]
\multicolumn{9}{@{}l}{\textbf{$T=400$ K}} \\*
\addlinespace[2pt]
$10^{-2}$ & $(2,2,2,2,2,8)$ & $256$ & $14.327668$ & $2.1\times10^{-1}$ & $14.333043$ & $2.1\times10^{-1}$ & $14.298552$ & $-3.4\times10^{-2}$ \\
$10^{-3}$ & $(3,2,2,2,2,10)$ & $480$ & $14.502734$ & $3.4\times10^{-2}$ & $14.508863$ & $3.4\times10^{-2}$ & $14.789518$ & $2.8\times10^{-1}$ \\
$10^{-4}$ & $(3,2,2,2,2,12)$ & $576$ & $14.520650$ & $1.6\times10^{-2}$ & $14.526813$ & $1.6\times10^{-2}$ & $14.818633$ & $2.9\times10^{-1}$ \\
$10^{-5}$ & $(4,2,3,2,3,14)$ & $2016$ & $14.536560$ & $5.5\times10^{-4}$ & $14.542702$ & $5.5\times10^{-4}$ & $15.062079$ & $5.2\times10^{-1}$ \\
$10^{-6}$ & $(5,2,3,2,3,16)$ & $2880$ & $14.536975$ & $1.3\times10^{-4}$ & $14.543122$ & $1.3\times10^{-4}$ & $15.073884$ & $5.3\times10^{-1}$ \\
 & $(6,2,4,2,4,18)$ & $6912$ &  &  & $14.543251$ & $2.1\times10^{-6}$ & $15.099602$ & $5.6\times10^{-1}$ \\
 & $(7,2,5,2,5,20)$ & $14000$ &  &  & $14.543253$ & $5.3\times10^{-8}$ & $15.102876$ & $5.6\times10^{-1}$ \\
\addlinespace[2pt]
\textit{Full} & $100\ \mathrm{each}$ & $10^{12}$ & $14.537108$ &  & $14.543253$ &  & \textemdash & \textemdash \\
\addlinespace[7pt]
\multicolumn{9}{@{}l}{\textbf{$T=500$ K}} \\*
\addlinespace[2pt]
$10^{-2}$ & $(2,2,2,2,2,9)$ & $288$ & $17.217875$ & $4.6\times10^{-1}$ & $17.224189$ & $4.6\times10^{-1}$ & $17.113827$ & $-1.1\times10^{-1}$ \\
$10^{-3}$ & $(3,2,2,2,2,12)$ & $576$ & $17.582812$ & $9.7\times10^{-2}$ & $17.591729$ & $9.7\times10^{-2}$ & $17.826257$ & $2.3\times10^{-1}$ \\
$10^{-4}$ & $(4,2,3,2,3,14)$ & $2016$ & $17.673558$ & $6.3\times10^{-3}$ & $17.682566$ & $6.3\times10^{-3}$ & $18.295270$ & $6.1\times10^{-1}$ \\
$10^{-5}$ & $(5,2,3,2,3,16)$ & $2880$ & $17.677722$ & $2.1\times10^{-3}$ & $17.686786$ & $2.1\times10^{-3}$ & $18.327023$ & $6.4\times10^{-1}$ \\
$10^{-6}$ & $(6,2,4,2,4,18)$ & $6912$ & $17.679764$ & $8.4\times10^{-5}$ & $17.688818$ & $8.4\times10^{-5}$ & $18.384094$ & $7.0\times10^{-1}$ \\
 & $(7,2,5,2,5,20)$ & $14000$ &  &  & $17.688897$ & $4.4\times10^{-6}$ & $18.392784$ & $7.0\times10^{-1}$ \\
\addlinespace[2pt]
\textit{Full} & $100\ \mathrm{each}$ & $10^{12}$ & $17.679848$ &  & $17.688901$ &  & \textemdash & \textemdash \\
\addlinespace[7pt]
\multicolumn{9}{@{}l}{\textbf{$T=600$ K}} \\*
\addlinespace[2pt]
$10^{-2}$ & $(3,2,2,2,2,11)$ & $528$ & $20.502166$ & $3.6\times10^{-1}$ & $20.515868$ & $3.6\times10^{-1}$ & $20.648014$ & $1.3\times10^{-1}$ \\
$10^{-3}$ & $(4,2,3,2,3,14)$ & $2016$ & $20.827477$ & $3.2\times10^{-2}$ & $20.842152$ & $3.2\times10^{-2}$ & $21.484157$ & $6.4\times10^{-1}$ \\
$10^{-4}$ & $(5,2,3,2,3,16)$ & $2880$ & $20.845988$ & $1.3\times10^{-2}$ & $20.860953$ & $1.3\times10^{-2}$ & $21.554286$ & $6.9\times10^{-1}$ \\
$10^{-5}$ & $(6,2,4,2,4,18)$ & $6912$ & $20.858317$ & $9.4\times10^{-4}$ & $20.873275$ & $9.5\times10^{-4}$ & $21.666542$ & $7.9\times10^{-1}$ \\
$10^{-6}$ & $(7,2,5,2,5,20)$ & $14000$ & $20.859174$ & $8.4\times10^{-5}$ & $20.874135$ & $8.5\times10^{-5}$ & $21.687136$ & $8.1\times10^{-1}$ \\
\addlinespace[2pt]
\textit{Full} & $100\ \mathrm{each}$ & $10^{12}$ & $20.859258$ &  & $20.874220$ &  & \textemdash & \textemdash \\
\addlinespace[7pt]
\end{tabular}}
\typeout{TABLE-S-WIDTH: \the\wd\hTwoOTwoTableMeasure; AVAILABLE: \the\linewidth}
\ifdim\wd\hTwoOTwoTableMeasure>\linewidth
\PackageError{thermal-tables}{Table S exceeds text width}{Adjust the table formatting.}
\fi
\begin{longtable}{@{}lcrrrrrrr@{}}
\caption{Vibrational entropies of \ce{H2O2} at 300--600 K.}\label{tab:si-h2o2-S}\\
\toprule
$X$ & $(n^1,\ldots,n^6)$ & $N$ & $S_{\mathrm{vVSCF}}$ & $\delta S_{\mathrm{v}}$ & $S_{\mathrm{tfVSCF}}$ & $\delta S_{\mathrm{tfVSCF}}$ & $S_{\mathrm{FVCI}}$ & $\Delta S$ \\
\midrule
\endfirsthead
\caption[]{Vibrational entropies of \ce{H2O2} at 300--600 K (continued).}\\
\toprule
$X$ & $(n^1,\ldots,n^6)$ & $N$ & $S_{\mathrm{vVSCF}}$ & $\delta S_{\mathrm{v}}$ & $S_{\mathrm{tfVSCF}}$ & $\delta S_{\mathrm{tfVSCF}}$ & $S_{\mathrm{FVCI}}$ & $\Delta S$ \\
\midrule
\endhead
\midrule
\multicolumn{9}{r}{\footnotesize Continued on next page}\\
\endfoot
\bottomrule
\endlastfoot
\multicolumn{9}{@{}l}{\textbf{$T=300$ K}} \\*
\addlinespace[2pt]
$10^{-2}$ & $(2,2,2,2,2,7)$ & $224$ & $11.471836$ & $8.4\times10^{-2}$ & $11.475702$ & $8.5\times10^{-2}$ & $11.531117$ & $5.5\times10^{-2}$ \\
$10^{-3}$ & $(2,2,2,2,2,8)$ & $256$ & $11.521062$ & $3.5\times10^{-2}$ & $11.524972$ & $3.5\times10^{-2}$ & $11.605086$ & $8.0\times10^{-2}$ \\
$10^{-4}$ & $(3,2,2,2,2,10)$ & $480$ & $11.553503$ & $2.8\times10^{-3}$ & $11.557511$ & $2.8\times10^{-3}$ & $11.833027$ & $2.8\times10^{-1}$ \\
$10^{-5}$ & $(3,2,2,2,2,12)$ & $576$ & $11.555513$ & $8.0\times10^{-4}$ & $11.559525$ & $8.0\times10^{-4}$ & $11.838888$ & $2.8\times10^{-1}$ \\
$10^{-6}$ & $(4,2,3,2,3,13)$ & $1872$ & $11.556283$ & $3.1\times10^{-5}$ & $11.560292$ & $3.1\times10^{-5}$ & $11.934962$ & $3.7\times10^{-1}$ \\
 & $(6,2,4,2,4,18)$ & $6912$ &  &  & $11.560323$ & $4.6\times10^{-9}$ & $11.948120$ & $3.9\times10^{-1}$ \\
 & $(7,2,5,2,5,20)$ & $14000$ &  &  & $11.560323$ & $3.3\times10^{-11}$ & $11.949163$ & $3.9\times10^{-1}$ \\
\addlinespace[2pt]
\textit{Full} & $100\ \mathrm{each}$ & $10^{12}$ & $11.556313$ &  & $11.560323$ &  & \textemdash & \textemdash \\
\addlinespace[7pt]
\multicolumn{9}{@{}l}{\textbf{$T=400$ K}} \\*
\addlinespace[2pt]
$10^{-2}$ & $(2,2,2,2,2,8)$ & $256$ & $14.327668$ & $2.1\times10^{-1}$ & $14.333043$ & $2.1\times10^{-1}$ & $14.298552$ & $-3.4\times10^{-2}$ \\
$10^{-3}$ & $(3,2,2,2,2,10)$ & $480$ & $14.502734$ & $3.4\times10^{-2}$ & $14.508863$ & $3.4\times10^{-2}$ & $14.789518$ & $2.8\times10^{-1}$ \\
$10^{-4}$ & $(3,2,2,2,2,12)$ & $576$ & $14.520650$ & $1.6\times10^{-2}$ & $14.526813$ & $1.6\times10^{-2}$ & $14.818633$ & $2.9\times10^{-1}$ \\
$10^{-5}$ & $(4,2,3,2,3,14)$ & $2016$ & $14.536560$ & $5.5\times10^{-4}$ & $14.542702$ & $5.5\times10^{-4}$ & $15.062079$ & $5.2\times10^{-1}$ \\
$10^{-6}$ & $(5,2,3,2,3,16)$ & $2880$ & $14.536975$ & $1.3\times10^{-4}$ & $14.543122$ & $1.3\times10^{-4}$ & $15.073884$ & $5.3\times10^{-1}$ \\
 & $(6,2,4,2,4,18)$ & $6912$ &  &  & $14.543251$ & $2.1\times10^{-6}$ & $15.099602$ & $5.6\times10^{-1}$ \\
 & $(7,2,5,2,5,20)$ & $14000$ &  &  & $14.543253$ & $5.3\times10^{-8}$ & $15.102876$ & $5.6\times10^{-1}$ \\
\addlinespace[2pt]
\textit{Full} & $100\ \mathrm{each}$ & $10^{12}$ & $14.537108$ &  & $14.543253$ &  & \textemdash & \textemdash \\
\addlinespace[7pt]
\multicolumn{9}{@{}l}{\textbf{$T=500$ K}} \\*
\addlinespace[2pt]
$10^{-2}$ & $(2,2,2,2,2,9)$ & $288$ & $17.217875$ & $4.6\times10^{-1}$ & $17.224189$ & $4.6\times10^{-1}$ & $17.113827$ & $-1.1\times10^{-1}$ \\
$10^{-3}$ & $(3,2,2,2,2,12)$ & $576$ & $17.582812$ & $9.7\times10^{-2}$ & $17.591729$ & $9.7\times10^{-2}$ & $17.826257$ & $2.3\times10^{-1}$ \\
$10^{-4}$ & $(4,2,3,2,3,14)$ & $2016$ & $17.673558$ & $6.3\times10^{-3}$ & $17.682566$ & $6.3\times10^{-3}$ & $18.295270$ & $6.1\times10^{-1}$ \\
$10^{-5}$ & $(5,2,3,2,3,16)$ & $2880$ & $17.677722$ & $2.1\times10^{-3}$ & $17.686786$ & $2.1\times10^{-3}$ & $18.327023$ & $6.4\times10^{-1}$ \\
$10^{-6}$ & $(6,2,4,2,4,18)$ & $6912$ & $17.679764$ & $8.4\times10^{-5}$ & $17.688818$ & $8.4\times10^{-5}$ & $18.384094$ & $7.0\times10^{-1}$ \\
 & $(7,2,5,2,5,20)$ & $14000$ &  &  & $17.688897$ & $4.4\times10^{-6}$ & $18.392784$ & $7.0\times10^{-1}$ \\
\addlinespace[2pt]
\textit{Full} & $100\ \mathrm{each}$ & $10^{12}$ & $17.679848$ &  & $17.688901$ &  & \textemdash & \textemdash \\
\addlinespace[7pt]
\multicolumn{9}{@{}l}{\textbf{$T=600$ K}} \\*
\addlinespace[2pt]
$10^{-2}$ & $(3,2,2,2,2,11)$ & $528$ & $20.502166$ & $3.6\times10^{-1}$ & $20.515868$ & $3.6\times10^{-1}$ & $20.648014$ & $1.3\times10^{-1}$ \\
$10^{-3}$ & $(4,2,3,2,3,14)$ & $2016$ & $20.827477$ & $3.2\times10^{-2}$ & $20.842152$ & $3.2\times10^{-2}$ & $21.484157$ & $6.4\times10^{-1}$ \\
$10^{-4}$ & $(5,2,3,2,3,16)$ & $2880$ & $20.845988$ & $1.3\times10^{-2}$ & $20.860953$ & $1.3\times10^{-2}$ & $21.554286$ & $6.9\times10^{-1}$ \\
$10^{-5}$ & $(6,2,4,2,4,18)$ & $6912$ & $20.858317$ & $9.4\times10^{-4}$ & $20.873275$ & $9.5\times10^{-4}$ & $21.666542$ & $7.9\times10^{-1}$ \\
$10^{-6}$ & $(7,2,5,2,5,20)$ & $14000$ & $20.859174$ & $8.4\times10^{-5}$ & $20.874135$ & $8.5\times10^{-5}$ & $21.687136$ & $8.1\times10^{-1}$ \\
\addlinespace[2pt]
\textit{Full} & $100\ \mathrm{each}$ & $10^{12}$ & $20.859258$ &  & $20.874220$ &  & \textemdash & \textemdash \\
\addlinespace[7pt]
\end{longtable}
\endgroup
\begin{minipage}{\linewidth}\fontsize{9}{11}\selectfont
All entropies are in J\,mol$^{-1}$\,K$^{-1}$. Modal counts and population cutoffs $X$ are shown. A blank entry in the $X$ column denotes an additional reference calculation with fixed modal counts.\par\smallskip
$\delta S_{\mathrm{v}}=S_{\mathrm{v},\mathrm{full}}-S_{\mathrm{v},n}$; $\delta S_{\mathrm{tfVSCF}}=S_{\mathrm{tfVSCF},\mathrm{full}}-S_{\mathrm{tfVSCF},n}$; $\Delta S=S_{\mathrm{FVCI},n}-S_{\mathrm{tfVSCF},n}$. All differences are signed. $N=\prod_m n^m$. The full reference calculations retain 100 modals per mode.\par\smallskip $S=-k_{\mathrm B}\mathrm{Tr}(\rho\ln\rho)$, expressed per mole. vVSCF uses populations from the saved zero-temperature modal spectrum; tfVSCF uses its thermal product-state populations. FVCI uses all eigenstate populations. Entropy is independent of the chosen energy zero.\par\smallskip Conversion to SI units: $1\,E_{\mathrm h}=4.3597447222060\times10^{-18}$ J and $N_{\mathrm A}=6.02214076\times10^{23}$ mol$^{-1}$. The original MidasCpp $E_{\mathrm h}/k_{\mathrm B}=315774.65$ K convention is retained; populations are unchanged.
\end{minipage}
\clearpage
\begingroup
\fontsize{10}{12}\selectfont
\setlength{\tabcolsep}{3.0pt}
\renewcommand{\arraystretch}{1.08}
\sbox{\hTwoOTwoTableMeasure}{%
\begin{tabular}{@{}lcrrrrr@{}}
$X$ & $(n^1,\ldots,n^6)$ & $N$ & $(F-E_0)_{\mathrm{tfVSCF}}$ & $\delta (F-E_0)_{\mathrm{tfVSCF}}$ & $(F-E_0)_{\mathrm{FVCI}}$ & $\Delta(F-E_0)$ \\
\multicolumn{7}{@{}l}{\textbf{$T=300$ K}} \\*
\addlinespace[2pt]
$10^{-2}$ & $(2,2,2,2,2,7)$ & $224$ & $-2292.843$ & $-3.4\times10^{0}$ & $-2315.083$ & $-2.2\times10^{1}$ \\
$10^{-3}$ & $(2,2,2,2,2,8)$ & $256$ & $-2295.039$ & $-1.2\times10^{0}$ & $-2319.866$ & $-2.5\times10^{1}$ \\
$10^{-4}$ & $(3,2,2,2,2,10)$ & $480$ & $-2296.159$ & $-7.2\times10^{-2}$ & $-2334.431$ & $-3.8\times10^{1}$ \\
$10^{-5}$ & $(3,2,2,2,2,12)$ & $576$ & $-2296.215$ & $-1.7\times10^{-2}$ & $-2334.677$ & $-3.8\times10^{1}$ \\
$10^{-6}$ & $(4,2,3,2,3,13)$ & $1872$ & $-2296.231$ & $-5.8\times10^{-4}$ & $-2341.140$ & $-4.5\times10^{1}$ \\
 & $(6,2,4,2,4,18)$ & $6912$ & $-2296.232$ & $-5.2\times10^{-8}$ & $-2341.975$ & $-4.6\times10^{1}$ \\
 & $(7,2,5,2,5,20)$ & $14000$ & $-2296.232$ & $-2.7\times10^{-10}$ & $-2342.036$ & $-4.6\times10^{1}$ \\
\addlinespace[2pt]
\textit{Full} & $100\ \mathrm{each}$ & $10^{12}$ & $-2296.232$ &  & \textemdash & \textemdash \\
\addlinespace[7pt]
\multicolumn{7}{@{}l}{\textbf{$T=400$ K}} \\*
\addlinespace[2pt]
$10^{-2}$ & $(2,2,2,2,2,8)$ & $256$ & $-3587.798$ & $-1.2\times10^{1}$ & $-3614.989$ & $-2.7\times10^{1}$ \\
$10^{-3}$ & $(3,2,2,2,2,10)$ & $480$ & $-3598.128$ & $-1.5\times10^{0}$ & $-3664.855$ & $-6.7\times10^{1}$ \\
$10^{-4}$ & $(3,2,2,2,2,12)$ & $576$ & $-3598.992$ & $-6.0\times10^{-1}$ & $-3666.637$ & $-6.8\times10^{1}$ \\
$10^{-5}$ & $(4,2,3,2,3,14)$ & $2016$ & $-3599.581$ & $-1.6\times10^{-2}$ & $-3689.480$ & $-9.0\times10^{1}$ \\
$10^{-6}$ & $(5,2,3,2,3,16)$ & $2880$ & $-3599.593$ & $-3.3\times10^{-3}$ & $-3690.420$ & $-9.1\times10^{1}$ \\
 & $(6,2,4,2,4,18)$ & $6912$ & $-3599.597$ & $-4.2\times10^{-5}$ & $-3692.683$ & $-9.3\times10^{1}$ \\
 & $(7,2,5,2,5,20)$ & $14000$ & $-3599.597$ & $-8.8\times10^{-7}$ & $-3692.943$ & $-9.3\times10^{1}$ \\
\addlinespace[2pt]
\textit{Full} & $100\ \mathrm{each}$ & $10^{12}$ & $-3599.597$ &  & \textemdash & \textemdash \\
\addlinespace[7pt]
\multicolumn{7}{@{}l}{\textbf{$T=500$ K}} \\*
\addlinespace[2pt]
$10^{-2}$ & $(2,2,2,2,2,9)$ & $288$ & $-5175.152$ & $-3.5\times10^{1}$ & $-5198.874$ & $-2.4\times10^{1}$ \\
$10^{-3}$ & $(3,2,2,2,2,12)$ & $576$ & $-5204.924$ & $-5.5\times10^{0}$ & $-5299.246$ & $-9.4\times10^{1}$ \\
$10^{-4}$ & $(4,2,3,2,3,14)$ & $2016$ & $-5210.104$ & $-2.7\times10^{-1}$ & $-5357.119$ & $-1.5\times10^{2}$ \\
$10^{-5}$ & $(5,2,3,2,3,16)$ & $2880$ & $-5210.295$ & $-8.2\times10^{-2}$ & $-5360.142$ & $-1.5\times10^{2}$ \\
$10^{-6}$ & $(6,2,4,2,4,18)$ & $6912$ & $-5210.374$ & $-2.5\times10^{-3}$ & $-5366.384$ & $-1.6\times10^{2}$ \\
 & $(7,2,5,2,5,20)$ & $14000$ & $-5210.377$ & $-1.1\times10^{-4}$ & $-5367.206$ & $-1.6\times10^{2}$ \\
\addlinespace[2pt]
\textit{Full} & $100\ \mathrm{each}$ & $10^{12}$ & $-5210.377$ &  & \textemdash & \textemdash \\
\addlinespace[7pt]
\multicolumn{7}{@{}l}{\textbf{$T=600$ K}} \\*
\addlinespace[2pt]
$10^{-2}$ & $(3,2,2,2,2,11)$ & $528$ & $-7109.495$ & $-2.9\times10^{1}$ & $-7220.943$ & $-1.1\times10^{2}$ \\
$10^{-3}$ & $(4,2,3,2,3,14)$ & $2016$ & $-7136.706$ & $-1.9\times10^{0}$ & $-7346.925$ & $-2.1\times10^{2}$ \\
$10^{-4}$ & $(5,2,3,2,3,16)$ & $2880$ & $-7137.920$ & $-7.2\times10^{-1}$ & $-7354.931$ & $-2.2\times10^{2}$ \\
$10^{-5}$ & $(6,2,4,2,4,18)$ & $6912$ & $-7138.602$ & $-4.1\times10^{-2}$ & $-7369.405$ & $-2.3\times10^{2}$ \\
$10^{-6}$ & $(7,2,5,2,5,20)$ & $14000$ & $-7138.640$ & $-3.1\times10^{-3}$ & $-7371.622$ & $-2.3\times10^{2}$ \\
\addlinespace[2pt]
\textit{Full} & $100\ \mathrm{each}$ & $10^{12}$ & $-7138.643$ &  & \textemdash & \textemdash \\
\addlinespace[7pt]
\end{tabular}}
\typeout{TABLE-F-WIDTH: \the\wd\hTwoOTwoTableMeasure; AVAILABLE: \the\linewidth}
\ifdim\wd\hTwoOTwoTableMeasure>\linewidth
\PackageError{thermal-tables}{Table F exceeds text width}{Adjust the table formatting.}
\fi
\begin{longtable}{@{}lcrrrrr@{}}
\caption{Shifted vibrational Helmholtz free energies $F-E_0$ of \ce{H2O2} at 300--600 K.}\label{tab:si-h2o2-F}\\
\toprule
$X$ & $(n^1,\ldots,n^6)$ & $N$ & $(F-E_0)_{\mathrm{tfVSCF}}$ & $\delta (F-E_0)_{\mathrm{tfVSCF}}$ & $(F-E_0)_{\mathrm{FVCI}}$ & $\Delta(F-E_0)$ \\
\midrule
\endfirsthead
\caption[]{Shifted vibrational Helmholtz free energies $F-E_0$ of \ce{H2O2} at 300--600 K (continued).}\\
\toprule
$X$ & $(n^1,\ldots,n^6)$ & $N$ & $(F-E_0)_{\mathrm{tfVSCF}}$ & $\delta (F-E_0)_{\mathrm{tfVSCF}}$ & $(F-E_0)_{\mathrm{FVCI}}$ & $\Delta(F-E_0)$ \\
\midrule
\endhead
\midrule
\multicolumn{7}{r}{\footnotesize Continued on next page}\\
\endfoot
\bottomrule
\endlastfoot
\multicolumn{7}{@{}l}{\textbf{$T=300$ K}} \\*
\addlinespace[2pt]
$10^{-2}$ & $(2,2,2,2,2,7)$ & $224$ & $-2292.843$ & $-3.4\times10^{0}$ & $-2315.083$ & $-2.2\times10^{1}$ \\
$10^{-3}$ & $(2,2,2,2,2,8)$ & $256$ & $-2295.039$ & $-1.2\times10^{0}$ & $-2319.866$ & $-2.5\times10^{1}$ \\
$10^{-4}$ & $(3,2,2,2,2,10)$ & $480$ & $-2296.159$ & $-7.2\times10^{-2}$ & $-2334.431$ & $-3.8\times10^{1}$ \\
$10^{-5}$ & $(3,2,2,2,2,12)$ & $576$ & $-2296.215$ & $-1.7\times10^{-2}$ & $-2334.677$ & $-3.8\times10^{1}$ \\
$10^{-6}$ & $(4,2,3,2,3,13)$ & $1872$ & $-2296.231$ & $-5.8\times10^{-4}$ & $-2341.140$ & $-4.5\times10^{1}$ \\
 & $(6,2,4,2,4,18)$ & $6912$ & $-2296.232$ & $-5.2\times10^{-8}$ & $-2341.975$ & $-4.6\times10^{1}$ \\
 & $(7,2,5,2,5,20)$ & $14000$ & $-2296.232$ & $-2.7\times10^{-10}$ & $-2342.036$ & $-4.6\times10^{1}$ \\
\addlinespace[2pt]
\textit{Full} & $100\ \mathrm{each}$ & $10^{12}$ & $-2296.232$ &  & \textemdash & \textemdash \\
\addlinespace[7pt]
\multicolumn{7}{@{}l}{\textbf{$T=400$ K}} \\*
\addlinespace[2pt]
$10^{-2}$ & $(2,2,2,2,2,8)$ & $256$ & $-3587.798$ & $-1.2\times10^{1}$ & $-3614.989$ & $-2.7\times10^{1}$ \\
$10^{-3}$ & $(3,2,2,2,2,10)$ & $480$ & $-3598.128$ & $-1.5\times10^{0}$ & $-3664.855$ & $-6.7\times10^{1}$ \\
$10^{-4}$ & $(3,2,2,2,2,12)$ & $576$ & $-3598.992$ & $-6.0\times10^{-1}$ & $-3666.637$ & $-6.8\times10^{1}$ \\
$10^{-5}$ & $(4,2,3,2,3,14)$ & $2016$ & $-3599.581$ & $-1.6\times10^{-2}$ & $-3689.480$ & $-9.0\times10^{1}$ \\
$10^{-6}$ & $(5,2,3,2,3,16)$ & $2880$ & $-3599.593$ & $-3.3\times10^{-3}$ & $-3690.420$ & $-9.1\times10^{1}$ \\
 & $(6,2,4,2,4,18)$ & $6912$ & $-3599.597$ & $-4.2\times10^{-5}$ & $-3692.683$ & $-9.3\times10^{1}$ \\
 & $(7,2,5,2,5,20)$ & $14000$ & $-3599.597$ & $-8.8\times10^{-7}$ & $-3692.943$ & $-9.3\times10^{1}$ \\
\addlinespace[2pt]
\textit{Full} & $100\ \mathrm{each}$ & $10^{12}$ & $-3599.597$ &  & \textemdash & \textemdash \\
\addlinespace[7pt]
\multicolumn{7}{@{}l}{\textbf{$T=500$ K}} \\*
\addlinespace[2pt]
$10^{-2}$ & $(2,2,2,2,2,9)$ & $288$ & $-5175.152$ & $-3.5\times10^{1}$ & $-5198.874$ & $-2.4\times10^{1}$ \\
$10^{-3}$ & $(3,2,2,2,2,12)$ & $576$ & $-5204.924$ & $-5.5\times10^{0}$ & $-5299.246$ & $-9.4\times10^{1}$ \\
$10^{-4}$ & $(4,2,3,2,3,14)$ & $2016$ & $-5210.104$ & $-2.7\times10^{-1}$ & $-5357.119$ & $-1.5\times10^{2}$ \\
$10^{-5}$ & $(5,2,3,2,3,16)$ & $2880$ & $-5210.295$ & $-8.2\times10^{-2}$ & $-5360.142$ & $-1.5\times10^{2}$ \\
$10^{-6}$ & $(6,2,4,2,4,18)$ & $6912$ & $-5210.374$ & $-2.5\times10^{-3}$ & $-5366.384$ & $-1.6\times10^{2}$ \\
 & $(7,2,5,2,5,20)$ & $14000$ & $-5210.377$ & $-1.1\times10^{-4}$ & $-5367.206$ & $-1.6\times10^{2}$ \\
\addlinespace[2pt]
\textit{Full} & $100\ \mathrm{each}$ & $10^{12}$ & $-5210.377$ &  & \textemdash & \textemdash \\
\addlinespace[7pt]
\multicolumn{7}{@{}l}{\textbf{$T=600$ K}} \\*
\addlinespace[2pt]
$10^{-2}$ & $(3,2,2,2,2,11)$ & $528$ & $-7109.495$ & $-2.9\times10^{1}$ & $-7220.943$ & $-1.1\times10^{2}$ \\
$10^{-3}$ & $(4,2,3,2,3,14)$ & $2016$ & $-7136.706$ & $-1.9\times10^{0}$ & $-7346.925$ & $-2.1\times10^{2}$ \\
$10^{-4}$ & $(5,2,3,2,3,16)$ & $2880$ & $-7137.920$ & $-7.2\times10^{-1}$ & $-7354.931$ & $-2.2\times10^{2}$ \\
$10^{-5}$ & $(6,2,4,2,4,18)$ & $6912$ & $-7138.602$ & $-4.1\times10^{-2}$ & $-7369.405$ & $-2.3\times10^{2}$ \\
$10^{-6}$ & $(7,2,5,2,5,20)$ & $14000$ & $-7138.640$ & $-3.1\times10^{-3}$ & $-7371.622$ & $-2.3\times10^{2}$ \\
\addlinespace[2pt]
\textit{Full} & $100\ \mathrm{each}$ & $10^{12}$ & $-7138.643$ &  & \textemdash & \textemdash \\
\addlinespace[7pt]
\end{longtable}
\endgroup
\begin{minipage}{\linewidth}\fontsize{9}{11}\selectfont
All energies are in J\,mol$^{-1}$. Modal counts and population cutoffs $X$ are shown. A blank entry in the $X$ column denotes an additional reference calculation with fixed modal counts.\par\smallskip
$\delta (F-E_0)_{\mathrm{tfVSCF}}=(F-E_0)_{\mathrm{tfVSCF},\mathrm{full}}-(F-E_0)_{\mathrm{tfVSCF},n}$; $\Delta(F-E_0)=(F-E_0)_{\mathrm{FVCI},n}-(F-E_0)_{\mathrm{tfVSCF},n}$. All differences are signed. $N=\prod_m n^m$. The full reference calculations retain 100 modals per mode.\par\smallskip $F-E_0=(U-E_0)-TS$, using the shifted physical internal energies in Table~\ref{tab:si-h2o2-U}. $(F-E_0)_{\mathrm{tfVSCF}}=F_{\mathrm{tfVSCF}}-E_0^{\mathrm{VSCF}}$ uses the same fixed ordinary VSCF ground-state energy at every temperature and cutoff. FVCI is referenced to the lowest eigenvalue of its selected space. 
\par\smallskip Conversion to SI units: $1\,E_{\mathrm h}=4.3597447222060\times10^{-18}$ J and $N_{\mathrm A}=6.02214076\times10^{23}$ mol$^{-1}$. The original MidasCpp $E_{\mathrm h}/k_{\mathrm B}=315774.65$ K convention is retained; populations are unchanged.
\end{minipage}
\par\endgroup

% ---- End sections/h2o2-thermal-properties-300-600K.tex ----

\clearpage

% ---- Begin sections/h2o2-low-energy-levels-600K.tex ----
% Source: h2o2-low-energy-levels-matched-600K-2026-12-13.json.
% Ground state and first five excited states; no FVCI character assignment.
\subsection{Lowest energy levels}\label{si:h2o2_lowest_levels}
\begingroup
\singlespacing
\captionsetup{font=small,labelfont=bf,justification=raggedright,singlelinecheck=false}
\begin{table}[htbp]
  \centering
\caption{Lowest vibrational excitation energies of \ce{H2O2} for the 600 K comparison.}
\label{tab:si-h2o2-lowest-levels}

  \setlength{\tabcolsep}{12pt}
  \renewcommand{\arraystretch}{1.2}
  \begin{tabular}{r S[table-format=3.2] S[table-format=3.2] S[table-format=3.2]}
    \toprule
    Level & {vVSCF} & {tfVSCF} & {FVCI} \\
    \midrule
    0 & 0.00 & 0.00 & 0.00 \\
    1 & 9.39 & 9.52 & 9.97 \\
    2 & 273.28 & 272.41 & 260.48 \\
    3 & 382.26 & 381.96 & 370.55 \\
    4 & 588.55 & 588.08 & 569.77 \\
    5 & 799.09 & 798.73 & 774.87 \\
    \bottomrule
  \end{tabular}
\par\smallskip
\begin{minipage}{\linewidth}
\footnotesize\singlespacing\raggedright
Energies are in cm$^{-1}$, relative to the lowest level of each spectrum and ordered independently. The vVSCF values are implicit product-spectrum gaps from the fixed, optimized $T=0$ VSCF mean field; tfVSCF uses the self-consistent 600 K mean field. For these six vVSCF and tfVSCF product states, only the dihedral modal quantum number varies, giving configurations $(0,0,0,0,0,r^6)$ for $r^6=0,\ldots,5$. The FVCI values are the six lowest eigenvalues of the coupled Hamiltonian in the retained 600 K tfVSCF modal space, shifted relative to the lowest eigenvalue. This space has $(n^1,\ldots,n^6)=(7,2,5,2,5,20)$ and $N=14000$ and was selected at $X=10^{-6}$.
\end{minipage}
\end{table}
\endgroup

% ---- End sections/h2o2-low-energy-levels-600K.tex ----

\clearpage
\begingroup
\singlespacing
\captionsetup{font=small,labelfont=bf}
\begin{figure}[p]
  \centering
  \includegraphics[width=\linewidth]{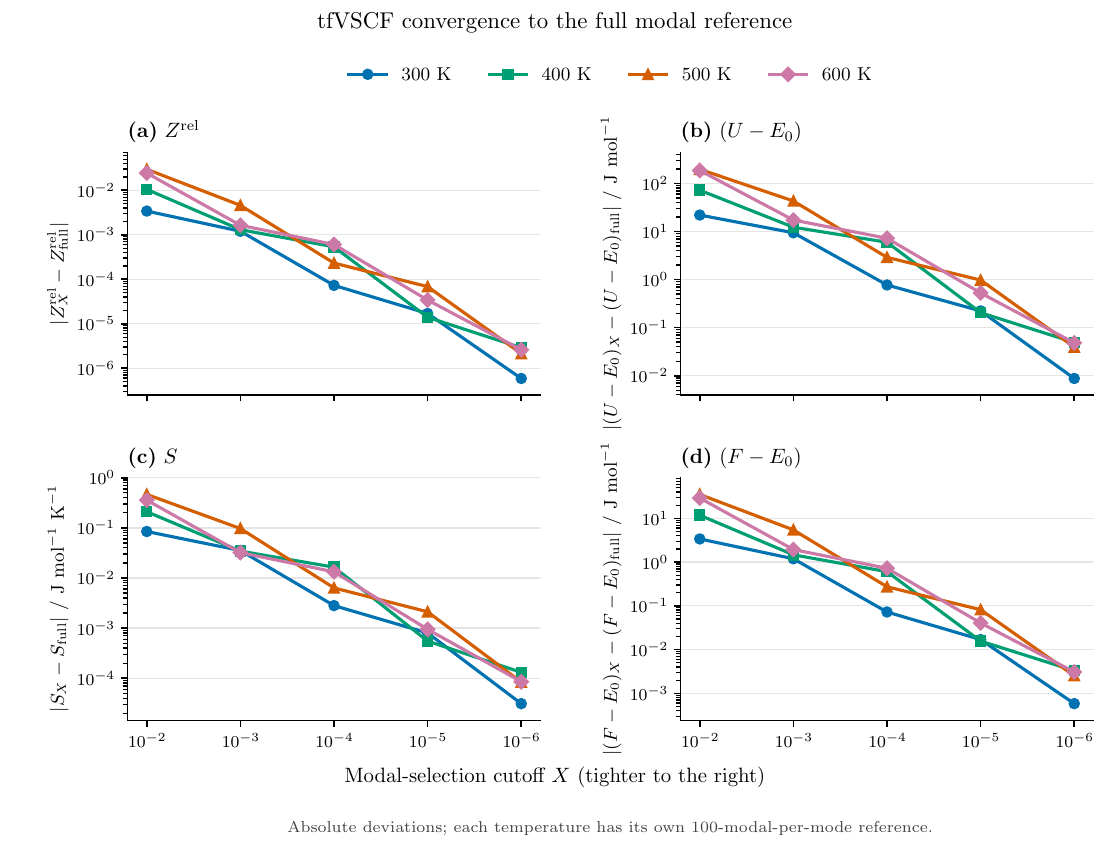}
  \caption{tfVSCF modal-selection convergence for H$_2$O$_2$ at 300--600 K. Panels show absolute deviations of $Z^{\mathrm{rel}}$, $U-E_0$, $S$, and $F-E_0$ from the corresponding temperature-specific reference with 100 modals per mode. All five cutoffs $X=10^{-2},\ldots,10^{-6}$ are included; the thermal modals are optimized separately at each cutoff. $Z^{\mathrm{rel}}$ is dimensionless, $U-E_0$ and $F-E_0$ are in J\,mol$^{-1}$, and $S$ is in J\,mol$^{-1}$\,K$^{-1}$. The energy references and modal-product definition of $Z^{\mathrm{rel}}$ are those of Tables~\ref{tab:si-h2o2-Z}--\ref{tab:si-h2o2-F}. Both axes are logarithmic; connecting lines guide the eye. This comparison tests tfVSCF modal selection within the supplied primitive basis.}
  \label{fig:si-h2o2-TF-full}
\end{figure}
\clearpage
\begin{figure}[p]
  \centering
  \includegraphics[width=\linewidth,height=0.76\textheight,keepaspectratio]{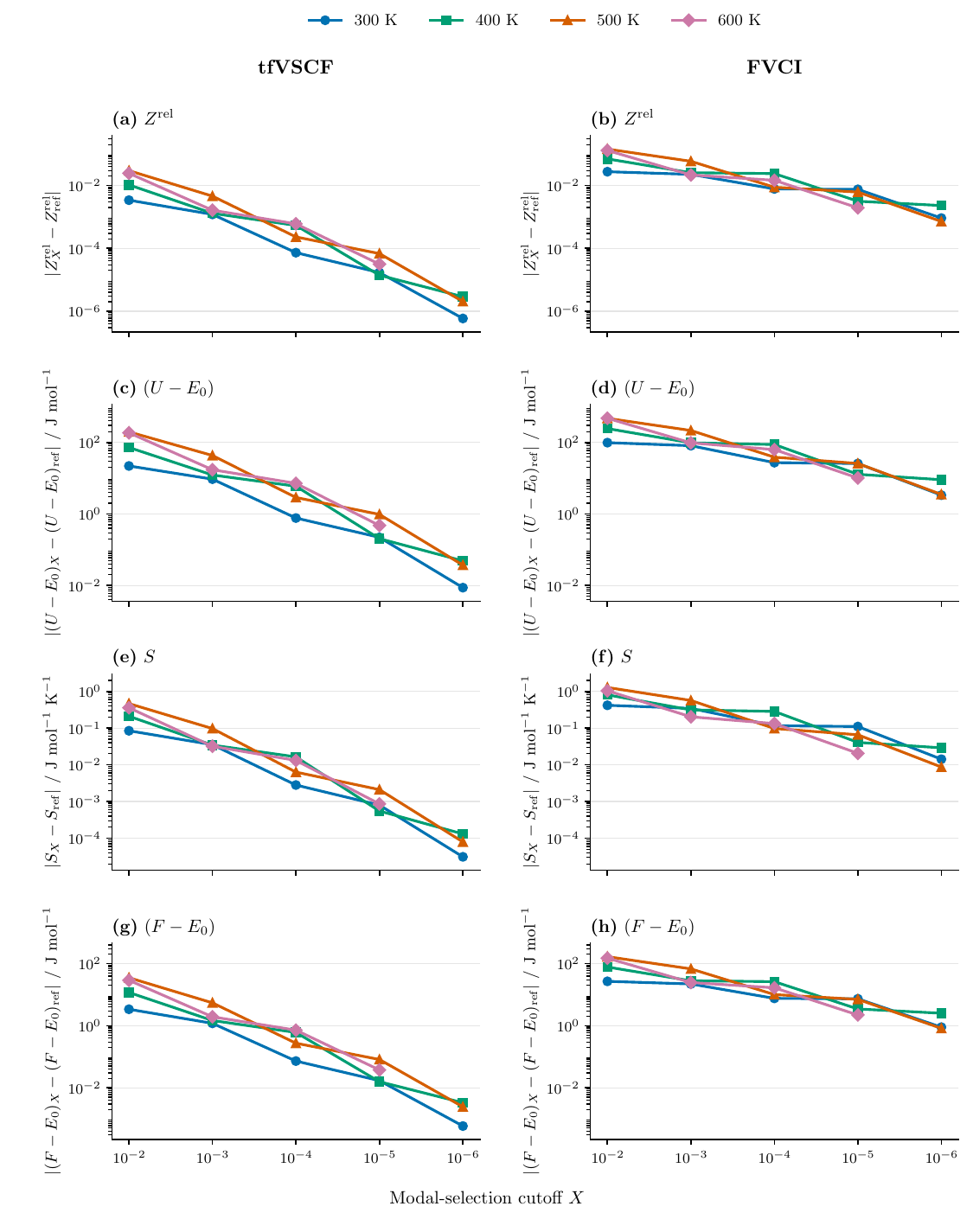}
  \caption{tfVSCF (left) and FVCI (right) convergence for H$_2$O$_2$ relative to each method's result in the largest available FVCI reference space at the same temperature: $N_{\mathrm{ref}}=14000$ with modal counts $(7,2,5,2,5,20)$ at all four temperatures. tfVSCF uses matching reference calculations with modals optimized separately at each temperature. Rows show absolute deviations $|A_X-A_{\mathrm{ref}}|$ for $A=Z^{\mathrm{rel}},U-E_0,S,F-E_0$, with common ordinate limits within each row and the units and conventions of Fig.~\ref{fig:si-h2o2-TF-full}. Both axes are logarithmic, the selection tightens from left to right, and lines guide the eye. The selection cutoffs range from $X=10^{-2}$ to $10^{-6}$. At 600 K, the $X=10^{-6}$ results coincide with the reference and therefore have zero deviation; these points are omitted from the logarithmic plots. All eigenstates in each selected space are included. 
}
  \label{fig:si-h2o2-TF-FVCI-selected}
\end{figure}
\clearpage
\endgroup

\section{One-mode potentials of isoprene}{\label{si:one_mode_pots}}
The following figures show the one-mode potentials for the two lowest-frequency modes of each isoprene conformer. Displacements are along the mass-scaled normal coordinates. The harmonic curve represents the quadratic part of the one-mode potential. The harmonic frequencies are given above the panels; $i$ denotes an imaginary frequency. $m_0$ corresponds to the C--C torsional mode and $m_1$ is the methyl-group torsion.
\begin{figure}[h]
    \centering
    \includegraphics[width=1.0\linewidth]{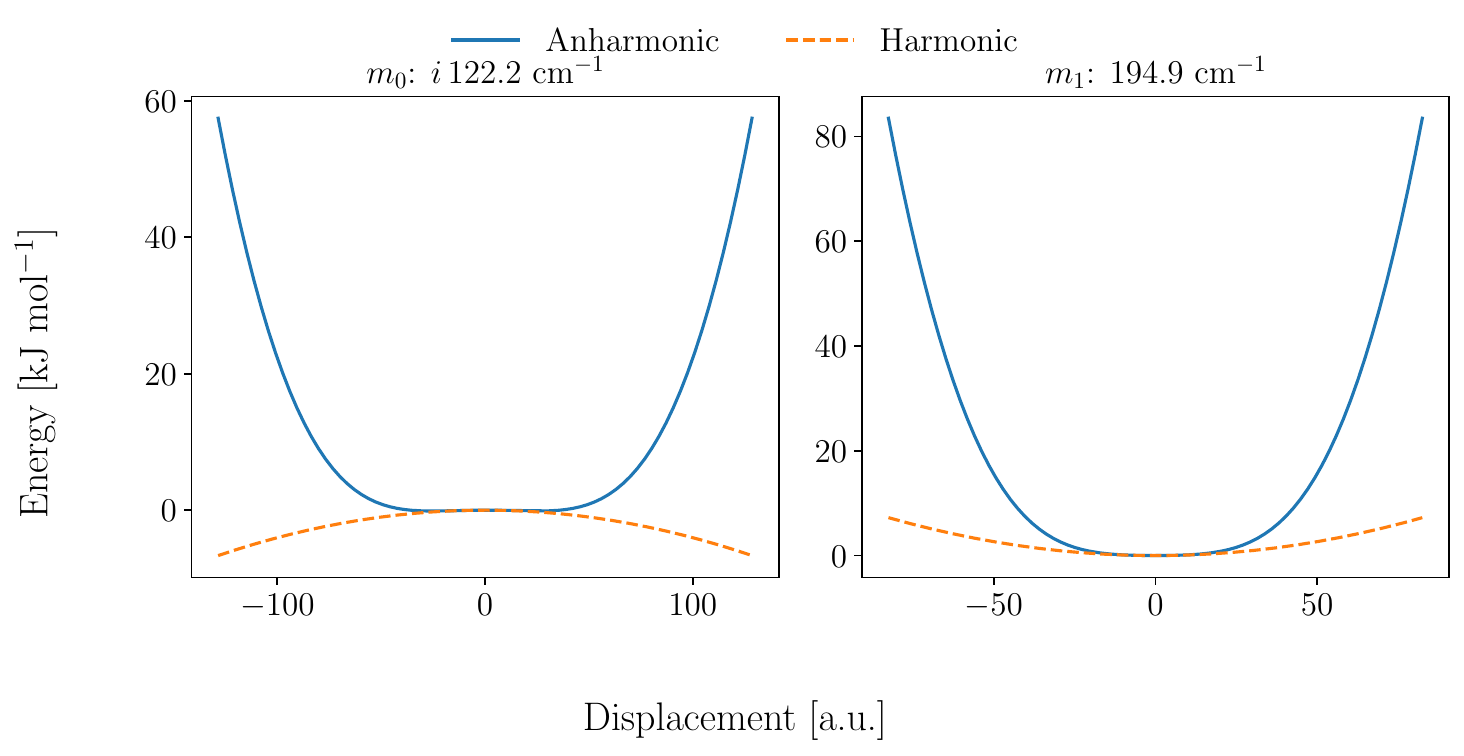}
    \caption{One-mode potentials for the two lowest-frequency modes of cis-isoprene.}
    \label{fig:pot_cis}
\end{figure} 

\begin{figure}[h]
    \centering
    \includegraphics[width=1.0\linewidth]{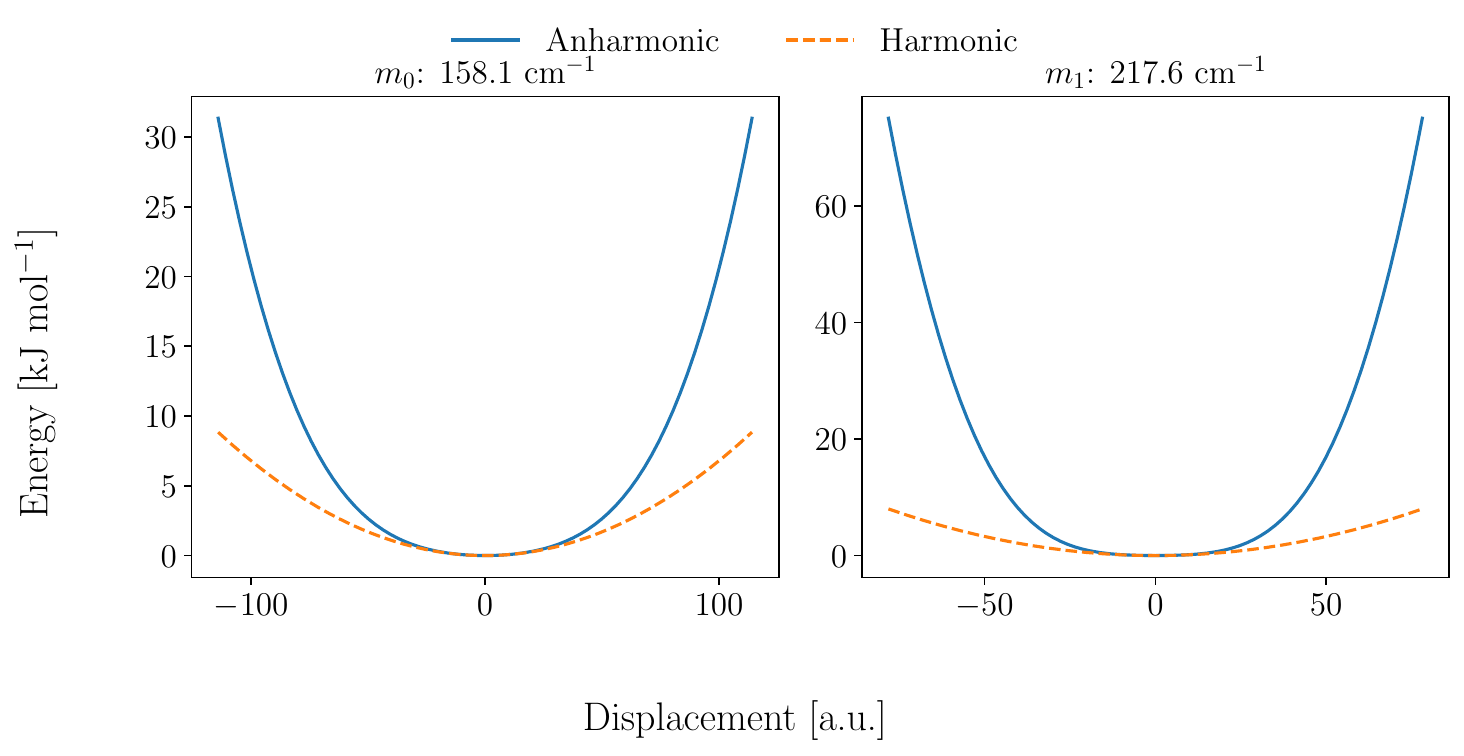}
    \caption{One-mode potentials for the two lowest-frequency modes of trans-isoprene.}
    \label{fig:pot_trans}
\end{figure}